\documentclass[3p,authoryear,a4paper]{elsarticle}
\usepackage{graphicx}
\usepackage{xcolor}
\usepackage{colortbl}
\usepackage{subcaption}
\usepackage{dsfont}
\usepackage{amsmath}
\usepackage{amssymb}
\usepackage{amsfonts}
\usepackage{amsbsy}
\usepackage{amsthm}
\usepackage{array}
\renewcommand{\arraystretch}{1.25}
\usepackage{booktabs}
\usepackage{verbatim}
\usepackage[english]{babel}
\usepackage{float}
\usepackage{epsfig}
\usepackage{multirow}
\usepackage{natbib}
\usepackage{hyperref}
\usepackage[font=small,skip=3pt, labelfont=bf]{caption}
\usepackage{subcaption}
\usepackage{float}
\usepackage{wrapfig}
\usepackage{graphbox}
\usepackage{xurl}
\usepackage{sidecap}
\usepackage{bm}
\usepackage{longtable}
\usepackage[export]{adjustbox}

\usepackage[ruled,vlined,linesnumbered]{algorithm2e}
\DontPrintSemicolon
\SetKwInput{KwInput}{Input}
\SetKwInput{KwOutput}{Output}

\usepackage{tikz}
\usetikzlibrary{arrows.meta, positioning, calc, fit, shapes.multipart, backgrounds}

\newcolumntype{C}[1]{>{\centering\let\newline\\\arraybackslash\hspace{0pt}}m{#1}}
\renewcommand{\arraystretch}{1.1}
\renewcommand\appendix{\par
\setcounter{section}{0}%
\setcounter{subsection}{0}%
\setcounter{table}{0}
\setcounter{figure}{0}
\gdef\thesection{\Alph{section}}
\setcounter{section}{0}}

\newcolumntype{L}[1]{>{\raggedright\let\newline\\\arraybackslash\hspace{0pt}}m{#1}}
\newcolumntype{R}[1]{>{\raggedleft\let\newline\\\arraybackslash\hspace{0pt}}m{#1}}

\numberwithin{equation}{section}
\numberwithin{figure}{section}
\numberwithin{table}{section}

\newcounter{arclist}

\newcounter{arcenum}
\begin{document}

\begin{frontmatter}

\title{Refining vulnerability assessment in flood catastrophe models with deep distributional regression}

\author[UM]{Benjamin Avanzi}
\ead{b.avanzi@unimelb.edu.au}

\author[UNSW]{Zherui Li\corref{cor}}
\ead{zherui.li@unsw.edu.au}

\cortext[cor]{Corresponding author. }

\author[UNSW]{Greg Taylor}
\ead{gregory.taylor@unsw.edu.au}

\author[UNSW]{Bernard Wong}
\ead{bernard.wong@unsw.edu.au}

\address[UM]{Centre for Actuarial Studies, Department of Economics, University of Melbourne VIC 3010, Australia}

\address[UNSW]{School of Risk and Actuarial Studies, UNSW Business School, UNSW Sydney NSW 2052, Australia}

\begin{abstract}
In flood catastrophe models, risk is typically analysed through hazard, exposure, vulnerability, and financial loss modules. While hazard and exposure components have become increasingly sophisticated, vulnerability is still commonly represented by simple monotone depth-damage or fragility curves. However, recent studies on  large scale US NFIP claims have provided indications that insured flood damage can remain highly variable even at similar inundation depths, contravening the assumptions embedded in the aforementioned approaches.

In this paper, we extend existing statistical and deep distributional regression approaches to property-level flood vulnerability to involve, not only reported inundation depth, but also other explanatory variables such as property, regulatory, and spatial covariates. Our modelling approach is more accurate, and it produces richer outputs such as  depth–damage densities, multivariate fragility surfaces, and quantile profiles, all within a flexible distributional framework. Familiar vulnerability summaries that are comparable to traditional methods are easily recovered. Our results indicate that the proposed framework can better represent aleatoric uncertainty and underlying probabilistic properties of insured flood damage, while preserving the standard structure of CAT-model vulnerability analysis.

\end{abstract}


\end{frontmatter}

\section{Introduction}

\subsection{Background and motivation}
Natural disasters such as hurricanes, earthquakes, storms, and floods cause substantial and often unexpected losses to physical capital. Recent reports \citep{Sigma19,Sigma22,Sigma24} point to a shifting catastrophe risk landscape, with changing hazard patterns, growing exposure, and evolving vulnerability contributing to increasing losses. Climate change and socioeconomic trends such as urbanisation also influence the frequency, severity, and financial consequences of floods and other catastrophes \citep{OECD21}. Although certain peak events dominate headlines, global insured losses are also driven by frequent localised and medium-severity events. These perils, often termed "secondary perils" in the insurance industry \citep{CISL22}, pose growing challenges for households, insurers, and regulators.

Flood risk is commonly assessed through catastrophe (CAT) models, which decompose risk into hazard, exposure, vulnerability, and actuarial or financial loss components \citep{GrPaKu05,MiJoHiFo17,PiDaGu20}. In flood applications, hazard modules describe the occurrence, footprint, and intensity of inundation events, while vulnerability modules translate hazard and exposure characteristics into damage and, ultimately, insured loss. Although hazard and exposure components have become increasingly sophisticated, vulnerability is still often represented by relatively simple relationships between inundation depth and damage, typically in the form of depth--damage functions or fragility curves. These representations remain central to empirical and synthetic flood damage models and are widely used in CAT-model practice, including public frameworks such as HAZUS-MH \citep{ScSc06,ScBlSeTa06,ScFlBlSc06}, CLIMADA \citep{Az19}, and the Florida Public Flood Loss Model \citep{FPFLM24}.

Let
\begin{equation}
Y=\frac{\mathrm{Damage}}{\nu}\in[0,1],
\label{eq:intro-damage-ratio}
\end{equation}
denote the relative damage ratio, where \(\nu\) is the monetary value of the exposed asset. Let \(X\) denote the hazard intensity, such as inundation depth, and let \(\mathbf{v}\) denote a vector of exposure and building characteristics. The general object of interest is the conditional damage distribution, defined as
\begin{equation}
F_Y(y\mid x,\mathbf{v})
=
\mathbb{P}(Y\leq y\mid x,\mathbf{v}),
\qquad y\in[0,1].
\label{eq:intro-conditional-distribution}
\end{equation}

In other words, for a fixed property profile \(\mathbf{v}\), the damage ratio remains variable even at a given hazard intensity \(x\). More generally, a probabilistic representation of \emph{vulnerability} is given by the mapping
\[
x\mapsto F_Y(\,\cdot\mid x,\mathbf{v}),
\]
which associates each possible value of the hazard intensity with the corresponding conditional distribution of relative damage outcomes, thereby characterising the inherent variability in those outcomes.

A vulnerability, or impact, curve summarises the central tendency of this conditional distribution. In particular, it is the function \(x\mapsto \mathrm{Vul}(x;\mathbf{v})\), where
\begin{equation}
\mathrm{Vul}(x;\mathbf{v})
=
\mathbb{E}[Y\mid X=x,\mathbf{v}].
\label{eq:intro-vulnerability}
\end{equation}

A fragility curve instead gives the conditional probability that relative damage reaches or exceeds a selected threshold \(\delta\in(0,1]\). Thus, for fixed \(\delta\), it is the function \(x\mapsto \mathrm{Frag}(x;\mathbf{v},\delta)\), where
\begin{equation}
\mathrm{Frag}(x;\mathbf{v},\delta)
=
\mathbb{P}(Y\geq\delta\mid x,\mathbf{v})
=
1-F_Y(\delta^{-}\mid x,\mathbf{v}),
\label{eq:intro-fragility}
\end{equation}
where,
\(
F_Y(\delta^{-}\mid x,\mathbf{v})
=
\lim_{y\uparrow\delta}F_Y(y\mid x,\mathbf{v})
=
\mathbb{P}(Y<\delta\mid x,\mathbf{v})
\)
denotes the left limit of the conditional distribution function at \(\delta\).

Vulnerability and fragility curves are therefore two functionals of the same underlying conditional damage distribution. The former traces its conditional mean as the hazard index \(x\) varies, whereas the latter traces a selected conditional survival probability. Both are lower-dimensional summaries, or slices, of the more general distributional object $F_Y$. In practice, depth--damage curves are often calibrated as monotone functions of depth, while fragility analysis is usually carried out for a discrete set of thresholds $\delta$ or damage states \citep{SuMaCh13,BaPiGu19}.

Within this conventional framework, flood damage models, whether synthetic or empirical, often represent vulnerability through a deterministic function of only a few inputs--typically a hazard measure such as inundation depth and, at most, a limited set of exposure or building characteristics--thereby producing a single representative damage estimate \citep{Pe14,ThOlKrKoMe08,MeKrScTh10}. This is useful for portfolio-level or average damage estimation, but it can be restrictive when individual damage distributions are highly variable, multi-modal, or influenced by interacting hazard, structural, and spatial factors. Even when probabilistic assumptions are introduced, they are often imposed through a single, simple parametric family, such as a Beta distribution whose parameters depend mainly on inundation depth \citep{EgVaHo08,ChWaDeLi19,Wu21}. Although convenient, this specification may be too restrictive to represent non-negligible probabilities of observing either no damage or a total loss, complex or multimodal distributional shapes, and heterogeneity across otherwise similar properties. To examine these restrictions more closely, Section~\ref{GAMLSS Flood} further examines these restrictions through a sequence of structured parametric fits, providing motivation for a more flexible distributional specification.

Over the past two decades, empirical flood loss surveys and administrative claims datasets have improved the ability to examine these vulnerability relationships at the building level. New and updated datasets, such as HOWAS for Germany and Europe \citep[e.g.,][]{Ke20}, reflect increasing efforts to record damage together with hazard and building characteristics. For the United States, the NFIP (National Flood Insurance Program) redacted claims dataset provides a large source of claim-level flood loss observations. Using these data, \citet{Wi20} evaluate widely used U.S. federal depth-damage functions, including curves compiled by the U.S. Army Corps of Engineers and the former Federal Insurance Administration. These curves are deterministic vulnerability functions that map depth to a single relative damage estimate for each building class, consistent with Equation~\eqref{eq:intro-vulnerability}. \citet{Wi20} show substantial discrepancies between these curves and observed insured losses. Their analysis indicates that property vulnerability can vary considerably even at similar inundation depths, and that empirical damage distributions often display dispersion and tail behaviour that are not adequately represented by a single deterministic depth--damage curve.

This issue is especially relevant for flood insurance at the individual-property level, where underwriting, pricing, and product design increasingly rely on exposure-specific risk assessment rather than average damage alone. In indemnity-based flood insurance, property characteristics and loss uncertainty inform underwriting and pricing directly. In parametric flood insurance, where payouts are determined by a pre-specified flood-related index rather than assessed post-event damage, the same vulnerability information can help calibrate trigger and payout schedules so that payouts better align with losses across property profiles \citep{FloodFlash2024,HuSh26}. These developments motivate empirical flood vulnerability models calibrated from claim-level observations and capable of representing uncertainty across possible damage outcomes.

In this paper, we define vulnerability as the susceptibility to flood damage given reported hazard intensity and asset characteristics. Our focus is therefore on modelling the full conditional distribution \(F_Y(\,\cdot\mid x,\mathbf{v})\), conditional on flood depth and a broader set of relevant property-level and contextual covariates, rather than only point estimates or selected exceedance probabilities of relative damage. We seek a more comprehensive modelling framework that can more accurately characterise the full probabilistic properties and heterogeneity of flood damage.

\subsection{Statement of contributions}

Our contributions are as follows. First, we develop distributional models for \emph{property-level} flood vulnerability to be fitted on large-scale empirical insurance claims data. The focus is on aleatoric uncertainty: the intrinsic variability of damage at a given inundation depth \emph{and} asset configuration. In particular, we propose a spatial mixture density network for property-level flood vulnerability. It models the full conditional damage distribution using an inflated-Beta mixture whose parameters depend on building and spatial covariates. We motivate this specification through distributional diagnostics based on structured regressions under Gaussian, truncated-Gaussian, and 1-inflated Beta assumptions. These diagnostics highlight the importance of explicitly representing the probability of zero or total loss and the limitations of a single continuous kernel in capturing damage variability at a given inundation depth.

Second, we shift from indirect threshold-based calibration of fragility curves to direct estimation of the conditional damage distribution in Equation~\eqref{eq:intro-conditional-distribution}.  The framework retains the standard inputs of empirical damage models, such as reported inundation depth and property attributes, while adding spatial and flood zone contexts, as well as information derived from flood-policy and building-code histories to reflect possible differences in construction standards. Vulnerability curves, fragility curves and surfaces, depth--damage densities, and quantile profiles are then obtained as functionals of the fitted model. Because all outputs are derived from the same fitted conditional model, vulnerability, fragility, density, and quantile summaries remain internally coherent across property profiles, construction-standard contexts, and locations. The framework provides greater generalisation across vulnerability and risk measures, as it avoids the need to calibrate separate models for individual quantities of interest.

Third, we implement the framework using a large-scale insurance claims dataset. In doing so, we build on \citet{Wi20}, who identify probabilistic vulnerability modelling as a promising direction when richer property-level and geographic information becomes available. We evaluate model performance against conventional class-based fragility/vulnerability curves and non-spatial models. The fitted models achieve strong out-of-sample predictive performance despite limitations in hazard resolution, construction detail, and spatial precision, which are examined explicitly in the empirical analysis and discussion. The fitted models recover familiar vulnerability summaries used in catastrophe-modelling practice, but also reveal materially different mean-damage and exceedance predictions within broad building classes once richer covariate information is incorporated.

\subsection{Structure of the paper}

The remainder of the paper is organised as follows. Section~2 develops the proposed spatial mixture density network and introduces the corresponding distributional framework, including how familiar vulnerability and fragility curves arise as functionals of a fitted conditional damage distribution. Section~3 applies the framework to the NFIP case study, using structured GAMLSS fits as distributional diagnostics and comparing the proposed spatial MDNs with conventional fragility curves and non-spatial MDN benchmarks. Section~4 discusses the main findings and implications for flood vulnerability modelling and insurance applications and outlines directions for future work. Section~5 concludes the paper. Additional details and extended comparisons are provided in the appendices.

\section{Spatial mixture density network model}

\subsection{Distributional regression framework}

Distributional regression provides the methodological framework for modelling the conditional damage distribution introduced in Equation~\eqref{eq:intro-conditional-distribution}. It allows multiple properties, or the full distribution function, of the conditional distribution to vary with observed covariates \citep[e.g.,][]{Kl24}. This is particularly useful for property-level flood vulnerability.

Distributional regression typically involves two related but distinct choices. Firstly, an \emph{observation model} choice determines how the conditional law of \(Y\) is represented, either directly through its cumulative probability distribution or density function, or indirectly through parameters or other features of the distribution. The model can then be written generically as
\begin{equation}
\mathcal{M}_{\boldsymbol{\omega}}:
\mathbf{x}\mapsto F_Y(\,\cdot\mid\mathbf{x}),
\label{eq:dist-reg-map}
\end{equation}
where \(\mathcal{M}_{\boldsymbol{\omega}}\) denotes a fitted regression mapping from covariates $\mathbf{x}$ with model parameters \(\boldsymbol{\omega}\). Then the \emph{predictor structure} choice determines how the covariates vary the distribution. 

Structured regression methods such as generalized linear model \citep{NeWe72}, quantile regression \citep{KoBa78,Yu01,ReFuDu11} and generalized additive models for location, scale, and shape \citep{RiSt05,StRi07} commonly use an additive predictor structure (with possible transformation via link functions), while more flexible alternatives such as recent deep learning approaches replace or complement this structure with a neural network mapping \citep{ScWu19}.

\subsection{Model overview}

We now formally introduce the proposed model framework. The proposed model assumes a finite mixture of \((0,1)\)-inflated Beta distribution kernels or components. The Beta components respect the bounded support of relative damage \citep{EgVaHo08}, while explicit probability masses accommodate observations at no damage and total loss. Using multiple mixture components provides additional distributional flexibility for capturing the substantial within-depth heterogeneity often observed in flood damage at individual level \citep{Wi20}.

For the predictor structure, we use a deep neural network that allows the mixture weights, Beta parameters, and boundary-inflation probabilities to vary jointly with the observed inputs. This provides a flexible representation of nonlinear effects and interactions among depth, property characteristics and spatial information. The resulting model is therefore a mixture density network (MDN; \citealp{Bi94}). Similar mixture-based deep distributional models have become increasingly relevant in actuarial science for modelling claim severity and reserving \citep{DeLiWu21, AlAvTaWo22, AvDoLaWo26}. Our proposed spatial MDN adapts this approach to property-level flood damage with a spatial component.

\subsubsection{Inflated-Beta mixture for relative damage}

For mixture component \(m\) and \(y\in(0,1)\), the continuous part follows a Beta density,
\begin{equation}
B_m(y\mid \alpha_m,\beta_m)
=\frac{\Gamma(\alpha_m+\beta_m)}{\Gamma(\alpha_m)\Gamma(\beta_m)}
y^{\alpha_m-1}(1-y)^{\beta_m-1}.
\label{eq:beta-density}
\end{equation}
The corresponding inflated component combines this interior density with boundary masses at \(0\) and \(1\). Conditional on covariates \(\tilde{\mathbf{x}}\), the full predictive density/mass function is
\begin{equation}
\begin{aligned}
f_Y(y\mid\tilde{\mathbf{x}})
=&\sum_{m=1}^{M}\pi_m(\tilde{\mathbf{x}})
\Big[\xi_{0,m}(\tilde{\mathbf{x}})\mathbb{I}\{y=0\}
+\xi_{c,m}(\tilde{\mathbf{x}})B_m\{y\mid \alpha_m(\tilde{\mathbf{x}}),\beta_m(\tilde{\mathbf{x}})\}\mathbb{I}\{0<y<1\} \\
&\hspace{36mm}+\xi_{1,m}(\tilde{\mathbf{x}})\mathbb{I}\{y=1\}\Big].
\end{aligned}
\label{eq:inflated-beta-mixture}
\end{equation}
Here \(\pi_m\) is the weight of the \(m\)-th mixture component, while \(\xi_{0,m}\), \(\xi_{c,m}\), and \(\xi_{1,m}\) are the component-specific probabilities assigned to no damage, the continuous partial-damage component, and total loss, respectively. Empirical justification for this model choice is also discussed in Section~\ref{Model results}. 

The remaining task is to specify how the covariates predict the mixture weights, the Beta shape parameters, and the inflation probabilities.

\subsubsection{Spatial encoders and embeddings}

For flood damage observation \(i\), let \(x_i\) denote reported inundation depth and let \(\mathbf{v}_i\) denote the vector collecting the non-spatial property characteristics included in a given flood damage model specification. Define \(\mathbf{x}_i=(x_i,\mathbf{v}_i^{\top})^{\top}\in\mathbb{R}^{p}\). In addition, let \(z_i\in\{1,\ldots,K\}\) denote a certain grouped flood-zone category and let \(\mathbf{s}_i\in\mathbb{R}^{2}\) denote the spatial coordinate (could be coarsened). The zone and coordinate inputs are mapped to learned representations before being combined with \(\mathbf{x}_i\), allowing categorical and continuous spatial information to enter the model without treating them as raw, unconstrained covariates in the original space.

For the categorical spatial/flood-risk class \(z_i\), we use a learned embedding
\begin{equation}
\phi(z_i)\in\mathbb{R}^{d_z},
\label{eq:zone-embedding}
\end{equation}
which may be interpreted as a low-dimensional vector representation of the zone category. In practice, this is implemented through an embedding layer, optionally followed by a nonlinear transformation. Learned embedding layers provide compact representations of discrete categorical inputs and are widely used in neural-network prediction tasks as an alternative to high-dimensional one-hot encoding for tabular data \citep{GuBe16,ShSh23}. If \(\mathbf{e}_{z_i}\) denotes the one-hot representation of category \(z_i\), a simple form can be
\begin{equation}
\phi(z_i)=a(W_e\mathbf{e}_{z_i}+\mathbf{b}_e),
\label{eq:zone-embedding-map}
\end{equation}
where \(W_e\) and \(\mathbf{b}_e\) are learned parameters and \(a(\cdot)\) is an activation function.

For coordinates \(\mathbf{s}_i=(\mathrm{lat}_i,\mathrm{lon}_i)\), we use a coordinate encoder
\begin{equation}
\psi(\mathbf{s}_i)\in\mathbb{R}^{d_s}.
\label{eq:coord-encoder}
\end{equation}
This may be constructed in two alternative ways. One option is to encode coordinates through Fourier feature mappings, which transform low-dimensional spatial inputs into sinusoidal basis expansions that help neural networks represent complex spatial variation \citep{TaSrMi20}:
\begin{equation}
\gamma(\mathbf{s})=\bigl[\cos(2\pi B\mathbf{s}),\ \sin(2\pi B\mathbf{s})\bigr],
\label{eq:fourier-features}
\end{equation}
where \(B\) is a frequency matrix and the transformed features are passed onward to the main network. A second option is a small multilayer feedforward network applied directly to the coordinates, for example
\begin{equation}
\psi(\mathbf{s})=a_s^{(1)}\!\left(W_2\,a_s^{(2)}(W_1\mathbf{s}+\mathbf{b}_1)+\mathbf{b}_2\right).
\label{eq:coord-mlp}
\end{equation}
Similar method for representing spatial information has been adopted in other areas of actuarial research. In geographic ratemaking, for example, \citet{BlCoLaMa22} use a convolutional neural network to learn spatial embeddings from census data. Both methods produce a smooth feature representation of space that can be combined with the remaining inputs from a flood damage dataset.

The final augmented input vector is therefore
\begin{equation}
\tilde{\mathbf{x}}_i=
\big[\,\mathbf{x}_i^{\top},\ \phi(z_i)^{\top},\ \psi(\mathbf{s}_i)^{\top}\,\big]^{\top}
\in\mathbb{R}^{p+d_z+d_s}.
\label{eq:augmented-input}
\end{equation}

\subsubsection{MDN and mixture parameterisation}

Given the augmented input \(\tilde{\mathbf{x}}\), we consider a standard feedforward neural network that maps the combined hazard, building, zone, and spatial information to the mixture weights, Beta shape parameters, and boundary probabilities. It therefore produces the complete parameter vector of the conditional distribution of the damage outcome rather than a single mean, probability, or quantile.

Formally, the model defines a map
\begin{equation}
\mathcal{M}_{\boldsymbol{\omega}}:\tilde{\mathbf{x}}\mapsto
\Big(\pi_{1:M}(\tilde{\mathbf{x}}),\alpha_{1:M}(\tilde{\mathbf{x}}),\beta_{1:M}(\tilde{\mathbf{x}}),\xi_{0,c,1;1:M}(\tilde{\mathbf{x}})\Big),
\label{eq:spatial-mdn-map}
\end{equation}
where \(M\) is the number of mixture components and \(\xi_{0,c,1;1:M}\) denotes the component-specific probabilities assigned to the point mass at \(0\), the continuous Beta part, and the point mass at \(1\).

Letting \(\mathbf{h}^{(0)}=\tilde{\mathbf{x}}\), the hidden layers are computed recursively as
\begin{equation}
\mathbf{h}^{(\ell)}=a^{(\ell)}\!\left(W^{(\ell)}\mathbf{h}^{(\ell-1)}+\mathbf{b}^{(\ell)}\right),
\qquad \ell=1,\dots,L,
\label{eq:hidden-layers}
\end{equation}
where \(W^{(\ell)}\) and \(\mathbf{b}^{(\ell)}\) are weight matrices and bias vectors, and \(a^{(\ell)}(\cdot)\) is the activation function at layer \(\ell\). After the final hidden layer, the network produces a vector of raw outputs
\begin{equation}
\mathbf{z}=W^{(L+1)}\mathbf{h}^{(L)}+\mathbf{b}^{(L+1)}.
\label{eq:raw-mdn-outputs}
\end{equation}
These raw outputs are transformed so that they satisfy the constraints required for a valid mixture model.

First, the component weights must be positive and sum to one. We use a softmax transformation:
\begin{equation}
\pi_m(\tilde{\mathbf{x}})=
\frac{\exp\{z_m^{(\pi)}\}}{\sum_{r=1}^{M}\exp\{z_r^{(\pi)}\}},
\qquad
\sum_{m=1}^M \pi_m(\tilde{\mathbf{x}})=1.
\label{eq:mixture-weights}
\end{equation}
Second, the Beta shape parameters must be positive. We use a commonly adopted positive link such as the softplus function,
\begin{equation}
\operatorname{softplus}(u)=\log\{1+\exp(u)\},
\label{eq:softplus}
\end{equation}
so that
\begin{equation}
\alpha_m(\tilde{\mathbf{x}})=\operatorname{softplus}\{z_m^{(\alpha)}\},
\qquad
\beta_m(\tilde{\mathbf{x}})=\operatorname{softplus}\{z_m^{(\beta)}\}.
\label{eq:beta-parameters}
\end{equation}
Third, within each component, the probabilities assigned to no damage, partial damage, and total loss must be positive and sum to one. We again use a softmax transform:
\begin{equation}
(\xi_{0,m}(\tilde{\mathbf{x}}),\xi_{c,m}(\tilde{\mathbf{x}}),\xi_{1,m}(\tilde{\mathbf{x}}))
=
\operatorname{softmax}\{z_m^{(0)},z_m^{(c)},z_m^{(1)}\},
\label{eq:inflation-probabilities}
\end{equation}
so that
\begin{equation}
\xi_{0,m}(\tilde{\mathbf{x}})+\xi_{c,m}(\tilde{\mathbf{x}})+\xi_{1,m}(\tilde{\mathbf{x}})=1.
\label{eq:inflation-sum}
\end{equation}

This parameterisation separates the sources of variation in the predictive distribution. The mixture weights \(\pi_m\) govern how much each component contributes overall; the Beta parameters \((\alpha_m,\beta_m)\) determine the interior shape of each component on \((0,1)\); and the inflation probabilities \((\xi_{0,m},\xi_{c,m},\xi_{1,m})\) control the mass assigned to no damage, partial damage, and total loss. Together, these outputs allow the conditional distribution to vary flexibly across covariate configurations.

\vspace{3mm}
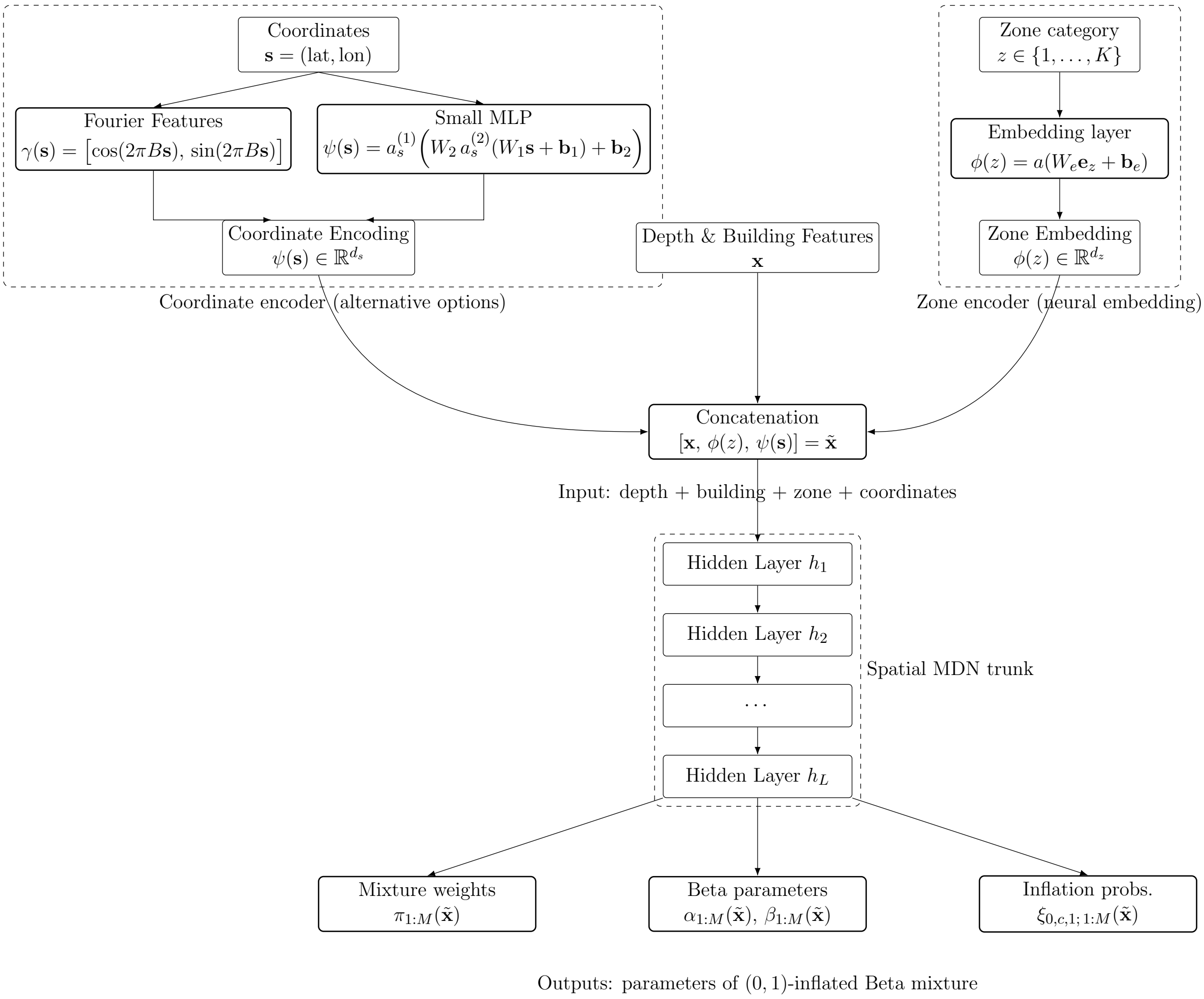
\begin{figure}[htb]
\centering
\resizebox{0.95\textwidth}{!}{%
\begin{tikzpicture}[
  >=Latex,
  font=\fontsize{13pt}{15pt}\selectfont,
  io/.style={
    draw, rounded corners=2pt,
    minimum width=34mm, minimum height=8mm,
    align=center, fill=white
  },
  block/.style={
    draw, rounded corners=3pt, thick,
    minimum width=46mm, minimum height=11mm,
    align=center, fill=white
  },
  layer/.style={
    draw, rounded corners=2pt,
    minimum width=40mm, minimum height=9mm,
    align=center, fill=white
  },
  note/.style={align=center}
]

\begin{scope}[xshift=-85mm]

\node[io] (coords) at (0,0)
  {Coordinates\\$\mathbf{s}=(\mathrm{lat},\mathrm{lon})$};

\node[block] (fourier) at (-35mm,-20mm)
  {Fourier Features\\[1mm]
  $\displaystyle
  \gamma(\mathbf{s})=
  \bigl[\cos(2\pi B\mathbf{s}),\,\sin(2\pi B\mathbf{s})\bigr]
  $};

\node[block] (mlp) at (35mm,-20mm)
  {Small MLP\\[1mm]
  $\displaystyle
  \psi(\mathbf{s})=
  a_s^{(1)}\!\left(
  W_2\,a_s^{(2)}(W_1\mathbf{s}+\mathbf{b}_1)+\mathbf{b}_2
  \right)
  $};

\node[io] (psiTop) at (0,-43mm)
  {Coordinate Encoding\\$\psi(\mathbf{s})\in\mathbb{R}^{d_s}$};

\draw[->] (coords.south) -- (fourier.north);
\draw[->] (coords.south) -- (mlp.north);

\draw[->]
  (fourier.south)
  |- ([xshift=-10mm]psiTop.north);

\draw[->]
  (mlp.south)
  |- ([xshift=10mm]psiTop.north);

\node[
  draw, dashed, rounded corners=4pt,
  fit=(coords)(fourier)(mlp)(psiTop),
  inner sep=7pt,
  label={[note]below:Coordinate encoder (alternative options)}
] (coordPanel) {};

\end{scope}

\begin{scope}[xshift=72mm]

\node[io] (zoneCat) at (0,0)
  {Zone category\\$z\in\{1,\dots,K\}$};

\node[block] (embLayer) at (0,-22mm)
  {Embedding layer\\[1mm]
  $\displaystyle
  \phi(z)=a\!\left(W_e\mathbf{e}_z+\mathbf{b}_e\right)
  $};

\node[io] (phiTop) at (0,-43mm)
  {Zone Embedding\\$\phi(z)\in\mathbb{R}^{d_z}$};

\draw[->] (zoneCat.south) -- (embLayer.north);
\draw[->] (embLayer.south) -- (phiTop.north);

\node[
  draw, dashed, rounded corners=4pt,
  fit=(zoneCat)(embLayer)(phiTop),
  inner sep=7pt,
  label={[note]below:Zone encoder (neural embedding)}
] (zonePanel) {};

\end{scope}


\node[io] (xTrunk) at (8mm,-43mm)
  {Depth \& Building Features\\$\mathbf{x}$};

\node[block] (concat) at (8mm,-82mm)
  {Concatenation\\
  $[\mathbf{x},\,\phi(z),\,\psi(\mathbf{s})]=\tilde{\mathbf{x}}$};

\draw[->] (xTrunk.south) -- (concat.north);

\draw[->]
  (psiTop.south)
  to[out=-75,in=180]
  (concat.west);

\draw[->]
  (phiTop.south)
  to[out=-105,in=0]
  (concat.east);

\node[note] at (8mm,-95mm)
  {Input: depth + building + zone + coordinates};


\node[layer] (h1) at (8mm,-110mm) {Hidden Layer $h_1$};
\node[layer] (h2) at (8mm,-125mm) {Hidden Layer $h_2$};
\node[layer] (hdots) at (8mm,-140mm) {$\cdots$};
\node[layer] (hL) at (8mm,-155mm) {Hidden Layer $h_L$};

\draw[->] (concat.south) -- (h1.north);
\draw[->] (h1.south) -- (h2.north);
\draw[->] (h2.south) -- (hdots.north);
\draw[->] (hdots.south) -- (hL.north);

\node[
  draw, dashed, rounded corners=4pt,
  fit=(h1)(h2)(hdots)(hL),
  inner sep=5pt,
  label={[note]right:Spatial MDN trunk}
] (trunkbox) {};


\node[block] (weights) at (-62mm,-182mm)
  {Mixture weights\\$\pi_{1{:}M}(\tilde{\mathbf{x}})$};

\node[block] (shapes) at (8mm,-182mm)
  {Beta parameters\\$\alpha_{1{:}M}(\tilde{\mathbf{x}}),\,\beta_{1{:}M}(\tilde{\mathbf{x}})$};

\node[block] (infl) at (78mm,-182mm)
  {Inflation probs.\\$\xi_{0,c,1;\,1{:}M}(\tilde{\mathbf{x}})$};

\draw[->] (hL.south) -- (shapes.north);
\draw[->] (hL.south west) -- (weights.north);
\draw[->] (hL.south east) -- (infl.north);

\node[note] at (8mm,-199mm)
  {Outputs: parameters of $(0,1)$-inflated Beta mixture};

\end{tikzpicture}%
}
\caption{Spatial mixture density network (MDN) for flood damage. The coordinate encoder and zone encoder are shown at the top, with their learned outputs feeding directly into the concatenated input of the main MDN trunk. The trunk maps depth, building features, zone, and coordinate information to the parameters of a $(0,1)$-inflated Beta mixture for the damage ratio.}
\label{fig:spatial-mdn-architecture}
\end{figure}

Training proceeds by maximum likelihood. Given training observations \(\{(y_i,\tilde{\mathbf{x}}_i)\}_{i=1}^{n_{\mathrm{train}}}\), the model parameters \(\boldsymbol{\omega}\) are estimated by minimising the negative log-likelihood
\begin{equation}
\mathcal{L}(\boldsymbol{\omega})
=-\sum_{i=1}^{n_{\mathrm{train}}}
\log f_Y(y_i\mid\tilde{\mathbf{x}}_i).
\label{eq:mdn-nll}
\end{equation}
The data are partitioned into training, validation, and test sets. In implementation, we hold out a test set for final evaluation. The remaining data are then split into a training subset and a validation subset. Model parameters \(\boldsymbol{\omega}\) are estimated by minimising \eqref{eq:mdn-nll} on the training subset, while validation performance is used to monitor out-of-sample loss, select hyperparameters, and apply early stopping. Final predictive performance is reported on the held-out test set, which is not used for either parameter estimation or model selection.

In this way, the entire predictive distribution is learned end-to-end from the data, rather than being assembled or manually recovered from separately calibrated vulnerability or fragility curves.

Figure~\ref{fig:spatial-mdn-architecture} summarises the overall architecture.

\subsection{Model-derived outputs from the spatial MDN}

A key strength of the model is that, once trained, it defines the entire conditional distribution \(F_Y(\,\cdot\mid\tilde{\mathbf{x}})\) for any covariate vector \((\mathbf{x},z,\mathbf{s})\). While this provides detailed information, in practice it is sometime convenient to also consider lower-dimensional summaries that are directly comparable to traditional vulnerability tools. We obtain these model-derived outputs by conditioning on selected covariates and extracting functionals of the predictive mixture.

Throughout, we focus on three families of outputs:
\begin{enumerate}
  \item depth--damage densities: \(y\mapsto f_Y(y\mid d,\mathbf{v},z,\mathbf{s})\),
  \item fragility curves and surfaces: \(d\mapsto \mathbb{P}(Y\geq \delta\mid d,\mathbf{v},z,\mathbf{s})\),
  \item quantile profiles: \(d\mapsto q_\tau(d;\mathbf{v},z,\mathbf{s})\) for level \(\tau\in(0,1)\).
\end{enumerate}
Here \(d\) denotes inundation depth and \(\mathbf{v}\) collects the remaining non-spatial property-level covariates, including building attributes. Fixing \((\mathbf{v},z,\mathbf{s})\) reduces the full spatial model to a one-dimensional object in depth; fixing \(d\) instead yields a conditional distribution in \(y\) that can be visualised directly via these outputs. A few illustrative benchmark plots are provided in Appendix~\ref{MDN benchmark plots}; the main empirical analysis and model evaluation in Section~\ref{Model results} are carried out for the Florida case study.

\subsubsection{Depth--damage densities}

For a given building class \(\mathbf{v}\), zone \(z\), and location \(\mathbf{s}\), we define the conditional density slice at depth \(d\) as
\begin{equation}
f_Y(y\mid d,\mathbf{v},z,\mathbf{s})
:=
f_Y\!\left(y\mid\tilde{\mathbf{x}}(d,\mathbf{v},z,\mathbf{s})\right),
\label{eq:density-slice}
\end{equation}
where \(\tilde{\mathbf{x}}(d,\mathbf{v},z,\mathbf{s})\) is the covariate vector with depth fixed to \(d\) and other variables set to \((\mathbf{v},z,\mathbf{s})\). The resulting density can be plotted against empirical histograms over a chosen depth grid.

These density outputs localise the model to a particular asset type and site, highlighting how the entire shape of the damage distribution changes with depth. For example, they can show shifts in mass at zero or full damage, changes in skewness, and the emergence of multiple modes. In contrast to a single depth--damage curve, predictive densities reveal both spread and tail behaviour at each depth level and how these respond to elevation, number of floors, zone, and location. Once the spatial MDN is trained, no further calibration or curve fitting is required.

\subsubsection{Fragility curves and surfaces}

As in conventional vulnerability analysis, fragility is represented by threshold exceedance probabilities. In the spatial MDN, these are obtained directly from the fitted conditional distribution. For a threshold \(\delta\in(0,1]\) and covariates \((d,\mathbf{v},z,\mathbf{s})\), we set
\begin{equation}
\begin{aligned}
\mathrm{Frag}(d;\mathbf{v},z,\mathbf{s},\delta)
&=
\mathbb{P}(Y\geq \delta\mid d,\mathbf{v},z,\mathbf{s}) \\
&=
1-F_Y(\delta^{-}\mid d,\mathbf{v},z,\mathbf{s}) \\
&=
\int_{\delta}^{1}
f_Y^{(c)}(y\mid d,\mathbf{v},z,\mathbf{s})\,dy
+
\mathbb{P}(Y=1\mid d,\mathbf{v},z,\mathbf{s}),
\end{aligned}
\label{eq:mdn-fragility}
\end{equation}
where \(f_Y^{(c)}(\,\cdot\mid d,\mathbf{v},z,\mathbf{s})\) denotes the continuous Beta-mixture density on \((0,1)\). The integral can be evaluated numerically using the Beta CDFs of the mixture components, while the final term accounts for the point mass at total loss; detailed pseudocode is given in Appendix~\ref{algorithm}. For fixed \((\mathbf{v},z,\mathbf{s})\) and threshold \(\delta\), the map \(d\mapsto\mathrm{Frag}(d;\mathbf{v},z,\mathbf{s},\delta)\) yields a one-dimensional fragility curve comparable to conventional probit/lognormal curves. Allowing both \(d\) and one building feature, such as number of stories, to vary produces fragility surfaces.

These outputs connect the spatial MDN back to established vulnerability and fragility practice. Fragility curves at selected thresholds can be used in frameworks that require exceedance probabilities as functions of depth, while multivariate surfaces visualise the combined effect of depth and building characteristics. Importantly, fragilities are derived from the full predictive distribution and inherit the flexibility of the fitted mixture model. No additional fragility-specific link function needs to be calibrated for each damage state.

\subsubsection{Predictive quantiles}

For risk management and pricing, quantiles of the damage distribution are often more informative than the mean. Given covariates \(\tilde{\mathbf{x}}\) and level \(\tau\in(0,1)\), the conditional quantile is
\begin{equation}
q_\tau(\tilde{\mathbf{x}})=
\inf\{q\in[0,1]:F_Y(q\mid\tilde{\mathbf{x}})\geq\tau\}.
\label{eq:conditional-quantile}
\end{equation}
The CDF \(F_Y(\,\cdot\mid\tilde{\mathbf{x}})\) is obtained from the mixture of Beta CDFs together with the boundary masses. Solving \(F(q)=\tau\) can be done by bisection or another root-finding scheme on \([0,1]\); a generic numerical algorithm is provided in Appendix~\ref{algorithm}.

Depth--quantile profiles are obtained by varying \(d\) on a grid while keeping \((\mathbf{v},z,\mathbf{s})\) fixed:
\begin{equation}
d\mapsto q_\tau(d;\mathbf{v},z,\mathbf{s}).
\label{eq:depth-quantile-profile}
\end{equation}
Families of such curves or maps, for example \(\tau\in\{0.1,0.5,0.9\}\), provide a tail-aware extension of traditional depth--damage relationships. Comparing quantile profiles across \((\mathbf{v},z,\mathbf{s})\) can also show how the upper tail changes with building characteristics, construction features, flood zone, and spatial location. Once the spatial MDN is trained, these quantiles are generated numerically from a fixed model without additional depth-specific calibration.

\subsubsection{Summary}

Overall, the spatial MDN provides a single high-dimensional predictive distribution from which a range of lower-dimensional, interpretable vulnerability outputs are extracted by conditioning. These include depth--damage densities, fragility curves and surfaces, and quantile profiles. Each output can be aligned with quantities used in conventional CAT and vulnerability models, but they are coherent in the sense that they are all functionals of the same underlying distributional regression.

\section{Florida NFIP case study and comparative analysis}\label{Model results}
After introducing the modelling framework, this section presents our main empirical results to demonstrate the application to assessing flood vulnerability in the U.S. context.

\subsection{NFIP redacted claims dataset}

We focus on the NFIP (National Flood Insurance Program) redacted claims dataset (v2) \citep{FEMA24} as the primary source of building-level flood losses and associated attributes. Among several candidate datasets (e.g., SHELDUS; HOWAS \citep{Ke20}), NFIP offers the building-level granularity required for individual-level vulnerability modelling.

The raw NFIP file contains over two million records. A detailed description of the data and its usage is provided in Appendix~\ref{app:nfip-data}. Prior to modelling, we perform systematic cleaning consistent with recent empirical work (e.g., \citealp{Wi20}), addressing missing and erroneous fields, and restricting to policy types and coverage forms that admit a consistent damage definition. Relative damage ratios are computed from monetary damage and property value, yielding $Y \in [0,1]$ as the primary response. Data are then partitioned into training, validation, and test sets, with all model comparisons based on identical splits.

In this paper, we mainly focus on analysis with residential structures, although we do extend our results to non-residential data as well (see Appendix~\ref{app:nonres}). We begin by considering representative subgroups: 1-story non-elevated, 1-story elevated, 2-story non-elevated, 2-story elevated, \(\geq3\)-story non-elevated, and \(\geq3\)-story elevated. These categories provide large within-class samples for depth--damage distributional modelling and for conditional comparisons (elevated vs.\ non-elevated, change in floors).

Beyond the basic building classes, the NFIP file includes additional vulnerability- and policy-relevant attributes, including flood-zone information, limited information on coverage limits and deductibles, construction year as well as indicator of whether construction occurred before or after the community's initial Flood Insurance Rate Map (FIRM) became effective. We refer to the resulting categories as pre-FIRM and post-FIRM construction status. In combination, these data fields allow us to model heterogeneity not only across structural types (e.g., number of floors, elevation) but also across the NFIP flood zones used to rate the policies and construction standard contexts, as proxied by pre-/post-FIRM and construction-era indicators. To address sparsity but also ensure adequate representation, we harmonise the raw NFIP flood zone codes, consistent with zone renaming in 1980s:

\begin{table}[H]
\centering
\begin{tabular}{||c c c||}
\hline
\textbf{Original Zones} & \textbf{Group} & \textbf{Description}  \\ [0.5ex]
\hline\hline
A, AE, A1--A30 & A & Special Flood Hazard Area --- w/ or w/o Base Flood Elevation \\
\hline
A99 & A99 & SFHA with flood protection project (e.g., levee)  \\
\hline
AH, AHB & AH & Shallow flooding (ponding)  \\
\hline
AO, AOB & AO & Shallow flooding (sheet flow)  \\
\hline
V, VE, V1--V30 & V & Velocity hazard flood zones (e.g., coastal)  \\
\hline
X, B, C & X & Moderate to Minimal flood risk  \\
\hline
D & D & Possible flood risk (uncertainty)  \\
\hline
AR, AR/... & AR & Restoration area (decertified protection systems)  \\
\hline
Others & Other & Very rare or legacy zones (little data) \\
\hline
\hline
\end{tabular}
\caption{NFIP rated flood zones}
\label{tab:zone codes}
\end{table}

The NFIP data have previously been used to evaluate the adequacy of depth--damage relationships. \citet{Wi20} document substantial uncertainty and mismatches between standard federal curves and observed losses. NFIP portfolio information also underpins the Florida Public Hurricane Loss Model (FPHLM) and Florida Public Flood Loss Model (FPFLM) \citep{FPFLM24}, where vulnerability modules produce fragility (exceedance) and vulnerability (mean loss) functions for regulatory and actuarial use. Our analysis is aligned with this practice: we use NFIP as a large-scale empirical basis for assessing and refining vulnerability functions, but we replace deterministic depth--damage relationships by fully distributional models.

At the same time, NFIP has important limitations as a stand-alone source of hazard and exposure information. Firstly, building materials and detailed construction features are not systematically recorded, limiting the direct inclusion of engineering-level vulnerability parameters. Secondly, the hazard description implicit in NFIP is incomplete: while depth and general cause-of-loss categories are available, key drivers such as event attribution (e.g., specific storm), rainfall vs.\ surge contributions, or local hydrodynamics (velocity, duration, contamination) are not fully resolved. Thirdly, for privacy reasons, NFIP coordinates are coarsened and can fall in a neighbouring county or even a neighbouring state \citep{FEMA24}, which affects fine-scale spatial interpretation.

These limitations mean that the NFIP data should not be interpreted as a complete engineering description of flood loss mechanisms. Nevertheless, the dataset remains valuable for the present purpose: it provides a large-scale empirical basis for assessing whether distributional vulnerability models can be calibrated from real loss data and used to recover interpretable vulnerability outputs. In the empirical analysis below, we focus on the Florida subset. This state-level focus is chosen to maintain a consistent spatial and flood-policy/building-code setting and to reduce complications arising from coarsened coordinates \citep{FEMA24} across state boundaries. The analysis therefore concentrates on what can be achieved by fully exploiting NFIP building-level damage, exposure, building characteristics, flood zone, and spatial information within the Florida sample.

\subsection{Conventional fragility analysis}

A conventional way to analyse flood vulnerability is via fragility curves, i.e., probabilities that the relative damage exceeds a fixed threshold as inundation depth varies. In the present study, we use conventional fragility analysis as an empirical benchmark against which the distributional models can later be compared.

For the conventional benchmark, fragility curves were calibrated separately for broad building classes defined by number of stories and elevation status. Following standard practice in the fragility literature \citep{ShFeLeNa00,SuMaCh13,BaPiGu19}, we selected a finite set of damage-ratio thresholds and, for each threshold, fitted a monotone exceedance curve as a function of inundation depth using maximum likelihood. In particular, exceedance probabilities were represented by a two-parameter lognormal/probit form, so that each fitted curve describes the probability of exceeding a given damage threshold at depth \(x\) for a fixed building class.

The fitted system of fragility curves was then converted into an approximate vulnerability curve by treating adjacent thresholds as bins of the conditional damage distribution and applying the law of total expectation. This provides a conventional class-based benchmark for both exceedance probabilities and mean damage. Full calibration details, the corresponding conversion to vulnerability curves, and the later comparison with the full distributional approaches are reported in Appendices~\ref{app:fragility-distribution} and~\ref{app:comparison-florida}.

\subsubsection{Empirical limitations of the conventional benchmark}

\begin{figure}[htb]
\begin{center}
 \includegraphics[width=0.49\textwidth]{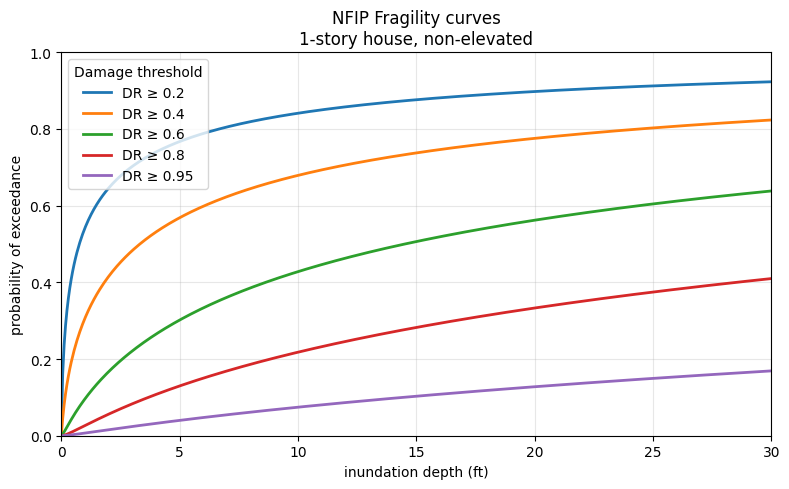}
\hspace{0.1mm}
 \includegraphics[width=0.49\textwidth]{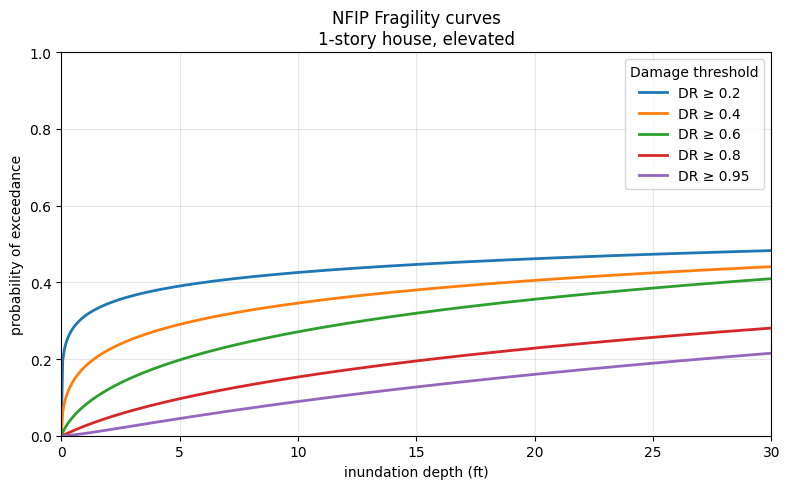}
\end{center}
\caption{\scriptsize{Calibrated fragility curves based on NFIP data (one-story houses); each curve plots the probability of damage exceeding threshold of roughly \(\delta_i \in \{20\%,40\%,60\%,80\%,95\%\}\) as a function of depth, with corresponding damage state.}}
\end{figure}

\begin{figure}[htb]
\begin{center}
 \includegraphics[width=0.49\textwidth]{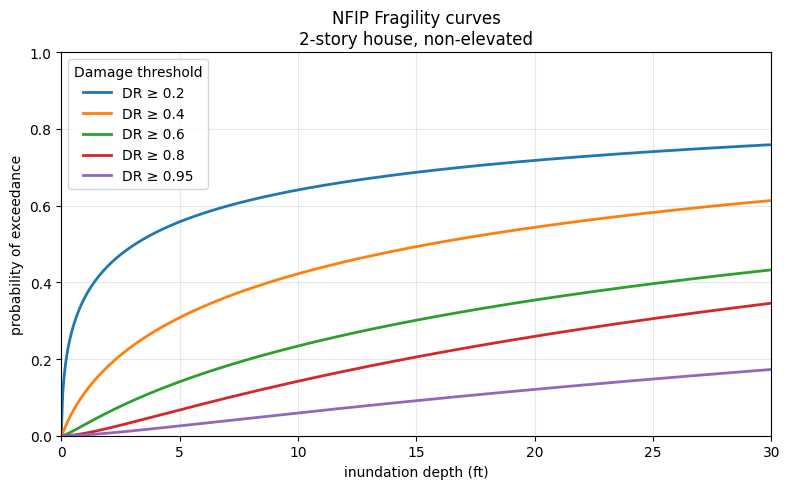}
\hspace{0.1mm}
 \includegraphics[width=0.49\textwidth]{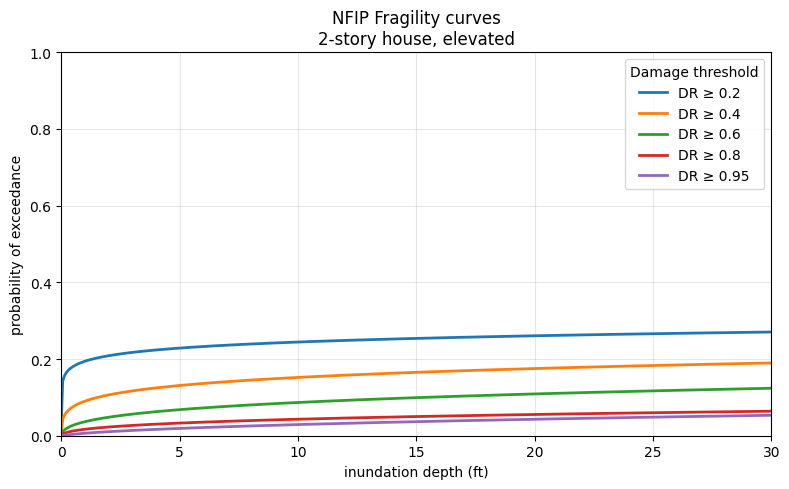}
\end{center}
\caption{\scriptsize{Calibrated fragility curves based on NFIP data (two-story houses); each curve plots the probability of damage exceeding threshold of roughly \(\delta_i \in \{20\%,40\%,60\%,80\%,95\%\}\) as a function of depth, with corresponding damage state.}}
\end{figure}

The figures above display the fitted fragility curve sets for different building classes. The curves are monotone in depth and generally preserve intuitive ordering across building classes, for example between elevated and non-elevated structures and between one- and multi-storey buildings. Higher-threshold curves lie below lower-threshold curves, indicating a coherent ordering of exceedance probabilities at the fitted thresholds.

However, although widely used in fragility analysis, the two-parameter lognormal/probit form is restrictive. It imposes a smooth monotone relationship in log-depth and therefore has limited ability to capture rapid increases in exceedance probabilities at shallow depths, plateauing behaviour, or more irregular tail patterns. The apparent spacing between curves is also partly driven by the chosen link function rather than by the empirical damage distribution alone.

In sparse high-depth regions, the fitted tail behaviour is governed mainly by the imposed functional form. Some curves saturate below one even at larger depths where exceedance probabilities for moderate damage thresholds may be expected to be high. Conversely, extrapolation beyond observed depths is determined by the parametric curve family rather than by empirical evidence.

Overall, the calibrated fragility curves provide useful class-level summaries, but the assumed shape is often too rigid to capture the heterogeneity observed within the same broad building class. Important variation associated with building age, flood zone, location, construction era, and FIRM-related construction context is averaged out. These limitations motivate the full distributional approaches considered in the following subsections.

\subsection{Structured distributional diagnostics with GAMLSS}
\label{GAMLSS Flood}

Before fitting the mixture models, we use structured parametric specifications to examine how the damage distribution varies with inundation depth. These serve as distributional diagnostics, assessing how accounting for bounded support and a point mass at total loss affects the fit and identifying patterns that remain difficult to capture. For comparability, we use a limited set of covariates which includes inundation depth, number of stories and elevation status; additional inputs are introduced in the MDN analysis.

Using the relative damage ratio defined in Eq.~\eqref{eq:intro-damage-ratio}, let
\begin{equation}
(\mathbf{x}^{\mathrm{G}}_i)^\top
=
\bigl(x_{i,1},(\mathbf{v}^{\mathrm{G}}_i)^\top\bigr),
\label{eq:gamlss-diagnostic-covariates}
\end{equation}
where \(x_{i,1}\) is inundation depth and \(\mathbf{v}^{\mathrm{G}}_i\) denotes the reduced feature vector used in our specification. 

We model the conditional density
\begin{equation}
f_Y(y\mid\mathbf{x}^{\mathrm{G}})
=
f\{y;\boldsymbol{\theta}(\mathbf{x}^{\mathrm{G}})\}.
\label{eq:gamlss-conditional-density}
\end{equation}
through a parametric distributional model $\mathcal{M}_{\boldsymbol{\omega}}$ that maps the covariates to distribution parameters:
\begin{equation}
\mathcal{M}_{\boldsymbol{\omega}}:\mathbf{x}^{\mathrm{G}}\mapsto \boldsymbol{\theta}_{\boldsymbol{\omega}}(\mathbf{x}^{\mathrm{G}}),
\qquad
f_Y(y\mid\mathbf{x}^{\mathrm{G}})
=
f\{y;\boldsymbol{\theta}_{\boldsymbol{\omega}}(\mathbf{x}^{\mathrm{G}})\}.
\label{eq:gamlss-parameter-map}
\end{equation}
Here $\boldsymbol{\omega}$ denotes the fitted model parameters, such as regression coefficients in additive models. Flexibility arises both from the chosen parametric distribution family and from the predictor structure for each parameter $\theta_k$.

For these diagnostics, we use a Gaussian model as an initial reference and fit the truncated-Gaussian and 1-inflated Beta specifications using generalized additive models for location, scale, and shape (GAMLSS; \citealp{RiSt05}). GAMLSS allows each distributional parameter to depend on an additive predictor via a monotone link $g_k$, enabling us to vary the distributional assumptions while retaining a common reduced covariate structure. Writing $Y_i\sim \mathcal{D}(\theta_{i,1},\dots,\theta_{i,r})$ with density $f(y_i\mid \boldsymbol{\theta}_i)$, a generic formulation is
\begin{equation}
\eta_{i,k}=g_k(\theta_{i,k})=\mathbf{X}_{k,i}^\top\boldsymbol{\beta}_k+\sum_{j=1}^{J_k}s_{kj}(u_{ij}),
\qquad k=1,\dots,r,
\label{eq:gamlss-empirical-predictor}
\end{equation}
where \(\mathbf{X}_{k,i}\) is the design vector containing the covariates for linear effects and \(s_{kj}(\cdot)\) is a smoother function, such as a \(P\)-spline. For simplicity, the specifications fitted below contain no smoothing terms and the predictor reduces to\(\eta_{i,k}=\mathbf{X}_{k,i}^{\top}\boldsymbol{\beta}_k\). For relative damage, we may also allow a parameter to represent point mass at total loss \(\xi_1(\mathbf{x}^{\mathrm{G}})=\mathbb{P}(Y=1\mid\mathbf{x}^{\mathrm{G}})\).

We consider three simple specifications for relative damage:
\begin{enumerate}
    \item a Gaussian model, which provides a familiar mean-regression reference but has unbounded support.
    \item a truncated Gaussian GAMLSS specification on $[0,1]$, which avoids probability leakage outside the range but remains continuous.
    \item a 1-inflated single-Beta GAMLSS specification, which respects the bounded support and allows for a probability mass at full damage.
\end{enumerate}

For truncated-normal models, the conditional density can be written as
\begin{equation}
f_{\mathrm{NOtr}}(y\mid \mathbf{x}^{\mathrm{G}})=
\frac{\varphi\{y;\mu(\mathbf{x}^{\mathrm{G}}),s^2(\mathbf{x}^{\mathrm{G}})\}}{\Phi\{1;\mu(\mathbf{x}^{\mathrm{G}}),s^2(\mathbf{x}^{\mathrm{G}})\}-\Phi\{0;\mu(\mathbf{x}^{\mathrm{G}}),s^2(\mathbf{x}^{\mathrm{G}})\}},
\label{eq:gamlss-truncated-normal}
\end{equation}
where $\varphi$ and $\Phi$ denote the Gaussian density and CDF, and $s(\mathbf{x}^{\mathrm{G}})$ denotes the scale parameter. For Beta kernels we use
\begin{equation}
B\{y\mid \alpha(\mathbf{x}^{\mathrm{G}}),\beta(\mathbf{x}^{\mathrm{G}})\}
=\frac{\Gamma(\alpha+\beta)}{\Gamma(\alpha)\Gamma(\beta)}y^{\alpha-1}(1-y)^{\beta-1}.
\label{eq:gamlss-beta-density}
\end{equation}
This may be reparameterised by $\mu_i=\alpha_i/(\alpha_i+\beta_i)$ and a precision parameter to align with the location--scale hierarchy in GAMLSS. The 1-inflated Beta specification allows for an additional
\(\xi_1(\mathbf{x}^{\mathrm{G}})=\mathbb{P}(Y=1\mid\mathbf{x}^{\mathrm{G}})\)
which represents the probability of total loss. Conditional on partial damage, the response is represented by a single Beta kernel. Estimated parameters of GAMLSS models are summarised in Appendix~\ref{GAMLSS benchmark}.

\subsubsection{Diagnostic comparison with the empirical distribution}
\begin{figure}[htb]
\centering
\includegraphics[width=0.46\textwidth]{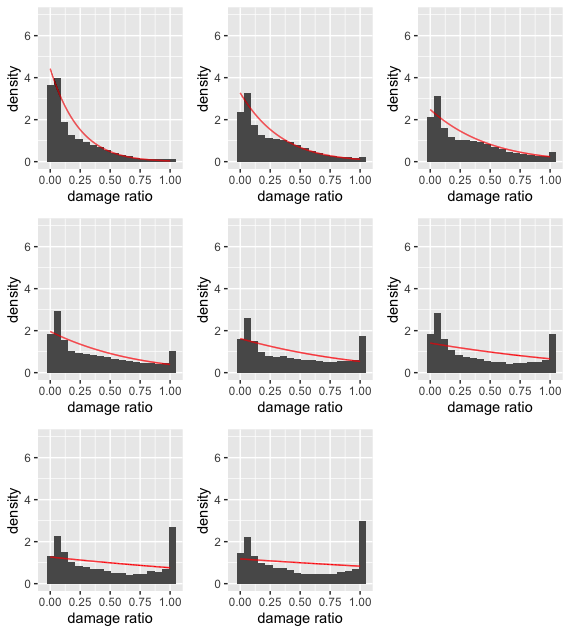}\hspace{0.01\textwidth}
\includegraphics[width=0.46\textwidth]{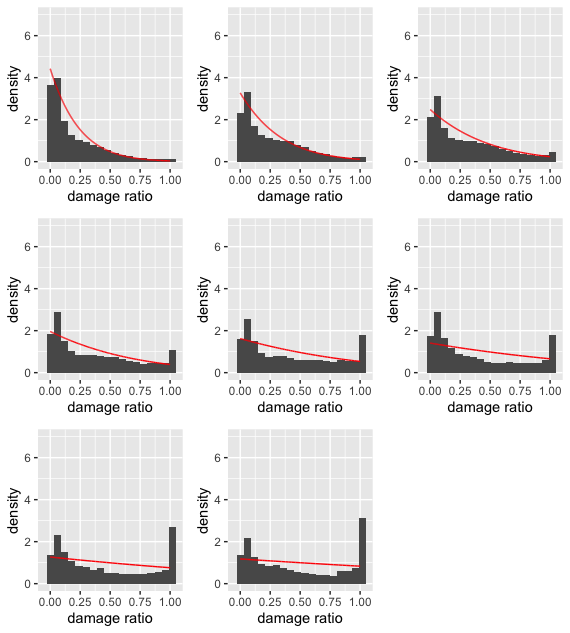}
\caption{Predictive truncated normal density by depth (train data left; test data right).}
\end{figure}

\begin{figure}[htb]
\centering
\includegraphics[width=0.46\textwidth]{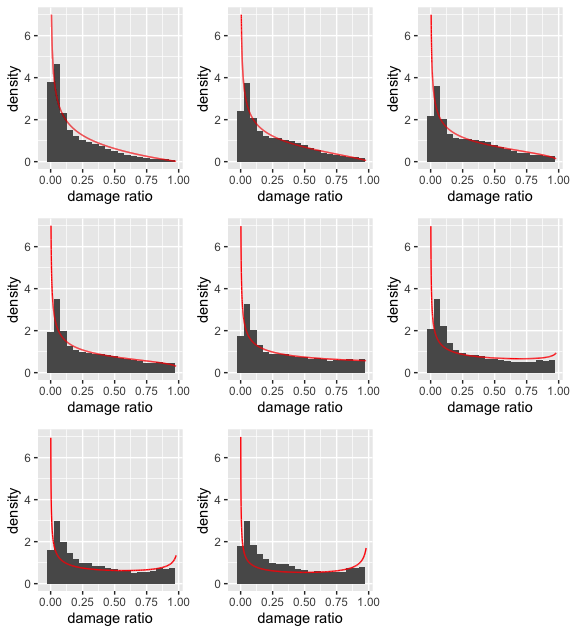}\hspace{0.01\textwidth}
\includegraphics[width=0.46\textwidth]{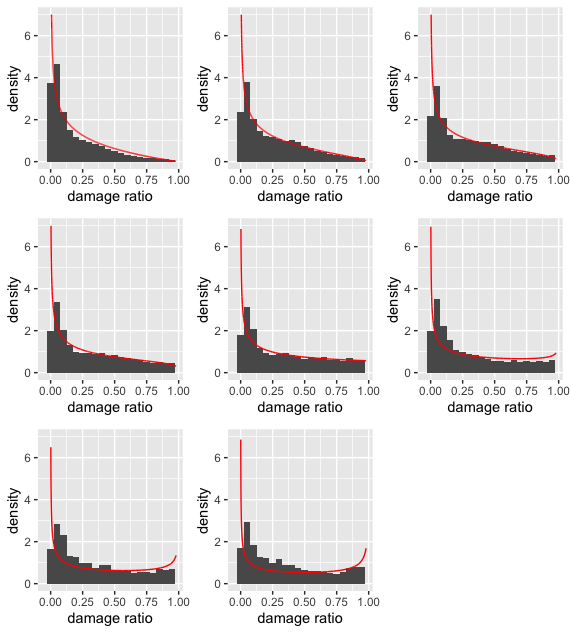}
\caption{Predictive 1-inflated Beta density by depth (train data left; test data right), conditioning on $Y<100\%$.}
\end{figure}
We now compare the fitted distributions with empirical damage distributions at
different inundation depths in the training and held-out test samples. In the first two panels, the fitted truncated normal densities necessarily allocate continuous probability only on $(0,1)$ and therefore cannot represent the empirical spikes at no damage ($Y=0$) and total loss ($Y=1$) that are evident in the NFIP data. This manifests as underestimation near both endpoints and over-smoothed tails, with the model compensating by spreading mass into the interior. As a result, exceedance probabilities and other risk measures derived from these fits will be biased at low and extreme depths where boundary masses are most influential.

The 1-inflated beta handles the point mass at $Y=1$, but once we condition on $Y<100\%$ the remaining continuous part is represented by a single beta kernel. In observed flood data, the interior shape is more complex, and a single beta density at given depth cannot flexibly match both the peak near zero damage and the mid-range curvature. This leads to visible lack-of-fit of the predicted distribution. Mixture distributions (with more flexible model structures) are typically required to capture these features.

\subsection{Spatial MDN results}

We now fit the proposed mixture density network framework to the Florida sample.
First, we fit non-spatial MDN specifications to examine how inflated-Beta
mixtures represent the distributional features highlighted by the preceding
analysis. These models also serve as the principal distributional benchmarks
for the spatial extensions. We then introduce the spatial MDN which augment depth and building characteristics with flood-zone embeddings, coordinate encodings, and features related to building code and FIRM adoptions. All model outputs and evaluations in this section use common training, validation, and test splits of the Florida data.

\subsubsection{Class-based MDN benchmark}

We begin with non-spatial MDN benchmarks fitted on the Florida sample. These
models condition on inundation depth, number of floors, elevation status, and
building age, but exclude the spatial inputs used in the proposed spatial models. They therefore provide the principal distributional benchmarks for evaluating the additional information introduced by the spatial
extensions. The conventional fragility model remains as the
class-level benchmark with threshold-specific exceedance probability assumption.

For this benchmark, we use a five-component \((0,1)\)-inflated Beta mixture. Although smaller mixtures are considered later in the model evaluation, the five-component specification is useful here because the benchmark model is deliberately conditioned on only a limited set of non-spatial building attributes. After conditioning on age and the broad building class, heterogeneity associated with location, flood zone, construction era, and FIRM-related status remains ``pooled'' within the benchmark. Additional mixture components therefore help represent the resulting residual variability in the predictive damage distribution. The density plots below compare the fitted continuous component of the predictive distribution with empirical class-based histograms by depth, on both training and test data. The predicted probabilities of full damage or total loss are also presented in each panel.

\begin{figure}[htb]
\begin{center}
\includegraphics[width=0.45\textwidth]{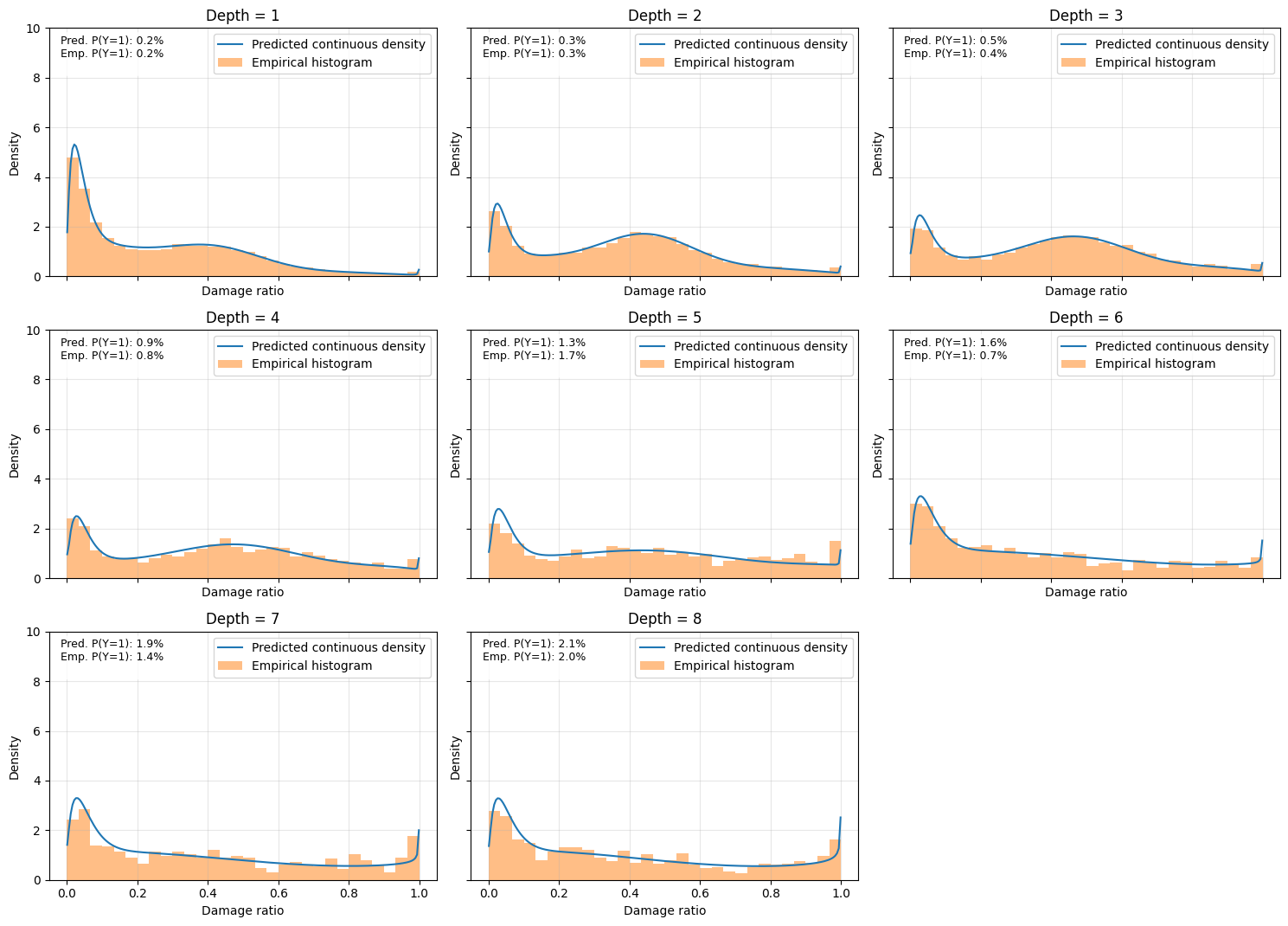}\hspace{0.1mm}
\includegraphics[width=0.45\textwidth]{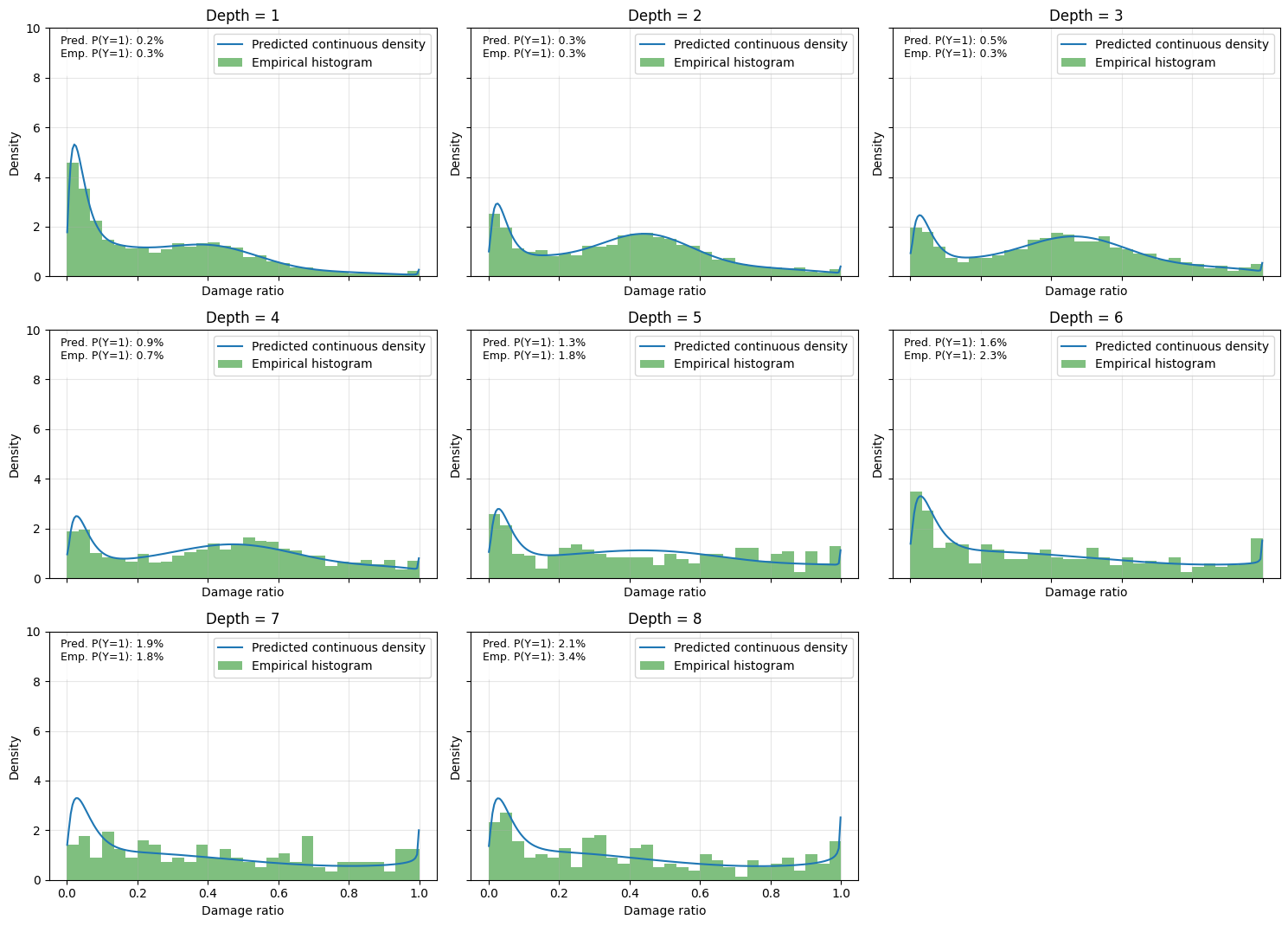}
\end{center}
\caption{Empirical train and test histograms versus predictive densities: \((0,1)\)-inflated Beta mixtures by depth for one-story non-elevated buildings.}
\end{figure}

\begin{figure}[htb]
\begin{center}
\includegraphics[width=0.45\textwidth]{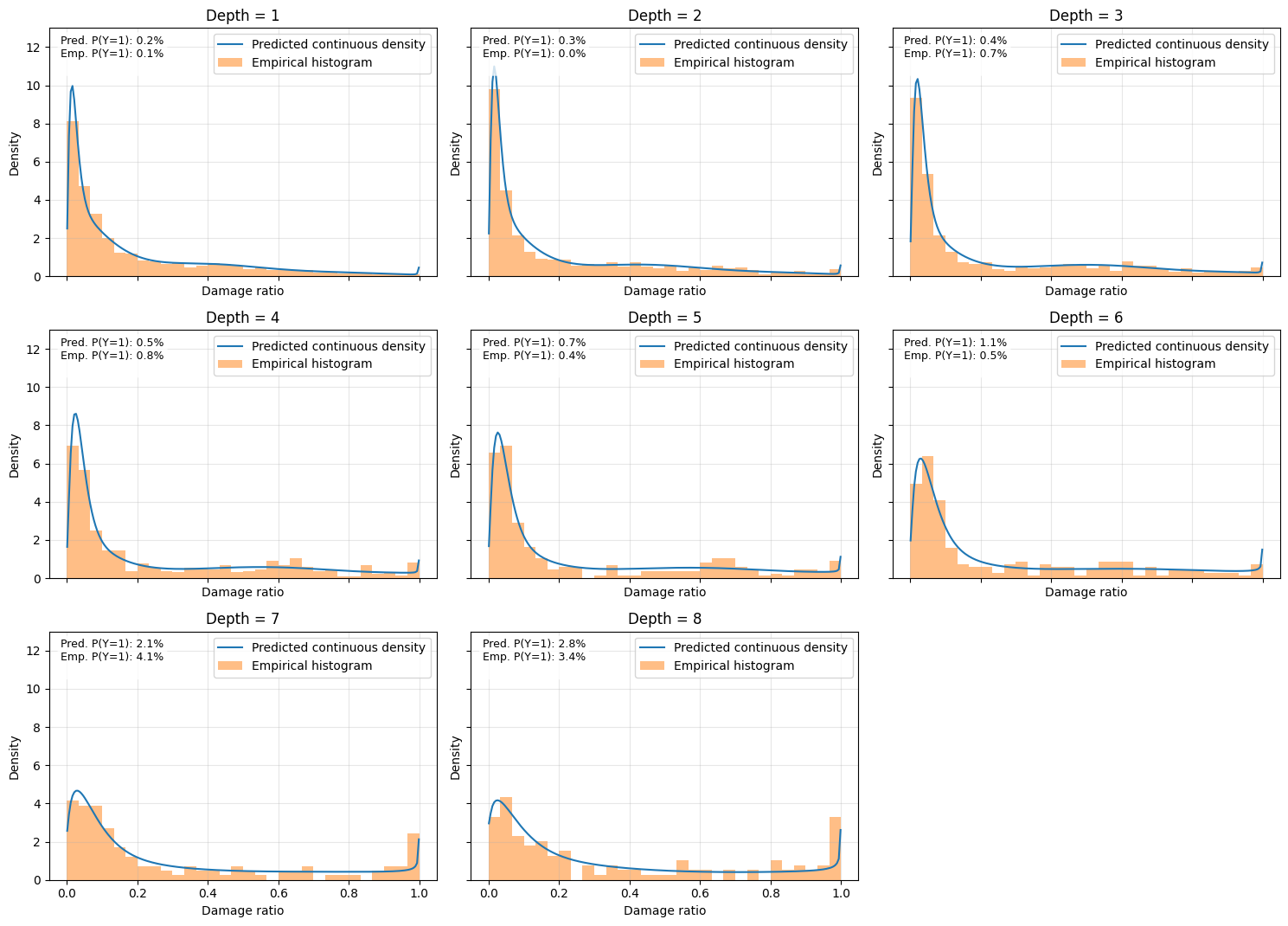}\hspace{0.1mm}
\includegraphics[width=0.45\textwidth]{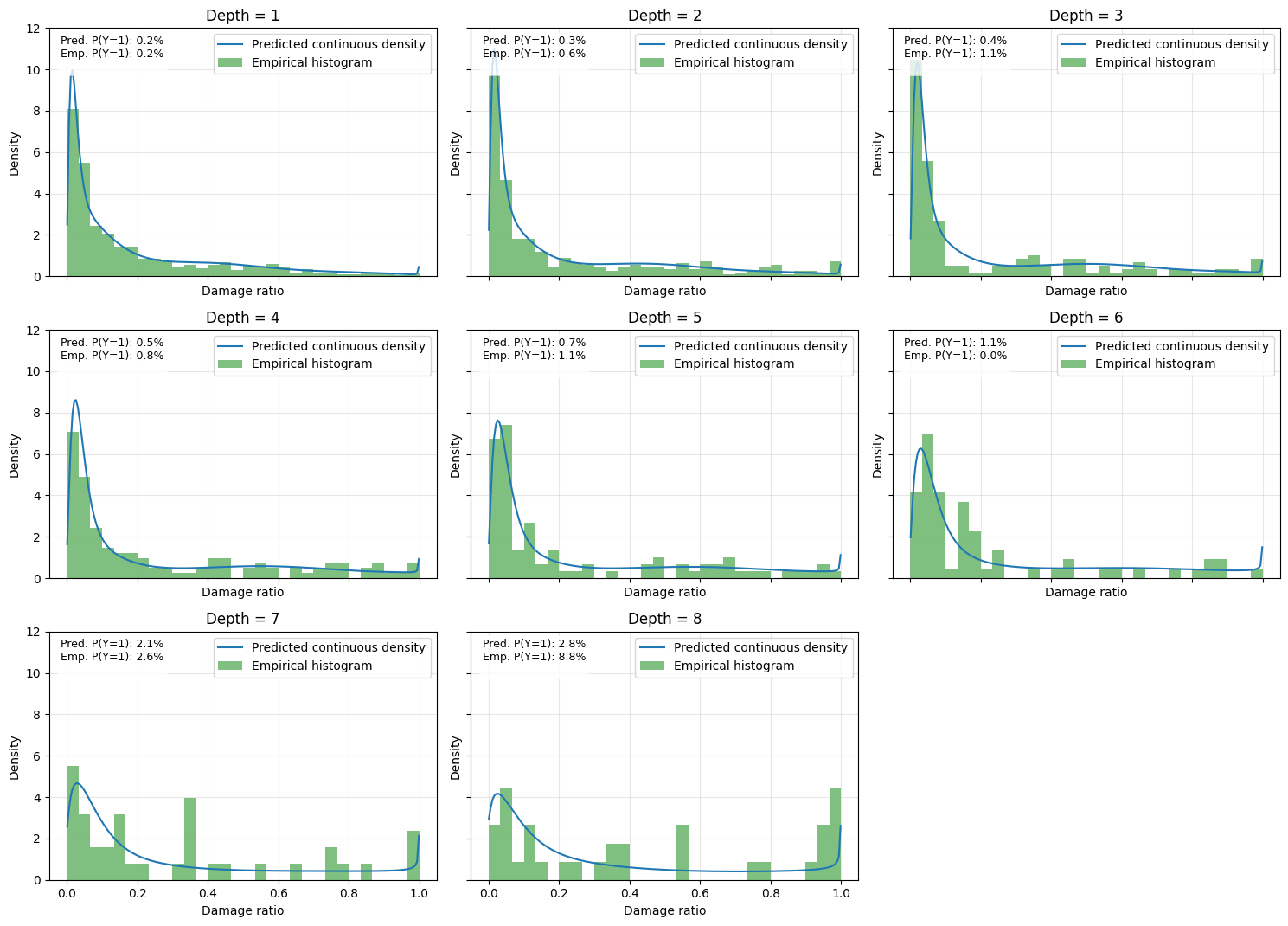}
\end{center}
\caption{Empirical train and test histograms versus predictive densities: \((0,1)\)-inflated Beta mixtures by depth for one-story elevated buildings.}
\end{figure}

The predictive density plots indicate that the five-component MDN can represent several empirical features, including concentration near low damage ratios, substantial interior variation, and increasing mass near total loss as water depth increases. Although the benchmark conditions on building age, the histograms are not further stratified by construction era, location, or flood zone. The fitted mixture distributions at various depths should therefore be interpreted as flexible summaries of residual within-class heterogeneity, rather than as fully explained property-level vulnerability models.

We also compare model-derived exceedance curves with the calibrated traditional fragility curves for representative building classes. The MDN fragilities are obtained as survival-function summaries of the fitted predictive mixture, whereas the traditional curves are calibrated directly at each threshold using a pre-specified functional form; see Appendix~\ref{app:fragility-distribution}. The comparison highlights both partial agreement and divergence between the two approaches.

\begin{figure}[htb]
\begin{center}
\includegraphics[width=0.45\textwidth]{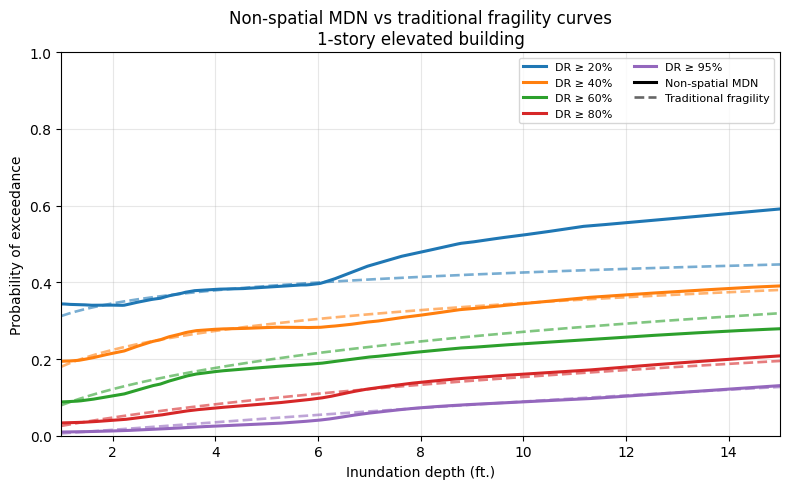}
\includegraphics[width=0.45\textwidth]{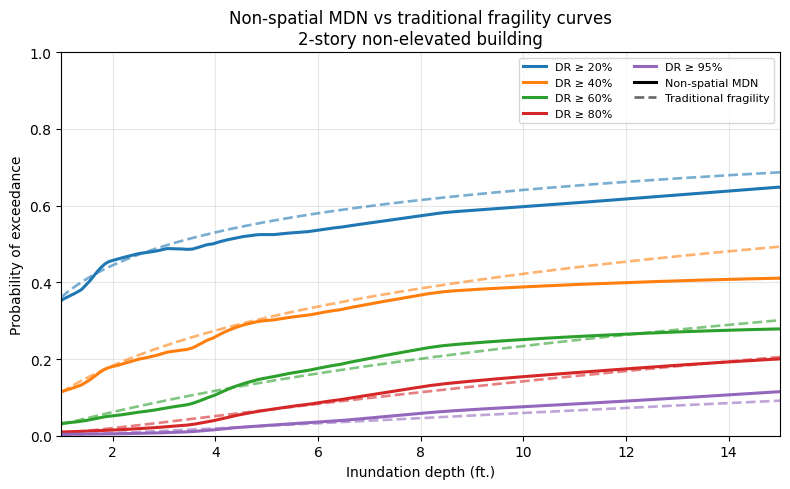}\hspace{0.1mm}
\end{center}
\caption{Comparison of non-spatial MDN-derived fragility curves and traditional calibrated fragility curves for one-story elevated buildings and two-story non-elevated buildings. Solid lines denote MDN-derived exceedance probabilities and dashed lines denote traditional fragility curves.}
\end{figure}

The contrast is informative when comparing elevated with non-elevated examples. In the traditional calibration, elevation status tends to impose a strong downward shift in fragility, so elevated building classes are generally assigned lower exceedance probabilities than comparable non-elevated classes. By contrast, the benchmark MDN can produce higher exceedance probabilities for some elevated profiles at larger depths and vice versa. This does not necessarily imply that elevation increases vulnerability. Rather, it indicates that, within the limited non-spatial covariate structure, the MDN is capturing empirical distributional patterns that may be driven by unmodelled variables, such as location, flood zone, construction era, FIRM status, or other differences in the composition of losses within the elevated class.

The flexible shape of the MDN-derived fragility curves should therefore be interpreted with caution. Unlike the traditional fragility calibration, the benchmark MDN does not impose monotonicity or smoothness constraints on the resulting exceedance curves as functions of depth. The curves are derived from the fitted conditional distribution and may reflect empirical class-specific patterns or omitted covariate effects. This flexibility is useful for revealing where rigid parametric fragility curves may be too restrictive, but it may also be misleading if interpreted as a structural depth--damage relationship. These observations motivate the full spatial MDN analysis below, where flood-zone classification, location, construction-era and pre-/post-FIRM information are incorporated into the mixture network.

\subsubsection{Spatial extension}

We next extend the Florida benchmark by fitting the full spatial MDN. The model retains the non-spatial benchmark (inputs depth, number of stories, elevation status, and building age) and adds pre-/post-FIRM status and construction era (defined later). The augmented input \(\tilde{\mathbf{x}}_i\) then combines these variables with flood-zone embeddings and coordinate features. This allows the fitted damage distribution to vary not only with depth and structural attributes, but also with spatial context and construction-standard proxies derived from construction era and FIRM status.

For each individual record in the training, validation, and test sets, the spatial MDN outputs a full predictive mixture distribution. From this distribution we may compute the conditional mean, variance, quantiles, and fragility probabilities. The resulting mean-variance maps, quantile maps and fragility surfaces summarise both central tendency and dispersion of the relative flood damage across Florida, while retaining compatibility with conventional vulnerability and fragility outputs.

This extension directly addresses the limitation of the benchmark: while retaining building age as an observed covariate, the spatial model allows construction-era and FIRM status, zone, and location effects to enter the conditional distribution explicitly rather than remaining pooled within the non-spatial specification.

\begin{figure}[htb]
\centering
\includegraphics[width=0.98\textwidth]{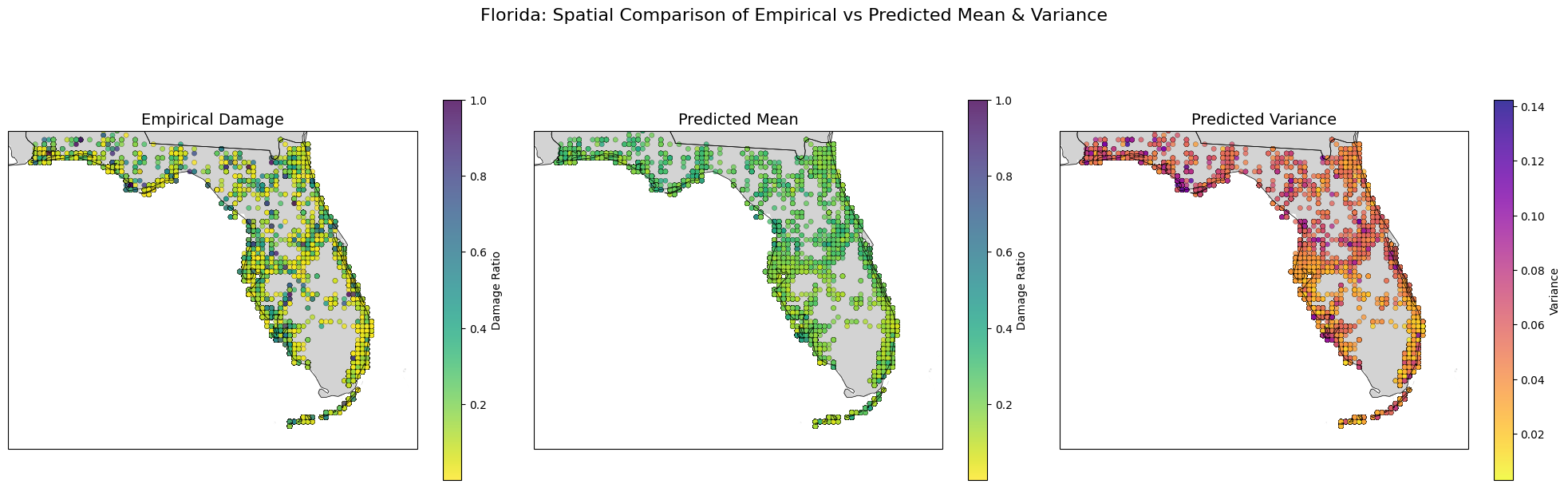}
\caption{Predicted mean and variance vs.\ empirical (Florida; training).}
\end{figure}

\begin{figure}[htb]
\centering
\includegraphics[width=0.98\textwidth]{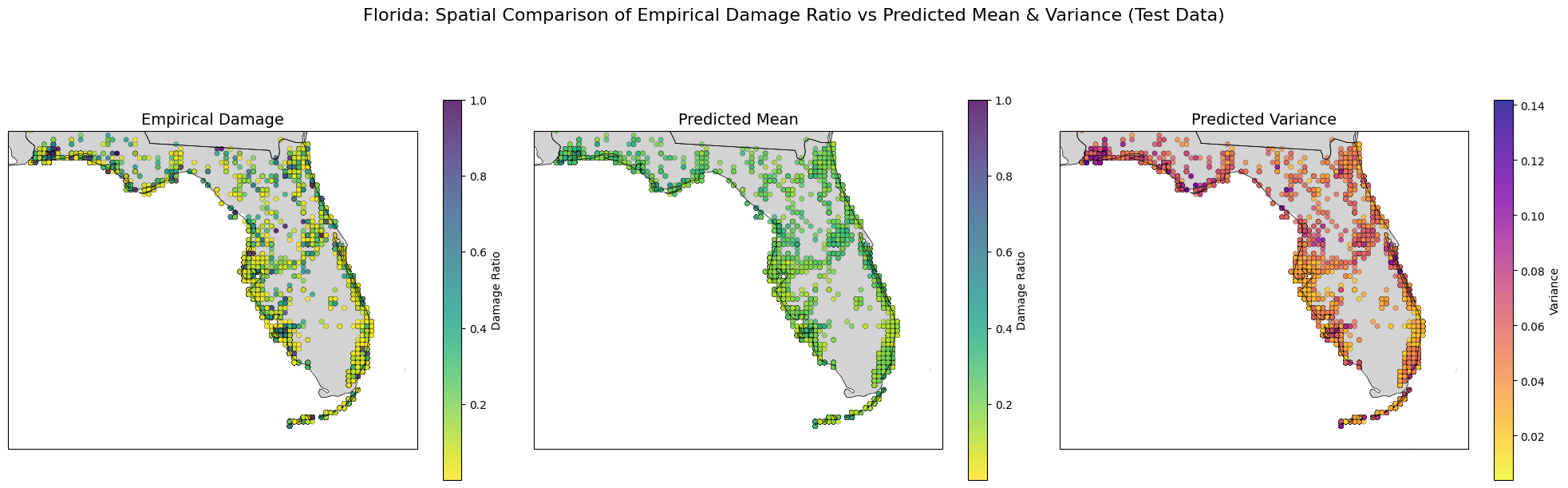}
\caption{Predicted mean and variance vs.\ empirical (Florida; test).}
\end{figure}

The mean maps on both training and test data highlight areas with high expected relative damage conditional on depth and building characteristics, while the variance maps identify locations with greater dispersion in outcomes, including mixtures of near-zero and near-total losses. These outputs should be interpreted as conditional model-based vulnerability summaries rather than raw geographic loss maps, since the predictions depend on the covariates supplied to the model. The spatial MDN reproduces broad empirical patterns and smooths local irregularities by borrowing strength across nearby observations and zone categories.

To examine the tail behaviour more directly, we also extract quantile maps across Florida by conditioning on specific combinations of depth and building attributes. For example, for non-elevated, one-floor buildings at depth \(4\) ft and \(12\) ft, we compute \(\tau\)-quantiles of the damage ratio as a function of location. The \(12\)-ft profile is included as an illustrative extrapolation beyond the primary \(1\)--\(8\)-ft estimation range.

\begin{figure}[htb]
\centering
\includegraphics[width=0.98\textwidth]{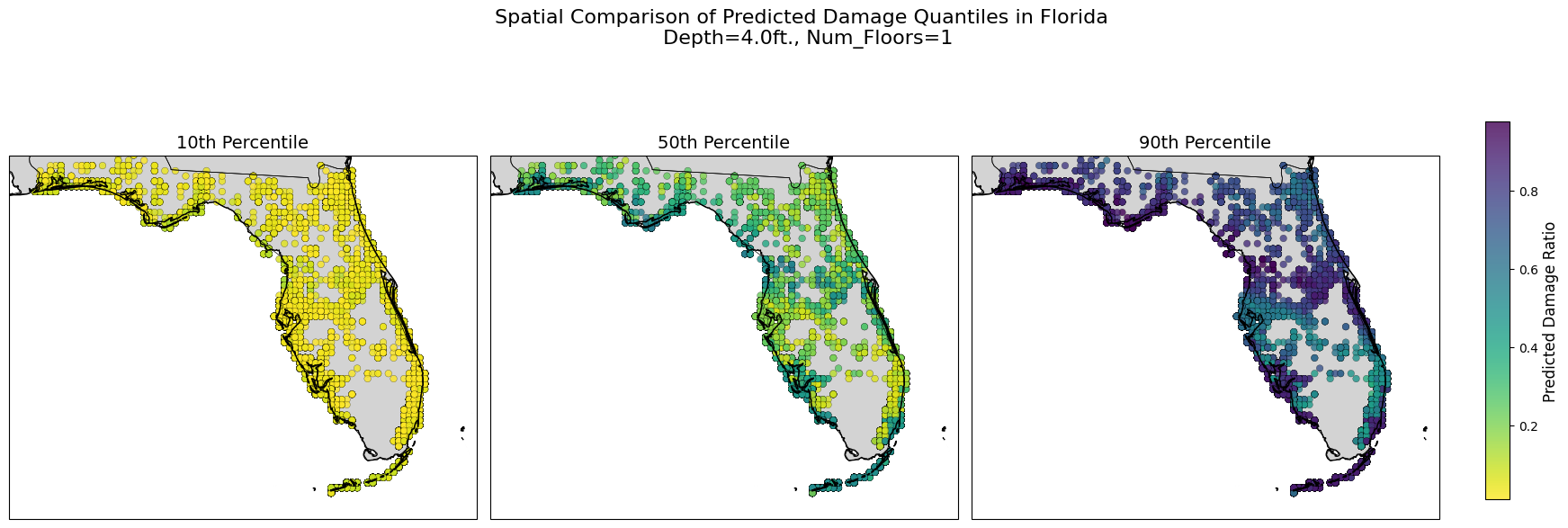}
\caption{Predicted damage quantiles (Florida); depth = 4 ft, non-elevated, one floor.}
\end{figure}

\begin{figure}[htb]
\centering
\includegraphics[width=0.98\textwidth]{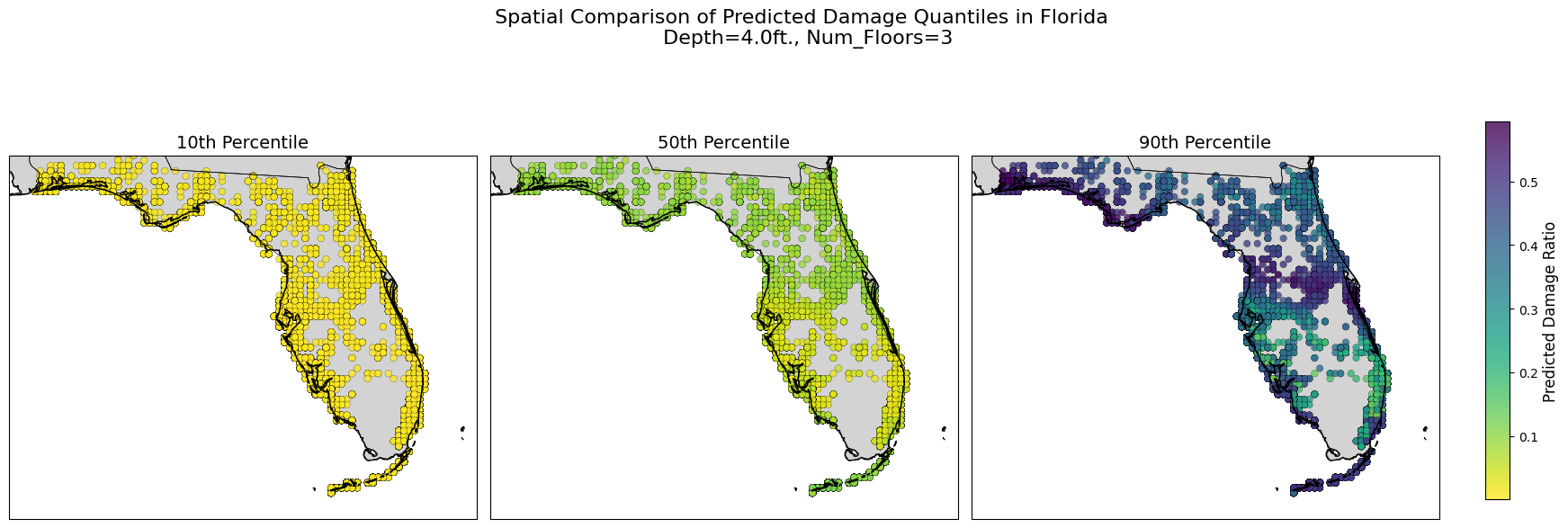}
\caption{Predicted damage quantiles (Florida); depth = 4 ft, non-elevated, three floors.}
\end{figure}

\begin{figure}[htb]
\centering
\includegraphics[width=0.98\textwidth]{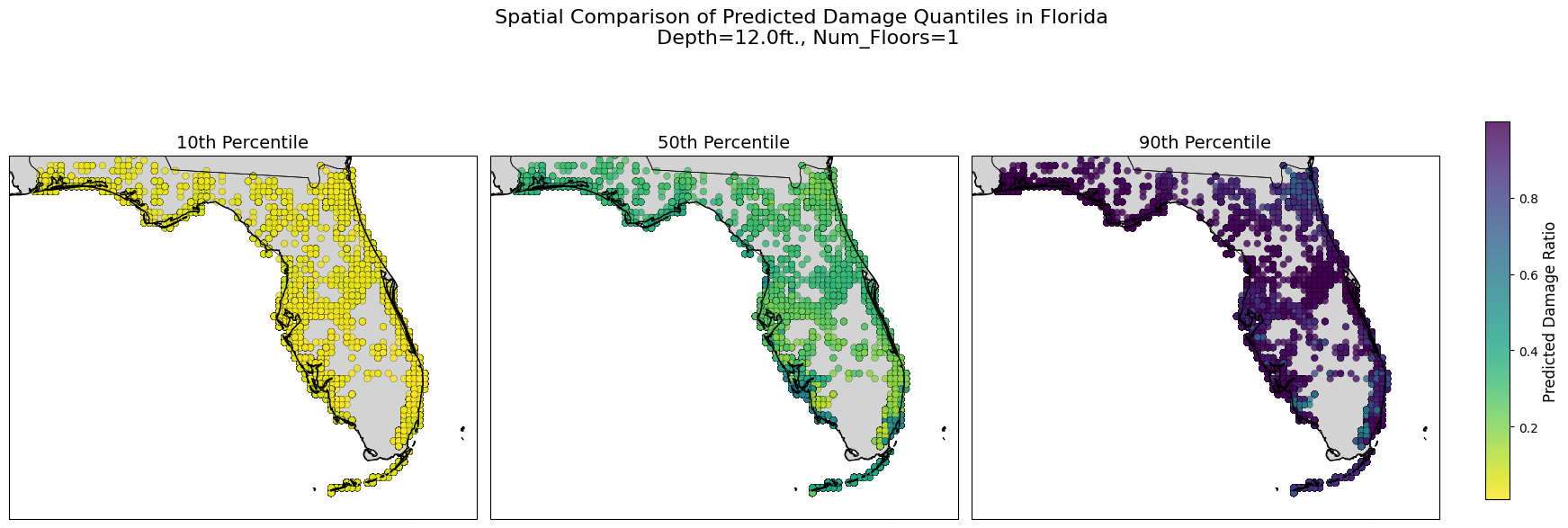}
\caption{Predicted damage quantiles (Florida); depth = 12 ft, non-elevated, one floor.}
\end{figure}

Inspection of depth-varying quantiles indicates that changes in flood attributes mainly affect the right tail (including the mass at \(Y=1\)), whereas building characteristics and resistance features (e.g., changing from one-story to three-story buildings) primarily impact the middle quantiles. These maps also illustrate how tail risk varies spatially even at fixed depth and building class. In coastal and low-lying areas, upper quantiles (e.g., 90th percentile) tend to be higher, reflecting greater probability of severe damage conditional on the same inundation depth.

\subsubsection{Building codes, pre-/post-FIRM construction status, and construction era}

Flood-policy adoption, including FIRM adoption, and building-code changes can be associated with shifts in observed damage ratios through (i) changes in construction standards (elevation/freeboard, floodproofing), (ii) incentives for mitigation after losses, and (iii) changes in mapped risk that alter the composition of exposed properties. We therefore include construction era and FIRM indicators alongside structural covariates to allow the predictive damage distribution to evolve across eras.

\begin{itemize}
\item \emph{Flood Insurance Reform Acts (1994, 2004, 2012):}
Past policy reforms expanded Increased Cost of Compliance coverage and targeted repetitive-loss properties \citep{NFIP_reform1994,NFIP_reform2004}. These policies incentivise elevation, relocation, and floodproofing following claims, potentially reducing damage ratios for affected structures (with heterogeneous, cumulative effects across repeated events).

\item \emph{ASCE~24 / I-Codes (late 1990s--2020s):}
Flood-resistant design requirements (ASCE~24) were introduced in 1998 and revised in 2005, 2014, and 2024 \citep{FEMA_ASCE24,ASCE24_24}, with adoption commonly via I-Codes (IBC/IRC) \citep{FEMA_CodeChecklist}. Newer standards increase freeboard, specify flood-resistant materials, foundation types, and utility placement. The timing of federal reforms and code updates is consistent with practice. For instance, major flood insurance reform (1994) precedes the introduction of ASCE~24 / I-Codes (1998), with expected adoption lags across jurisdictions.
\vspace{3mm}
\end{itemize}

We therefore define construction year cut points at 1998, 2005, and 2014, and we retain the indicator for whether construction is pre- or post-FIRM (flood insurance rate map adoption; \cite{FEMA_MapMod}). The cut-offs identify construction eras. However, establishing which requirements applied at an individual site would require detailed local adoption records. These variables are fed to the spatial MDN to allow damage distributions to potentially shift with code era and flood map adoption pre-construction. 

These variables should be interpreted as conditioning variables that capture associations in the flood damage claims data, rather than as a causal identification of building-code or FIRM effects. The resulting outputs are therefore used to describe how the fitted distribution for flood vulnerability varies across representative construction-standard and spatial contexts.

\begin{figure}[htb]
\centering
\includegraphics[width=0.9\textwidth]{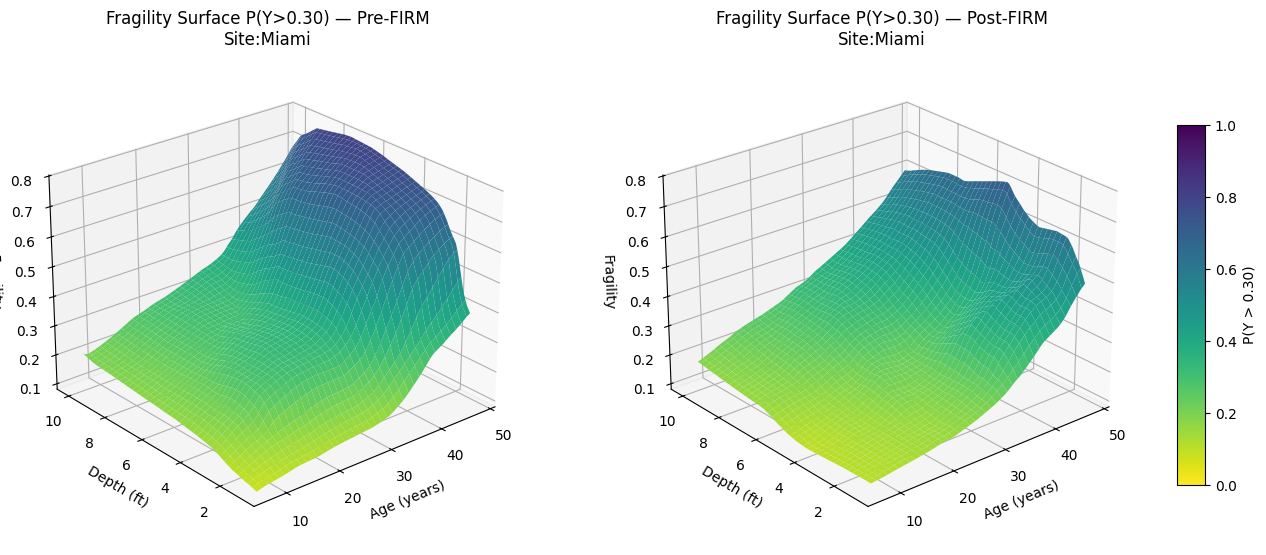}\vspace{0.5mm}
\includegraphics[width=0.9\textwidth]{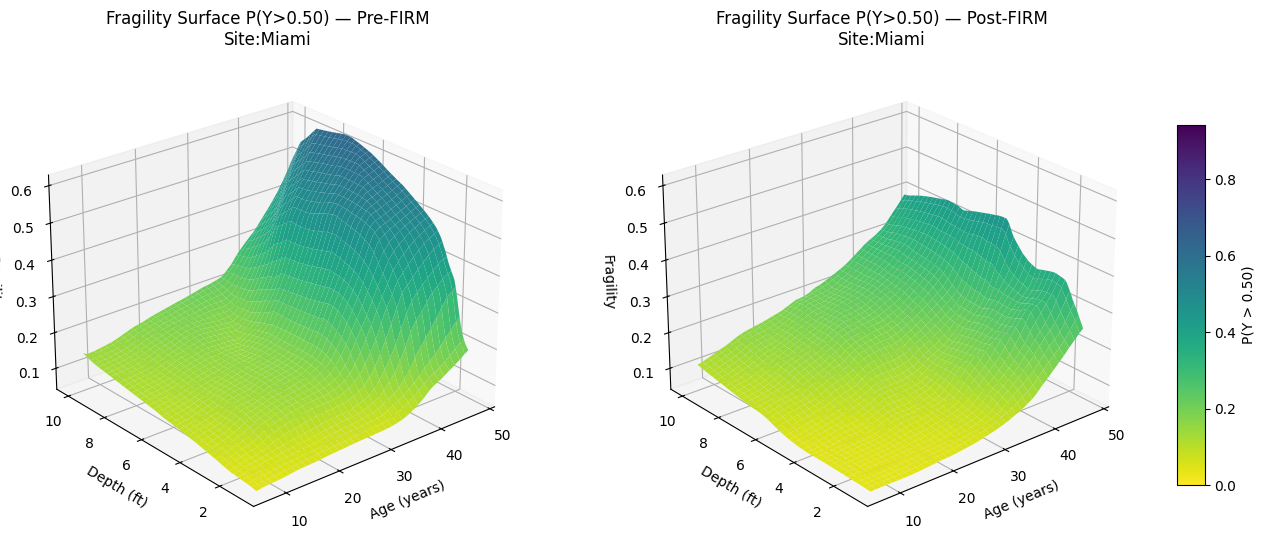}\vspace{0.5mm}
\includegraphics[width=0.9\textwidth]{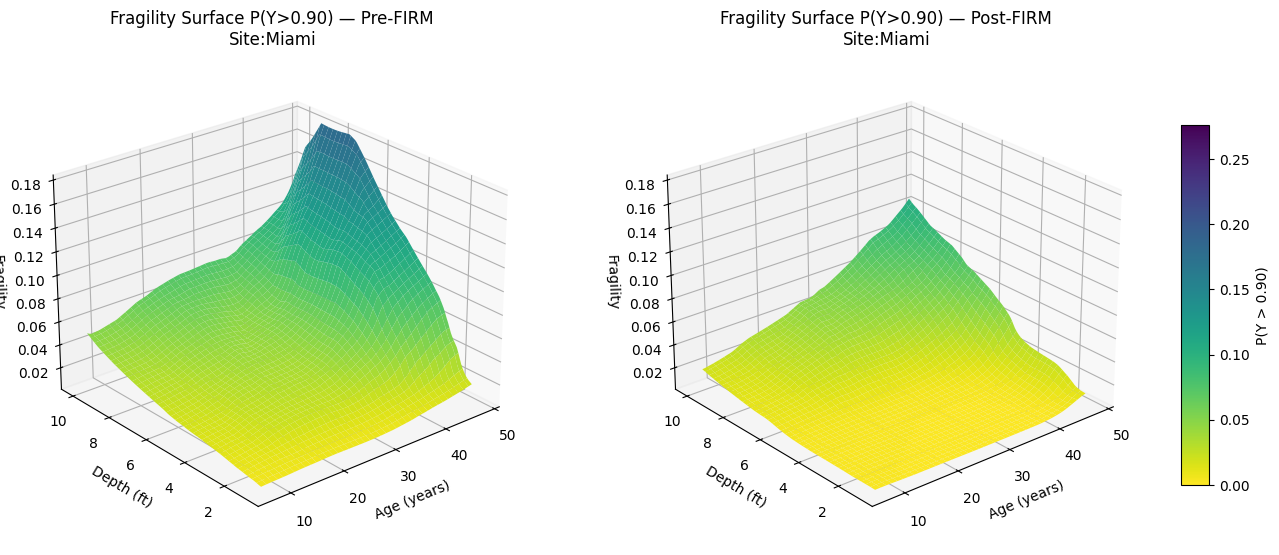}
\caption{Pre-/post-FIRM depth--age fragility for one-story residential buildings, Miami (coastal zone V); thresholds \(0.30\), \(0.50\), and \(0.90\).}
\label{Miami}
\end{figure}

\begin{figure}[htb]
\centering
\includegraphics[width=0.9\textwidth]{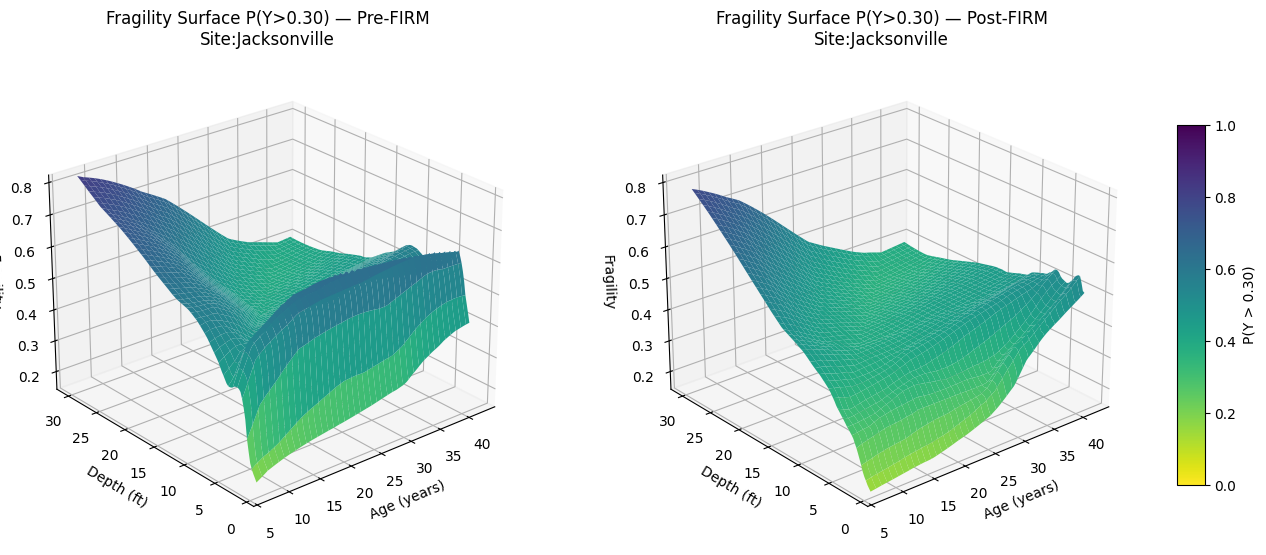}\vspace{0.5mm}
\includegraphics[width=0.9\textwidth]{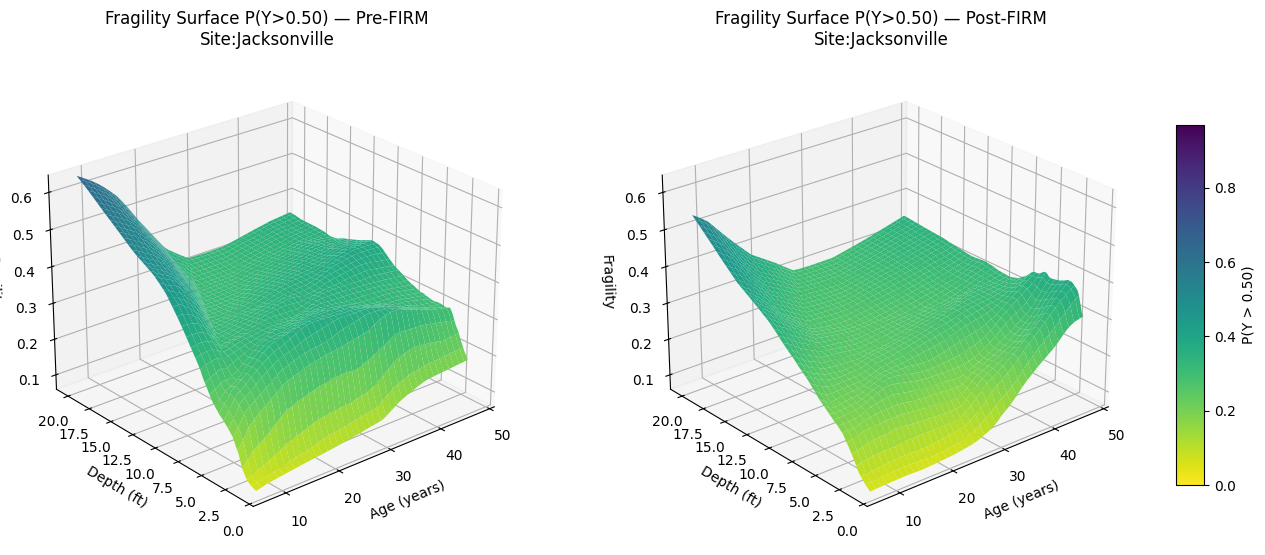}\vspace{0.5mm}
\includegraphics[width=0.9\textwidth]{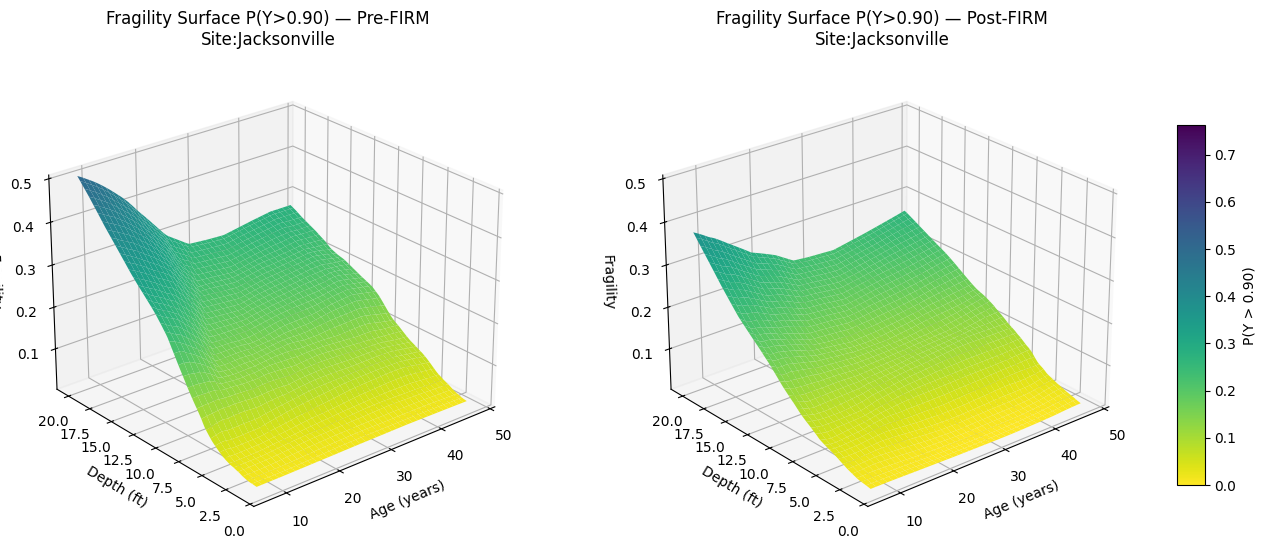}
\caption{Pre-/post-FIRM depth--age fragility for one-story residential buildings, Jacksonville (zone A); thresholds \(0.30\), \(0.50\), and \(0.90\).}
\label{Jacksonville}
\end{figure}

To visualize distributional shifts, we extract fragility surfaces from the fitted model for one-story, non-elevated houses in Florida at thresholds $\delta\in\{30\%,50\%,90\%\}$, conditioning on (i) pre- vs.\ post-FIRM and (ii) representative sites (in the city of Miami vs.\ Jacksonville). Figure \ref{Miami} and \ref{Jacksonville} illustrate the resulting predicted fragility surfaces.

For buildings in coastal risk zone V (in Miami), fragility surfaces show that both depth and building age materially affect exceedance probabilities, with clear post-FIRM downward shifts; effects become most stable and discriminative at higher thresholds ($>$ 50\%, 90\%), i.e., towards the tail. For buildings in inland SFHA zone A (in Jacksonville), depth is the primary determinant, with smaller but visible post-FIRM/code-era improvements. These patterns are somewhat consistent with stronger coastal standards (as in ASCE 24/I-Codes) and map-driven building requirements in V-zones.

\begin{itemize}
    \item Miami (representative buildings in coastal risk zone V): Both depth and building age matter. Older construction exhibits markedly higher exceedance probabilities. Post-FIRM surfaces shift down materially across thresholds, suggesting an association with lower predicted exceedance probabilities.
    \item Jacksonville (representative buildings in inland SFHA zone A): Depth is the dominant driver; fragility increases smoothly with depth, and pre-/post-FIRM differences are present but secondary.
\end{itemize}

The pattern is clearest and most stable at higher thresholds (0.50 and 0.90), where the surfaces are monotone and less noisy. Fragility surfaces at higher thresholds ($>$ 50\%) are more stable and discriminative across eras and sites, making them useful for conservative stress tests. Post-FIRM differences in the fitted damage distribution are visible, and appear stronger in coastal areas; in the fitted model, these profiles are associated with lower predicted severe-damage exceedance probabilities.

\clearpage

\subsection{Model evaluation}
\label{sec:model-evaluation}

To further evaluate the distributional models and compare alternative model specifications, we use metrics that target both tail accuracy and the quality of the full predictive distribution. The previous sections illustrate the types of outputs generated by the fitted spatial MDN; here we assess how alternative specifications perform on common training, validation, and test splits of the Florida claims data.

\paragraph{Quantile loss}
For quantile level \(\tau \in (0,1)\) and predicted quantile \(\hat{q}_\tau(\tilde{\mathbf{x}})\), the quantile loss is
\begin{equation}
\mathcal{L}_\tau(y,\hat{q}_\tau(\tilde{\mathbf{x}}))
=(\tau-\mathbb{I}\{y<\hat{q}_\tau(\tilde{\mathbf{x}})\})(y-\hat{q}_\tau(\tilde{\mathbf{x}})).
\label{eq:quantile-loss}
\end{equation}
This measures the accuracy of predicted quantiles and is particularly useful for evaluating tail prediction, for example at the \(90\)th percentile.

\paragraph{Continuous ranked probability score}
Let \(F\) be the predicted cumulative distribution function. The CRPS is defined as
\begin{equation}
\operatorname{CRPS}(F,y)=\int_0^1\{F(t)-\mathbb{I}(y\leq t)\}^2\,dt.
\label{eq:crps}
\end{equation}
This is a proper scoring rule for predictive distributions \citep{MaWi76,He00}. For the inflated-Beta mixtures considered here, CRPS is approximated numerically using samples from the fitted predictive mixture.

\begin{table}[H]
\centering
\begin{tabular}{lll}
\hline
\textbf{Metric} & \textbf{Description} & \textbf{Best used for} \\
\hline \hline
Quantile loss & Accuracy of predicted quantiles & Tail prediction \\
CRPS & Proper scoring rule for full distribution & Overall distributional fit \\
\hline
\end{tabular}
\caption{Summary of distributional evaluation metrics.}
\label{tab:evaluation-metrics}
\end{table}

We evaluate the MDN specifications on the Florida sample. This comparison assesses whether adding flood-zone embeddings, building location, and construction-era and pre-/post-FIRM construction status improves distributional prediction. We compare non-spatial MDN benchmarks with spatial MDNs that augment the input with flood-zone and coordinate information, and then with spatial MDNs that also incorporate construction-era and FIRM-related features. For each model class, we consider alternative mixture specifications with different numbers of inflated-Beta components.

Hyperparameter tuning can be carried out for model choices including the number of hidden layers, the number of mixture components, and the embedding dimension for flood-risk zones. In the results below, we report two-, three-, and five-component variants where available. These specifications remain relatively parsimonious, but they allow us to assess whether additional mixture components improve tail prediction or the overall fit of the predictive distribution. More complex mixtures may offer greater flexibility, but they do not necessarily improve all validation metrics and can reduce interpretability or parsimony.

\begin{table}[H]
\centering
\begin{tabular}{lllll}
\hline
\textbf{Model type} & \textbf{\# components} & \textbf{Train} & \textbf{Validation} & \textbf{Test} \\
\hline \hline
Non-spatial MDN & 5 & 0.0443 & 0.0438 & 0.0446 \\
Non-spatial MDN & 3 & 0.0457 & 0.0461 & 0.0461 \\
Non-spatial MDN & 2 & 0.0460 & 0.0464 & 0.0463 \\
Spatial MDN & 5 & 0.0422 & 0.0417 & 0.0426 \\
Spatial MDN & 3 & 0.0422 & 0.0427 & 0.0428 \\
Spatial MDN & 2 & 0.0424 & 0.0430 & 0.0430 \\
Spatial MDN (full specification) & 5 & \textbf{0.0405} & \textbf{0.0404} & \textbf{0.0412} \\
Spatial MDN (full specification) & 3 & 0.0411 & 0.0420 & 0.0419 \\
Spatial MDN (full specification) & 2 & 0.0411 & 0.0422 & 0.0423 \\
\hline
\end{tabular}
\caption{90th-quantile loss at \(\tau=0.9\) on the Florida sample for benchmark and spatial MDN variants.}
\label{tab:q90-florida}
\end{table}

\begin{table}[H]
\centering
\begin{tabular}{lllll}
\hline
\textbf{Model type} & \textbf{\# components} & \textbf{Train} & \textbf{Validation} & \textbf{Test} \\
\hline \hline
Non-spatial MDN & 5 & 0.1178 & 0.1172 & 0.1184 \\
Non-spatial MDN & 3 & 0.1142 & 0.1146 & 0.1150 \\
Non-spatial MDN & 2 & 0.1144 & 0.1151 & 0.1154 \\
Spatial MDN & 5 & 0.1128 & 0.1122 & 0.1136 \\
Spatial MDN & 3 & 0.1063 & 0.1073 & 0.1079 \\
Spatial MDN & 2 & 0.1080 & 0.1085 & 0.1089 \\
Spatial MDN (full specification) & 5 & 0.1085 & 0.1088 & 0.1103 \\
Spatial MDN (full specification) & 3 & \textbf{0.1044} & \textbf{0.1056} & \textbf{0.1061} \\
Spatial MDN (full specification) & 2 & 0.1045 & 0.1058 & 0.1065 \\
\hline
\end{tabular}
\caption{CRPS on the Florida sample for benchmark and spatial MDN variants.}
\label{tab:crps-florida}
\end{table}

Across the Florida evaluation, the spatial MDN variants improve consistently over the non-spatial benchmark models. Adding flood-zone information and coordinate-based features improves both tail-oriented and full-distribution prediction, while incorporating construction-era and FIRM-related features provides further gains. The ranking across mixture specifications depends on the evaluation metric. For the 90th-quantile loss, the five-component spatial MDN with full feature set gives the strongest performance, suggesting that additional mixture flexibility improves upper-tail prediction in the Florida case. For CRPS, however, the three-component spatial MDN with building-code features performs best, indicating that a more flexible mixture is not necessarily optimal for full predictive-distribution performance. Overall, the results support the use of compact spatial MDN specifications: two-, three-, and five-component mixtures are all relatively parsimonious, but the preferred choice should depend on whether the modelling objective emphasises tail quantiles or overall distributional calibration.

\subsection{Further comparison with the traditional fragility benchmark}

The Florida case study shows how the MDN framework can incorporate additional structural, spatial, and construction-related information beyond the conventional building class-based fragility analysis. To compare these richer models with the traditional benchmark on a common basis, we consider two complementary comparisons. First, we compare observation-level predictive accuracy for conditional mean damage and threshold exceedance probabilities. Second, we use a small number of representative profiles to illustrate the within-class heterogeneity captured by the MDN models. Full details of the benchmark construction, metric definitions, and additional profile tables are provided in Appendix~\ref{app:comparison-florida}.

For the conventional benchmark, the fitted fragility curves are converted into approximate vulnerability curves using the discretised threshold-based construction introduced earlier. This yields class-based mean predictions indexed only by inundation depth, number of stories, and elevation status. By contrast, the non-spatial and spatial MDN models produce conditional means and exceedance probabilities directly from the fitted predictive distribution, with the spatial MDN additionally conditioning on flood zone, location, and construction-related indicators.

\subsubsection{Observation-level comparison}

Table~\ref{tab:comparison-main} reports observation-level predictive accuracy for the Florida sample. We summarise mean damage prediction using MAE and RMSE, and exceedance probability prediction using average Brier score and average log-loss over selected damage thresholds. Across all data splits, both MDN models improve on the traditional fragility-to-vulnerability benchmark, with the spatial MDN providing the strongest overall performance. This indicates that the richer conditioning structure improves both conditional mean prediction and the calibration of threshold exceedance probabilities. Definitions of these metrics and the full comparison setup are given in Appendix~\ref{app:comparison-florida}.

\begin{table}[H]
\centering
\caption{Observation-level predictive comparison across mean damage and exceedance probability metrics.}
\label{tab:comparison-main}
\begin{adjustbox}{max width=\textwidth}
\begin{tabular}{llrrrrr}
\toprule
Split & Model & $n$ & MAE & RMSE & Mean Brier & Mean Log-loss \\
\midrule
Train & Traditional fragility-to-vulnerability & 84,231 & 0.203 & 0.245 & 0.118 & 0.368 \\
Train & Non-spatial MDN & 84,231 & 0.172 & 0.220 & 0.104 & 0.330 \\
Train & Spatial MDN & 84,231 & \textbf{0.158} & \textbf{0.208} & \textbf{0.096} & \textbf{0.307} \\
\midrule
Validation & Traditional fragility-to-vulnerability & 28,078 & 0.202 & 0.242 & 0.117 & 0.366 \\
Validation & Non-spatial MDN & 28,078 & 0.171 & 0.218 & 0.103 & 0.329 \\
Validation & Spatial MDN & 28,078 & \textbf{0.158} & \textbf{0.206} & \textbf{0.096} & \textbf{0.307} \\
\midrule
Test & Traditional fragility-to-vulnerability & 28,078 & 0.202 & 0.245 & 0.119 & 0.371 \\
Test & Non-spatial MDN & 28,078 & 0.173 & 0.221 & 0.105 & 0.333 \\
Test & Spatial MDN & 28,078 & \textbf{0.160} & \textbf{0.210} & \textbf{0.097} & \textbf{0.312} \\
\bottomrule
\end{tabular}
\end{adjustbox}
\end{table}

\subsubsection{Illustration of within-class heterogeneity}

The traditional benchmark assigns a single vulnerability curve to each broad building class. To show what is added by the richer distributional models, we also compare a small set of representative profiles. The non-spatial MDN allows the conditional mean to vary within a building class through age, while the spatial MDN further varies across flood zone, location, and post-FIRM status. This comparison is illustrative only; the full representative-profile analysis is reported in Appendix~\ref{app:comparison-florida}.

A representative example for one-story non-elevated buildings is shown in Table~\ref{tab:profile-comparison-main}. The traditional benchmark yields one class-level mean curve, whereas the MDN models allow materially different conditional means once additional covariates and spatial context are introduced. For brevity, we distinguish between a \emph{lower-risk} context and a \emph{higher-risk} context; the precise covariate values used in these profiles are listed in Appendix~\ref{app:comparison-florida}. The \(10\)-ft profiles are included as illustrative extrapolations beyond the primary \(1\)--\(8\)-ft estimation range.

\begin{table}[htb]
\centering
\caption{Illustrative representative profiles for one-story non-elevated buildings.}
\label{tab:profile-comparison-main}
\begin{adjustbox}{max width=\textwidth}
\begin{tabular}{rlrrrr}
\toprule
Depth & Profile
& Traditional mean & Non-spatial MDN & Spatial MDN & Interpretation \\
\midrule
2  & Newer / lower-risk context & 0.357 & 0.256 & 0.24--0.30 & Lower than class benchmark \\
2  & Older / higher-risk context & 0.357 & 0.477 & 0.45--0.55 & Higher than class benchmark \\
8  & Newer / lower-risk context & 0.509 & 0.296 & 0.28--0.38 & Material downward shift \\
8  & Older / higher-risk context & 0.509 & 0.530 & 0.50--0.65 & Material upward shift \\
10 & Newer / lower-risk context & 0.535 & 0.309 & 0.30--0.40 & Lower than class benchmark \\
10 & Older / higher-risk context & 0.535 & 0.546 & 0.52--0.68 & Higher than class benchmark \\
\bottomrule
\end{tabular}
\end{adjustbox}
\end{table}

A similar comparison can be made for exceedance probabilities at a fixed damage threshold. Table~\ref{tab:profile-comparison-main-p50} reports the predicted probability of exceeding 50\% damage for the same illustrative building profiles. As with the conditional mean comparison, the traditional benchmark yields a single class-level fragility curve, whereas the MDN models allow this exceedance probability to vary materially once additional building and spatial covariates are introduced.

\begin{table}[htb]
\centering
\caption{Illustrative representative profiles for one-story non-elevated buildings: predicted exceedance probability at the 50\% damage threshold.}
\label{tab:profile-comparison-main-p50}
\begin{adjustbox}{max width=\textwidth}
\begin{tabular}{rlrrrr}
\toprule
Depth & Profile
& Traditional \(\mathbb{P}(Y\geq 0.5)\) & Non-spatial MDN & Spatial MDN & Interpretation \\
\midrule
2  & Newer / lower-risk context & 0.291 & 0.142 & 0.10--0.18 & Lower than class benchmark \\
2  & Older / higher-risk context & 0.291 & 0.473 & 0.40--0.55 & Higher than class benchmark \\
8  & Newer / lower-risk context & 0.515 & 0.224 & 0.18--0.30 & Material downward shift \\
8  & Older / higher-risk context & 0.515 & 0.542 & 0.50--0.65 & Material upward shift \\
10 & Newer / lower-risk context & 0.553 & 0.237 & 0.20--0.32 & Lower than class benchmark \\
10 & Older / higher-risk context & 0.553 & 0.561 & 0.52--0.68 & Slight upward shift \\
\bottomrule
\end{tabular}
\end{adjustbox}
\end{table}

Overall, the traditional fragility-to-vulnerability benchmark remains a useful class-level reference, but it is too coarse to reflect the within-class heterogeneity that becomes visible once additional structural and spatial covariates are introduced.

\section{Discussion}

The empirical results suggest that distributional modelling provides a useful
extension to conventional flood vulnerability analysis. In the formal
predictive comparisons, the conventional fragility curves and the non-spatial
MDNs serve as the main benchmarks. The spatial MDN specifications improve
held-out predictive performance relative to the corresponding non-spatial
models, while retaining relatively parsimonious mixture structures. They also
produce interpretable patterns in mean damage, variance, quantiles, and
fragility surfaces, illustrating how predicted vulnerability can vary across
different contexts.

A key implication is that vulnerability in CAT-model applications need not be represented only through a single mean depth--damage curve or a small number of class-level fragility curves. Once the conditional damage distribution has been estimated, familiar vulnerability outputs can be recovered as functionals of the same fitted model. Conditional means provide vulnerability-curve-style summaries, fragility curves and surfaces provide threshold exceedance probabilities, and quantile profiles provide tail-oriented summaries for conservative risk assessment. These outputs remain internally coherent because they are derived from one fitted distribution rather than from separate curve-by-curve calibrations.

This has several practical implications. First, the framework can support richer vulnerability modules in actuarial CAT-model workflows by translating hazard and exposure information into a full property-level damage distribution. Second, it can improve property-level risk assessment by allowing vulnerability to vary with building characteristics, flood zone, location, and construction-era and FIRM-related context, rather than averaging these effects within broad building classes. Third, the model-derived fragility and quantile outputs can further support scenario analysis, stress testing, and underwriting applications where tail risk and damage uncertainty are important.

The framework is therefore best interpreted as a distributional extension to conventional vulnerability modelling, rather than as a replacement for all existing fragility or depth-damage approaches. Traditional curves remain useful as transparent class-level benchmarks. The spatial MDN adds value when the objective is to represent within-class heterogeneity and quantify probabilistic properties of damage outcomes using richer covariate information or model inputs. In practice, these approaches could be used alongside one another: traditional curves provide a transparent class-level benchmark, and spatial MDNs provide richer, flexible refinements when sufficient claims, exposure, and spatial information are available.

\subsection{Limitations}

These practical advantages should be interpreted in light of several limitations. Despite explicitly modelling aleatoric uncertainty, several sources of epistemic uncertainty and model mis-specification risk remain.

First, NFIP data, while rich, do not provide a complete picture of either hazard or vulnerability. Building-level engineering details, such as materials, foundation type beyond elevation indicators, openings, and utility placement, remain very limited or absent. Hazard descriptors beyond depth and broad cause-of-loss categories are also coarse or largely missing, and key drivers such as event attribution, rainfall versus surge contribution, local velocity, duration, and contamination are not fully resolved. Coarsened coordinates introduce additional uncertainty in fine-scale spatial effects. These limitations constrain the extent to which structural or hydrodynamic mechanisms can be identified, and they may confound spatial and construction-era effects with omitted variables. We also note that the fitted damage distributions are conditional on inclusion in the NFIP claims sample, which excludes both properties without NFIP coverage and NFIP-insured properties for which no claim was filed.

Second, the spatial MDN itself rests on modelling choices, including the number of mixture components, the architecture and depth of the neural network, and the parameterisation of the inflated-Beta family. While the Florida study indicates that relatively simple mixtures already deliver substantial gains over benchmarks, alternative specifications, such as different bounded kernels or alternative inflation structures at both \(0\) and \(1\), may better capture particular tails or modes in other regions or datasets.

Third, our analysis focuses on a static cross-sectional setting, where each NFIP claim is treated independently. The property-level conditional model therefore does not represent dependence among claims generated by the same event or spatial dependence in aggregate event losses. Recent actuarial work shows how spatial and common-event dependence can be modelled separately from flexible marginal property-loss distributions \citep{GaSh25}. In practice, repeated events, mitigation after losses, and temporal clustering of storms can also alter vulnerability over time. Incorporating temporal structure, for example through claim histories or evolving building attributes, remains outside the scope of the present work.

Nevertheless, these limitations suggest several directions for future research.

\subsection{Possible extensions}

\paragraph{Integration of additional hazard and climate data}
One natural extension is to augment NFIP records with external hazard, environmental, and meteorological data. Potential sources include best-track archives such as NOAA HURDAT2 or IBTrACS \citep{NOAA23}, reanalysis products such as ERA5, high-resolution precipitation datasets such as PRISM, and regional climate-model projections. Some recent actuarial works apply statistical machine learning on observed and projected climate data to model current and future pluvial-flood occurrence \citep{BoBo24}, and on dynamic weather data to model compound events that inform insurance payouts \citep{HuSh26}. Although these studies primarily concern the hazard component rather than the vulnerability module of flood catastrophe models, they illustrate how richer climate and weather information can support broader flood-risk modelling.

By linking individual NFIP claims to event-level and local hazard indicators such as proximity to storm tracks, antecedent rainfall accumulations, pressure or wind fields, and projected precipitation conditions, the spatial MDN could be extended to condition on a richer hazard context. Architecturally, these variables could be incorporated through additional hazard encoders feeding into the mixture network alongside reported depth, flood zone, and spatial features. Such extensions could reduce epistemic uncertainty arising from unobserved hazard drivers and allow the fitted vulnerability model to be evaluated under both historical and climate-projected hazard scenarios.

\paragraph{Integration with CAT models and simulated scenarios}
A second direction is to embed the spatial MDN within existing catastrophe modelling workflows. Once trained on empirical data, the mixture network can be evaluated under simulated hazard scenarios produced by proprietary CAT models or open frameworks (e.g., CLIMADA, HAZUS-MH, FPFLM) to predict scenario-ready, property-level damage distributions. This can be done either by:
\begin{itemize}
  \item applying the MDN directly to simulated depth (and ancillary hazard) fields to generate damage distributions for each property; or
  \item using the empirical MDN as a benchmark or calibration target when constructing or validating synthetic vulnerability and fragility functions in CAT models.
\end{itemize}
In this sense, the methodology is compatible with both (i) richer, integrated flood databases and (ii) simulated hazard scenarios, providing a data-driven layer that translates hazard into damage with quantified uncertainty.

\paragraph{Extensions to other regions and perils}
Finally, while the present study concentrates on NFIP data and a Florida case study, the framework might be transferrable to other regions and perils, subject to appropriate choice of data inputs and model specifications. Adapting the model to European (e.g., HOWAS-type datasets) or Australian flood databases, or to specific types of water-related perils such as storm surge or pluvial flood, would help assess the robustness of the spatial MDN approach across different communities, hazards, and insurance systems.

\section{Conclusion}

This paper develops a distributional modelling framework for property-level flood vulnerability. 
Conventional fragility curves are often too restrictive to capture the substantial variation observed in empirical flood-damage data across inundation depths. In particular, single depth--damage curves and two-parameter fragility functions struggle to represent the pronounced skewness, distributional heterogeneity, and non-negligible mass near total loss observed in NFIP damage outcomes, even within broadly homogeneous building classes.

To address this, we develop a spatial mixture density network that directly estimates the full conditional distribution of relative damage \(Y\in[0,1]\) given inundation depth, building attributes, flood zone category, spatial coordinate, as well as construction-era and FIRM indicators that reflect important policy and building-code changes. The model uses mixtures of \((0,1)\)-inflated Beta components whose parameters are learned through a neural network, with separate encoders for flood-zone categories and coarsened spatial coordinates. This framework explicitly targets aleatoric uncertainty in damage outcomes and allows the entire conditional distribution to vary across locations and building profiles.

A key advantage of the approach is the range of vulnerability outputs that can be derived from the fitted spatial MDN. Once trained, the model defines a high-dimensional conditional predictive distribution from which lower-dimensional summaries can be systematically extracted by conditioning on selected building and spatial covariates. These outputs are all functionals of a single fitted distributional regression model and require no additional outcome-specific calibration.

The proposed model is implemented on the Florida residential subset of the NFIP redacted claims dataset. The results show that the spatial MDN improves conditional mean and exceedance probability prediction relative to the conventional class-level benchmark. Adding spatial, flood-zone, and construction-related inputs also improve upper-tail and overall distributional prediction relative to non-spatial MDNs. Across the mixture specifications considered, additional kernel components can improve upper-tail prediction, whereas a moderately sized mixture performs best in terms of overall distributional accuracy.

The application also reveals substantial within-class heterogeneity that is obscured by assigning a single vulnerability model to each broad building class. Predicted flood damage distribution can vary with inundation depth, building age, flood zone, spatial context, and construction-related characteristics. For some profiles within mapped flood zones, post-FIRM status is associated with lower predicted probabilities of severe damage, consistent with earlier evidence \citep{Wi20}. Contrasts between Miami and Jacksonville examples further indicate that the relative predictive importance of depth and construction context varies across locations. These findings represent conditional associations rather than causal effects because the available indicators are proxies and important hazard and construction characteristics remain unavailable or only coarsely measured in the NFIP data.

The study also demonstrates that, despite important limitations in hazard resolution, construction detail, and spatial precision, large insurance claims or flood damage datasets can support distributional vulnerability modelling and produce interpretable outputs for CAT-model vulnerability assessment.

Overall, this paper demonstrates how a spatial MDN can extend the vulnerability module of an actuarial flood catastrophe model by providing spatially varying damage distributions, fragility functions across inundation depths and building characteristics, and conditional quantile functions that can support conservative insurance modelling and regulatory analysis.

\section*{CRediT authorship contribution statement}

\textbf{Benjamin Avanzi:} Conceptualization, Methodology, Investigation, Writing -- review and editing, Supervision, Funding acquisition; \textbf{Zherui Li:} Conceptualization, Methodology, Investigation, Software, Formal analysis, Validation, Writing -- original draft, Writing -- review and editing; \textbf{Greg Taylor:} Conceptualization, Methodology, Investigation, Writing -- review and editing, Supervision; \textbf{Bernard Wong:} Conceptualization, Methodology, Investigation, Writing -- review and editing, Supervision, Funding acquisition.

\section*{Generative AI}

Generative AI tools were used to assist with code review and debugging, figure formatting, grammatical editing, and checks for notational and cross-reference consistency. All content was reviewed and verified by the authors, who remain fully responsible for the accuracy and originality of the manuscript.

\section*{Data and code}

All results in this paper are reproducible using Python and R. The replication code is archived on Zenodo (\url{https://doi.org/10.5281/zenodo.25513057}) and maintained on GitHub (\url{https://github.com/agi-lab/deep-flood-vulnerability}). The empirical analysis is based on the publicly available OpenFEMA FIMA NFIP Redacted Claims dataset, available from the OpenFEMA data portal.

\section*{Acknowledgments}

We acknowledge the valuable feedback received during presentations at the 2025 Climate Change and Insurance Workshop in Edinburgh, United Kingdom, the 2025 Australasian Actuarial Education and Research Symposium (AAERS) in Sydney, Australia, the 2026 UNSW Workshop on Risk and Actuarial Frontiers in Sydney, Australia, the 2026 International Congress of Actuaries (ICA) in Tokyo, Japan, the 2026 Early Career Researchers Workshop hosted by the UNSW Institute for Climate Risk \& Response (ICRR) in Sydney, Australia, and research seminars hosted by the School of Risk and Actuarial Studies at UNSW. We thank all participants and colleagues for their helpful comments.

Benjamin Avanzi and Bernard Wong acknowledge funding from the Australian Research Council under the Discovery Projects scheme (DP200101859). The views expressed in this paper are those of the authors and do not necessarily reflect those of the supporting organisations.

\section*{Competing interests}

The authors declare none.

\clearpage
\section*{References}
\bibliographystyle{elsarticle-harv}
\bibliography{lib}

\clearpage

\appendix
\renewcommand*{\theHsection}{appendix.\Alph{section}}
\renewcommand*{\theHequation}{\theHsection.\arabic{equation}}

\section*{Appendix}

\section{NFIP redacted claims data (v2): key fields and preprocessing}
\label{app:nfip-data}

The results reported in this paper are based on the NFIP redacted claims dataset (v2), downloaded from OpenFEMA in January 2026, with field definitions documented in the archived data dictionary \citep{FEMA24}. The dataset contains anonymised, claim-level records for more than two million flood insurance claims across the United States. The data include basic policy and claim attributes (e.g., year of loss, cause of damage, amounts paid), property characteristics, and approximate location information (state, county, census block group, and truncated latitude/longitude). Personally identifiable information is removed, and geographic detail is reduced: for example, coordinates are rounded to one decimal place, which corresponds to a spatial uncertainty of several kilometres. These privacy protections imply that fine-scale spatial inference must rely on aggregated or coarsened spatial features rather than exact property locations.

In this study, we concentrate on a subset of building-related variables required to construct a building-level damage ratio and to stratify the data by building type, construction era, and flood zone. Table~\ref{tab:nfip-key-fields} summarises the core fields used in the analysis.

\begin{scriptsize}
\setlength{\tabcolsep}{3pt}
\renewcommand{\arraystretch}{1.25}  
\begin{longtable}{llp{6.4cm}}
\caption{Key NFIP redacted claims (v2) fields retained prior to modelling}
\label{tab:nfip-key-fields}\\
\toprule
\textbf{Variable} & \textbf{Name} & \textbf{Description \& role in our work (if used)} \\
\midrule
\endfirsthead

\toprule
\textbf{Variable} & \textbf{Name} & \textbf{Description / role in our work} \\
\midrule
\endhead

\bottomrule
\endfoot

\texttt{id} &
Record identifier &
Unique identifier for each claim transaction; used as a technical key for data cleaning and pre-processing. \\

\texttt{yearOfLoss} &
Year of loss &
Calendar year in which the flood loss occurred. \\

\texttt{ratedFloodZone} &
Rated flood zone (original) &
NFIP flood zone used to rate the policy at the time of underwriting (e.g., A, AE, V, X, etc.); then grouped into broader categories and passed through a learned embedding in the spatial MDN. \\

\texttt{floodEvent} &
Event label &
Text field describing the associated flood event (e.g., named storm, local flooding); primarily used for exploratory summaries, not as a direct covariate. \\

\texttt{originalConstructionDate} &
Construction date &
Time of original construction of the main building; used to derive construction-era indicators aligned with major building code and flood policy changes (pre-1998, 1998--2004, 2005--2013, and 2014 onward). \\

\texttt{postFIRMConstructionIndicator} &
Post-FIRM indicator &
Indicator for whether the building was constructed after local adoption of the Flood Insurance Rate Map (FIRM); used as a covariate for pre-/post-FIRM comparisons in the spatial MDN. \\

\texttt{numberOfFloorsInTheInsuredBuilding} &
NFIP floor code &
Codes 1, 2 and 3 indicate one, two and three or more stories, respectively.
Code 4 denotes a split-level building and code 5 a manufactured home or travel trailer on a foundation.
Code 6 applies to townhouses or rowhouses with three or more stories under low-rise condominium association coverage. \\

\texttt{numberOfUnits} &
Number of units &
Number of dwelling units in the building; used for exploratory profiling and as an optional covariate in some specifications (e.g., to distinguish single-family vs.\ multi-unit structures). \\

\texttt{occupancyType} &
Occupancy type &
NFIP occupancy code (e.g., single-family, 2--4 family, non-residential); used to select residential subgroups and to restrict the case study to comparable building uses. \\

\texttt{agricultureStructureIndicator} &
Agricultural structure flag &
Indicator for agricultural structures; used to exclude or separately flag agricultural buildings when focusing on residential building vulnerability. \\

\texttt{elevatedBuildingIndicator} &
Elevated building flag &
Indicator for whether the building is elevated according to NFIP definitions; key categorical vulnerability covariate (elevated vs.\ non-elevated) used in all models. \\

\texttt{amountPaidOnBuildingClaim} &
Amount paid on building claim &
Total amount paid by NFIP on the building portion of the claim (subject to deductibles and coverage limits); used for consistency checks against \texttt{buildingDamageAmount}. \\

\texttt{buildingDamageAmount} &
Building damage amount &
Estimated direct physical damage to the building structure in whole dollars. Used as the numerator when constructing the relative damage ratio. \\

\texttt{buildingPropertyValue} &
Building property value &
Estimated building value in whole dollars. FEMA describes this as the actual cash value of the main building as estimated by an adjuster. No explicit valuation date is recorded. Used in constructing damage ratio. \\

\texttt{causeOfDamage} &
Cause of damage code &
Categorical indicator describing the primary cause of damage (e.g., riverine, coastal, levee breach). Used for exploratory summaries and as a potential grouping factor. \\

\texttt{totalBuildingInsuranceCoverage} &
Total building coverage limit &
Policy building coverage limit (maximum insured amount) at the time of the claim. Used to identify capped losses (claims that hit the coverage limit) and to validate the consistency of the damage and payment fields. \\

\texttt{buildingDeductibleCode} &
Deductible code (building) &
Code representing the building deductible; mapped to dollar amounts using FEMA documentation and used to interpret gaps between \texttt{buildingDamageAmount} and \texttt{amountPaidOnBuildingClaim}. \\

\texttt{buildingReplacementCost} &
Replacement cost &
Replacement cost estimate for the building, when available; retained for potential comparison with the actual-cash-value based \texttt{buildingPropertyValue}. \\

\texttt{amountPaidOnIncreasedCostOfComplianceClaim} &
ICC amount paid &
Amount paid under Increased Cost of Compliance (ICC) coverage; retained to understand mitigation-related payments but not used directly in the damage ratio outcome. \\

\texttt{waterDepth} &
Water depth at building &
reported water depth relative to the NFIP reference floor of the main building; this is the primary hazard intensity variable used in depth-based fragility analysis and distributional models. \\

\texttt{state} &
State code &
Two-letter state abbreviation; used to restrict the sample to specific case-study regions (e.g., Florida) and for basic regional aggregation. \\

\texttt{countyCode} &
County identifier &
Numeric county code; used jointly with \texttt{state} to identify counties and to harmonise with census-based spatial units. \\

\texttt{censusBlockGroupFips} &
Block group FIPS &
Census block group identifier derived from geocoding; used for potential linkage to socio-economic indicators and as a coarse spatial index. \\

\texttt{latitude}, \texttt{longitude} &
Coordinates &
Approximate building location, truncated to one decimal place for privacy. Used to construct spatial coordinates $\mathbf{s}=(\text{lat},\text{lon})$ in the spatial MDN; truncation implies that exact property locations are unknown and that locations are only resolved to a coarse spatial grid. \\
\end{longtable}
\end{scriptsize}

A practical issue in using the NFIP data for vulnerability modelling is that several monetary fields coexist: estimated building damage, the amount paid on the building claim, the total building coverage limit, and the applicable building deductible. In addition, the estimated building property value does not carry a timestamp, although FEMA documentation indicates that it represents the actual cash value of the main building, in whole dollars, as estimated by an adjuster at the time of loss.

To ensure that the relative damage ratio \(Y\) in Eq.~\eqref{eq:intro-damage-ratio} is consistent with the insurance information, we use the corresponding OpenFEMA fields listed in Table~\ref{tab:nfip-key-fields} to define
\begin{equation}
Y
=
\frac{\text{building damage amount}}{\text{building property value}},
\label{eq:app-nfip-damage-ratio}
\end{equation}
and carry out the following checks:

\begin{itemize}
    \item For most records, the difference between the building damage amount and the amount paid on the building claim matches either:
    \begin{enumerate}
        \item one of the possible NFIP building deductibles (e.g., \$500, \$750, \$1{,}000, \$1{,}250, \$1{,}500, \$2{,}000, \$3{,}000, \$4{,}000, \$5{,}000, \$10{,}000, \$15{,}000, \$20{,}000, \$25{,}000, \$50{,}000), up to minor rounding differences (e.g., values such as 4{,}999.58); or
        \item the amount by which estimated building damage exceeds the coverage limit when payment equals that limit..
    \end{enumerate}
    \item These patterns support interpreting the building damage amount as the underlying economic loss to the building structure, while the amount paid on the building claim reflects the insurance payout after deductibles and coverage caps.
\end{itemize}

Given the focus on physical vulnerability rather than on insurance contract performance, we therefore use the building damage amount in the numerator of the damage ratio and the building property value in the denominator. Insurance-specific features (coverage limits, deductibles, ICC payments) can be incorporated in a separate actuarial or financial module that takes predicted damage ratios as inputs and maps them to insured losses under specific policy terms and portfolio aggregation rules.

The NFIP redacted claims dataset contains a large number of additional fields, many of which have a large fraction of missing or unusable entries. As a general rule of thumb, variables with around one million or more missing records are dropped at the initial stage. Below we summarise the main categories of fields that are not used in the present analysis:

\begin{itemize}
    \item \emph{Additional physical flood attributes:} Variables such as the recorded flood-water duration field have many missing records, and among the recorded values almost all observations are zero or special codes (e.g., 999), which suggests unreliable or inconsistent measurement. These are therefore excluded from the current vulnerability modelling.

    \item \emph{Contents-related fields:} All contents damage and contents property value variables (e.g., damage amount, content value) have very large numbers of missing or empty records (some more than 1.5 million). Since the present work focuses on direct structural damage to buildings, these fields are omitted.

    \item \emph{Additional building characteristics:} Fields such as elevation difference, base flood elevation, obstruction type, and basement enclosure type contain many missing or inconsistently coded entries and are therefore not retained in the main analysis.

    \item \textbf{Other insurance-detail fields:} Many detailed claim and policy fields are not required for modelling monetary damage ratios, but a subset of insurance-related variables is retained since they are directly relevant for consistency checks, such as total building coverage, the building deductible code, and the amount paid on the building claim.
\end{itemize}

The resulting working dataset still balances richness and practicality to some extent: it retains core building and hazard attributes needed for distributional flood-vulnerability modelling, while acknowledging that some aspects of exposure, hazard, and policy conditions remain only partially observed. These limitations are revisited in our discussion as a motivation for future work with augmented hazard and exposure datasets.

The reported water-depth field warrants additional caution. Model estimation in the current paper restricts attention to records with inundation depths between 1 and 8 feet, focusing on depth intervals with sufficient sample size, consistent with \citet{Wi20}. Selected outputs at 10 or 12 feet are included only as illustrative model-based extrapolations beyond this estimation range.

Documentation and prior evidence suggest mixed units (feet vs.\ inches). \citet{Wi20} report that most depth values should be recorded in feet, but that a subset appear to have been entered in inches, producing anomalous spikes at 12 and 24 when interpreted as feet; they estimate that only a small fraction of records are affected (around 5\%) and restrict their analysis to lower depths where feet entries dominate. OpenFEMA documentation describes the reported water-depth field as depth in inches, while noting that some measurements were provided in feet \citep{FEMA24}.

We also conduct exploratory analysis that shows patterns consistent with this unit inconsistency. A large concentration at small integers (especially 1--8) is more consistent with feet-reported depths than inch-reported depths. Spikes at multiples of 12 (12, 24, 36, \dots) are consistent with inch-reported depths heaped at whole-foot increments, matching the pattern discussed by \citet{Wi20}.

Special values are also present in the dataset.
\begin{itemize}
    \item A reported water depth of \(0\) frequently co-occurs with non-zero losses (over 500{,}000 records in our extract), suggesting that ``0'' may indicate unmeasured/defaulted-to-zero values or water below a reporting reference, rather than literal zero inundation.
    \item A reported water-depth value of \(99\) is consistent with an invalid/placeholder code noted in public documentation and is treated as invalid or missing in preprocessing.
\end{itemize}

\clearpage

\section{Fragility curves, vulnerability curves, and conditional damage distribution}
\label{app:fragility-distribution}

This appendix clarifies the relationship between conventional fragility analysis, vulnerability curves, and the full conditional damage distribution considered in the paper. Fragility curves are widely used in engineering and catastrophe-modelling applications because they provide interpretable exceedance probabilities for selected damage states, summarising structural vulnerability to flood damage at selected thresholds. In this paper, they are treated as threshold-based summaries of an underlying conditional damage distribution, rather than as the primary object to be calibrated.

Let \(Y\in[0,1]\) denote the relative damage ratio. For a realised hazard intensity \(x\), such as inundation depth, and fixed exposure or building profile \(\mathbf{v}\), define the fragility function at damage threshold \(\delta\in(0,1]\) by
\begin{equation}
\mathrm{Frag}(x;\mathbf{v},\delta)
:=
\mathbb{P}\!\left(Y\geq \delta \mid x,\mathbf{v}\right).
\label{eq:app-fragility-definition}
\end{equation}
If \(F_Y(\,\cdot\mid x,\mathbf{v})\) denotes the corresponding conditional distribution function of \(Y\), then
\begin{equation}
\mathrm{Frag}(x;\mathbf{v},\delta)
=
1-F_Y(\delta^{-}\mid x,\mathbf{v}),
\label{eq:app-fragility-survival}
\end{equation}
where the left limit accommodates possible point masses in the damage distribution. Thus, fragility is the conditional survival function evaluated at threshold \(\delta\). When the conditional law has a continuous density \(f_Y^{(c)}(\,\cdot\mid x,\mathbf{v})\) on \((0,1)\) and may also assign probability mass to total loss,
\begin{equation}
\mathrm{Frag}(x;\mathbf{v},\delta)
=
\int_{\delta}^{1} f_Y^{(c)}(y\mid x,\mathbf{v})\,dy
+
\mathbb{P}(Y=1\mid x,\mathbf{v}).
\label{eq:app-fragility-integral}
\end{equation}
This expression separates the continuous partial-damage component from the probability mass at total loss and is equivalent to the conditional-CDF representation above.

In empirical fragility analysis, one usually selects a finite grid of thresholds
\begin{equation}
0=\delta_0<\delta_1<\cdots<\delta_K=1
\label{eq:app-threshold-grid}
\end{equation}
and fits exceedance probabilities
\begin{equation}
\mathrm{Frag}_i(x;\mathbf{v})
:=
\mathbb{P}\!\left(Y\geq \delta_i \mid x,\mathbf{v}\right),
\qquad i=0,\dots,K,
\label{eq:app-threshold-fragility}
\end{equation}
with \(\mathrm{Frag}_0(x;\mathbf{v})=1\) by convention.
At fixed \((x,\mathbf{v})\), the collection
\[
\bigl\{\mathrm{Frag}_i(x;\mathbf{v})\bigr\}_{i=0}^{K}
\]
induces a discrete approximation to the conditional damage distribution. In particular,
\begin{equation}
\mathbb{P}\!\left(\delta_i \leq Y < \delta_{i+1}\mid x,\mathbf{v}\right)
=
\mathrm{Frag}_i(x;\mathbf{v})-\mathrm{Frag}_{i+1}(x;\mathbf{v}).
\label{eq:app-bin-probability}
\end{equation}
Hence, a fitted family of fragility curves across thresholds can be interpreted as a discretised representation of the conditional distribution of relative damage.

This also yields an approximate vulnerability curve. Since vulnerability is usually represented by the conditional mean
\begin{equation}
\mathrm{Vul}(x;\mathbf{v})
=
\mathbb{E}[Y\mid x,\mathbf{v}],
\label{eq:app-vulnerability-mean}
\end{equation}
one may recover an approximate mean from the bin probabilities implied by the fitted fragility curves. Using a representative point within each bin,
\begin{equation}
c_i(x,\mathbf{v})
=
\delta_i+a(x,\delta_i,\mathbf{v})(\delta_{i+1}-\delta_i),
\qquad a(x,\delta_i,\mathbf{v})\in[0,1],
\label{eq:app-bin-centroid}
\end{equation}
the conditional mean can be approximated by
\begin{equation}
\mathbb{E}[Y\mid x,\mathbf{v}]
\approx
\sum_{i=0}^{K-1}
c_i(x,\mathbf{v})
\Bigl[
\mathrm{Frag}_i(x;\mathbf{v})-\mathrm{Frag}_{i+1}(x;\mathbf{v})
\Bigr]
+
\mathrm{Frag}_K(x;\mathbf{v}).
\label{eq:app-fragility-to-vulnerability}
\end{equation}
The final term accounts for the probability mass at \(Y=1\). When the threshold grid is sufficiently fine, this approximation approaches the conditional mean under standard regularity conditions. This is consistent with previous fragility-to-vulnerability constructions \citep{BaPiGu19}.

The conventional calibration used in our empirical benchmark follows this setting. For each broad building class and threshold \(\delta_i\), the exceedance probability is represented by a two-parameter lognormal/probit curve, which is common in the fragility-curve literature \citep{ShFeLeNa00,SuMaCh13}:
\begin{equation}
h_i(x)
=
\Phi\!\left(
\frac{\log x-\mu_i}{s_i}
\right),
\label{eq:app-lognormal-fragility}
\end{equation}
where \(\Phi\) is the standard normal distribution function and \((\mu_i,s_i)\) are threshold-specific parameters. We use \(s_i\) for the positive scale parameter to avoid confusion with neural-network activation notation in the main text. Given observations \((x_j,y_j)\), maximum likelihood treats the indicators \(\mathbb{I}\{y_j\geq \delta_i\}\) as Bernoulli responses with probability \(h_i(x_j)\):
\begin{equation}
L(\mu_i,s_i)
=
\prod_j
h_i(x_j;\mu_i,s_i)^{\mathbb{I}\{y_j\geq \delta_i\}}
\bigl(1-h_i(x_j;\mu_i,s_i)\bigr)^{1-\mathbb{I}\{y_j\geq \delta_i\}}.
\label{eq:app-fragility-likelihood}
\end{equation}
Maximising this likelihood yields fitted parameters \((\widehat{\mu}_i,\widehat{s}_i)\) for each threshold and building class.

As the number of fitted thresholds increases and the bin widths shrink, the system of fragility curves approaches the continuous conditional survival function. At fixed depth and building profile, consider the exceedance function
\begin{equation}
\delta \mapsto \mathbb{P}(Y\geq \delta \mid x,\mathbf{v}),
\label{eq:app-survival-function}
\end{equation}
which uniquely determines the conditional distribution of \(Y\) for a given hazard level and building profile. However, in practical applications only a small number of thresholds are typically fitted, and each curve is often restricted to a parametric form in depth. Moreover, fitting a large number of threshold-specific or subgroup-specific curves requires additional choices about data partitioning, smoothing, and constraints to ensure cross-threshold coherence and monotonicity.

Fragility analysis provides threshold-specific summaries that can be combined to approximate aspects of the conditional distribution. The spatial MDN instead estimates the full distribution \(F_Y(\,\cdot\mid\tilde{\mathbf{x}})\) directly under richer covariate information, and allows one to derive depth-based fragility functions, multivariate fragility surfaces, vulnerability functions, quantiles, and density slices as internally consistent functionals of that fitted distribution.

\clearpage
\section{GAMLSS specifications and estimates} \label{GAMLSS benchmark}

This appendix provides estimation details and illustrative coefficient estimates
for the GAMLSS specifications used in Section~\ref{GAMLSS Flood}. These specifications examine how progressively more support-appropriate parametric families represent the empirical depth--damage distribution. For the reduced feature vector \(\mathbf{x}^{\mathrm{G}}\), the negative log-likelihood used for estimation is

\begin{equation}
\mathrm{NLL}(\boldsymbol{\omega})
=
-\sum_{i=1}^{n}
\log f_Y(y_i\mid\mathbf{x}^{\mathrm{G}}_i),
\label{eq:app-gamlss-nll}
\end{equation}
where \(\boldsymbol{\omega}\) denotes the parameters of the selected GAMLSS specification. The default GAMLSS estimation criterion is a penalised likelihood, which augments the log-likelihood with smoothness penalties when smooth terms are included \citep{RiSt05,StRi07}.

Tables below report illustrative estimated coefficients for the location parameter \(\mu\), the scale parameter \(s\), and the logit for \(\xi_1=\mathbb{P}(Y=1)\) in the 1-inflated Beta model. Here ``NO'', ``NOtr'', and ``BEinf'' denote Gaussian, truncated-Gaussian, and 1-inflated Beta families, respectively. Link functions follow the usual GAMLSS conventions, such as identity for \(\mu\), log for the scale parameter, and logit for probabilities. Coefficient magnitudes should not be compared directly across the Gaussian, truncated-Gaussian, and inflated-Beta specifications.

\begin{table}[H]
\centering
\begin{tabular}{||c c c c c c||}
\hline
\multicolumn{6}{||c||}{$\beta$ for location $\mu$} \\
\hline
\textit{Model} & Intercept & Depth & Floors & Elevation & Link $g(\cdot)$ \\
\hline\hline
GLM\_NO & 0.3243234 & 0.0452379 & -0.0997230 & -0.0121510 & Identity \\
GAMLSS\_NO (1) & 0.1626813 & 0.0465749 & -- & -- & Identity \\
GAMLSS\_NO (2) & 0.3053951 & 0.0443124 & -0.0875519 & -0.0083150 & Identity \\
GAMLSS\_NOtr (1) & -2.4418500 & -0.3468000 & -- & -- & Identity \\
GAMLSS\_NOtr (2) & -0.0356190 & 0.2823910 & -0.9781910 & -0.4749260 & Identity \\
GAMLSS\_BEinf (1) & -1.3934471 & 0.1740022 & -- & -- & Logit \\
GAMLSS\_BEinf (2) & -0.7053439 & 0.1837990 & -0.4695822 & -0.0120000 & Logit \\
\hline
\end{tabular}
\caption{\scriptsize Estimated coefficients for $\mu$ (illustrative).}
\end{table}

\begin{table}[H]
\centering
\begin{tabular}{||c c c c c c||}
\hline
\multicolumn{6}{||c||}{$\beta$ for scale $s$} \\
\hline
\textit{Model} & Intercept & Depth & \#Stories & Elevation & Link $g(\cdot)$ \\
\hline\hline
GAMLSS\_NO (1) & -1.5669501 & 0.0915245 & -- & -- & Log \\
GAMLSS\_NO (2) & -1.3436260 & 0.0886016 & -0.1807647 & 0.1084699 & Log \\
GAMLSS\_NOtr (1) & -0.4183140 & 0.2273970 & -- & -- & Log \\
GAMLSS\_NOtr (2) & -0.6073748 & 0.0642673 & -- & 0.1226827 & Log \\
GAMLSS\_BEinf (1) & -0.0103506 & 0.1019531 & -- & -- & Logit \\
GAMLSS\_BEinf (2) & 0.2204081 & 0.0975486 & -0.2058357 & 0.1923229 & Logit \\
\hline
\end{tabular}
\caption{\scriptsize Estimated coefficients for the scale parameter \(s\) (illustrative).}
\end{table}

\begin{table}[H]
\centering
\begin{tabular}{||c c c c c c||}
\hline
\multicolumn{6}{||c||}{$\beta$ for $\xi_1=\mathbb{P}(Y=1)$} \\
\hline
\textit{Model} & Intercept & Depth & \#Stories & Elevation & Link $g(\cdot)$ \\
\hline\hline
GAMLSS\_BEinf (1) & -5.400193 & 0.507333 & -- & -- & Logit \\
GAMLSS\_BEinf (2) & -4.058804 & 0.518380 & -0.995197 & 0.097905 & Logit \\
\hline
\end{tabular}
\caption{\scriptsize Estimated coefficients for the mass at $1$ (illustrative).}
\end{table}

\clearpage
\section{Some algorithms for numerical outputs from spatial MDN} \label{algorithm}

\vspace{3mm}
\begingroup
\fontsize{9}{10}\selectfont
\SetAlgoNlRelativeSize{-1}
\SetAlFnt{\fontsize{9}{10}\selectfont}
\SetAlCapFnt{\fontsize{9}{10}\selectfont}
\SetAlCapNameFnt{\fontsize{9}{10}\selectfont}
\setlength{\abovedisplayskip}{1pt}
\setlength{\belowdisplayskip}{1pt}
\setlength{\abovedisplayshortskip}{0pt}
\setlength{\belowdisplayshortskip}{0pt}

In both algorithms, the trained spatial MDN supplies
\(
\{\pi_m,\alpha_m,\beta_m,\xi_{0,m},\xi_{c,m},\xi_{1,m}\}_{m=1}^{M}
\)
when evaluated at the stated covariates.

\vspace{2mm}

\begin{algorithm}[H]
\caption{Fragility from a \((0,1)\)-inflated Beta MDN over a depth grid}
\label{alg:fragility-mdn}
\DontPrintSemicolon

\KwInput{Depth grid \(\{d_j\}_{j=1}^{J}\); fixed profile \(\mathbf{v}\), zone \(z\), and location \(\mathbf{s}\); threshold \(\delta^\ast\in(0,1]\); trained spatial MDN.}

\KwOutput{\(\{\mathrm{Frag}(d_j;\mathbf{v},z,\mathbf{s},\delta^\ast)\}_{j=1}^{J}\).}

\For{\(j=1\) \KwTo \(J\)}{
  Set \(\tilde{\mathbf{x}}_j\gets\tilde{\mathbf{x}}(d_j,\mathbf{v},z,\mathbf{s})\) and evaluate the spatial MDN; write \(\pi_{m,j}=\pi_m(\tilde{\mathbf{x}}_j)\), and analogously for the remaining parameters\;

  \eIf{\(\delta^\ast<1\)}{
    \(\displaystyle
    \mathrm{Frag}_j
    \gets
    \sum_{m=1}^{M}\pi_{m,j}
    \left[
    \xi_{1,m,j}
    +
    \xi_{c,m,j}
    \left\{
    1-F_{\mathrm{Beta}}
    (\delta^\ast\mid\alpha_{m,j},\beta_{m,j})
    \right\}
    \right]
    \)\;
  }{
    \(\displaystyle
    \mathrm{Frag}_j
    \gets
    \sum_{m=1}^{M}\pi_{m,j}\xi_{1,m,j}
    \)\;
  }
}

\Return{\(\{\mathrm{Frag}_j\}_{j=1}^{J}\)}\;
\end{algorithm}

\vspace{5mm}

\begin{algorithm}[H]
\caption{Numerical quantile for a \((0,1)\)-inflated Beta mixture}
\label{alg:quantile-mdn}
\DontPrintSemicolon

\KwInput{Level \(\tau\in(0,1)\); covariates \(\tilde{\mathbf{x}}\); tolerance \(\epsilon>0\); trained spatial MDN.}

\KwOutput{\(q_\tau(\tilde{\mathbf{x}})=\inf\{q\in[0,1]:F_Y(q\mid\tilde{\mathbf{x}})\geq\tau\}\).}

Evaluate the spatial MDN and suppress the common argument \(\tilde{\mathbf{x}}\)\;

\(\displaystyle
p_0
\gets
\sum_{m=1}^{M}\pi_m\xi_{0,m},
\qquad
p_{<1}
\gets
\sum_{m=1}^{M}\pi_m(\xi_{0,m}+\xi_{c,m})
\)\;

\If{\(\tau\leq p_0\)}{
  \KwRet{\(0\)}\;
}

\If{\(\tau\geq p_{<1}\)}{
  \KwRet{\(1\)}\;
}

Set \(a\gets0\) and \(b\gets1\)\;

\While{\(b-a>\epsilon\)}{
  Set \(q\gets(a+b)/2\) and
  \(\displaystyle
  F
  \gets
  p_0
  +
  \sum_{m=1}^{M}
  \pi_m\xi_{c,m}
  F_{\mathrm{Beta}}(q\mid\alpha_m,\beta_m)
  \)\;

  \eIf{\(F<\tau\)}{
    Set \(a\gets q\)\;
  }{
    Set \(b\gets q\)\;
  }
}

\KwRet{\((a+b)/2\)}\;
\end{algorithm}

\endgroup
\vspace{3mm}

\section{Illustrative benchmark plots based on depth-floor-elevation model specification on NFIP data (full U.S. sample)} \label{MDN benchmark plots}

\begin{figure}[H]
\begin{center}
    \includegraphics[width=0.45\textwidth]{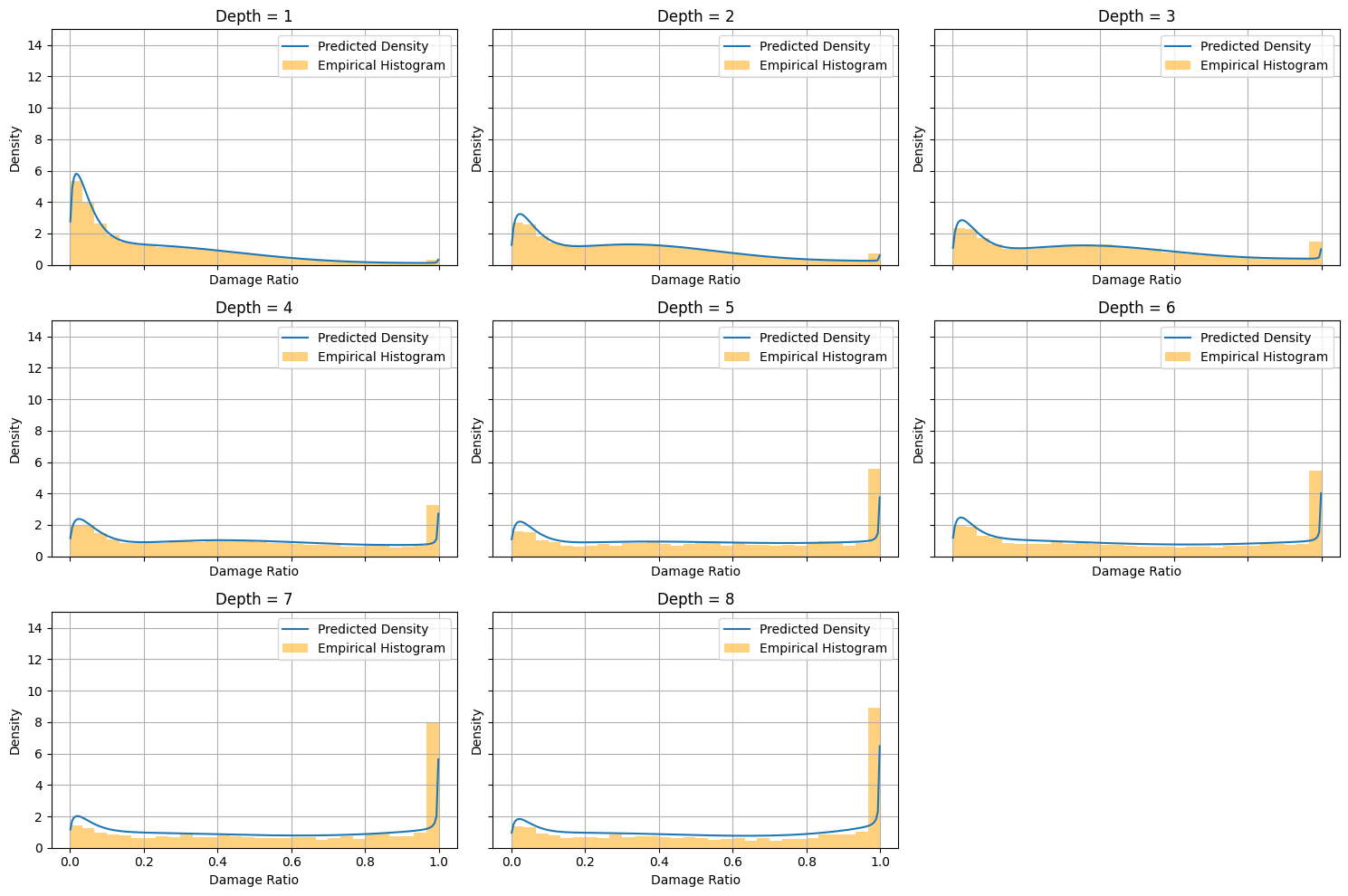}\hspace{0.1mm}
    \includegraphics[width=0.45\textwidth]{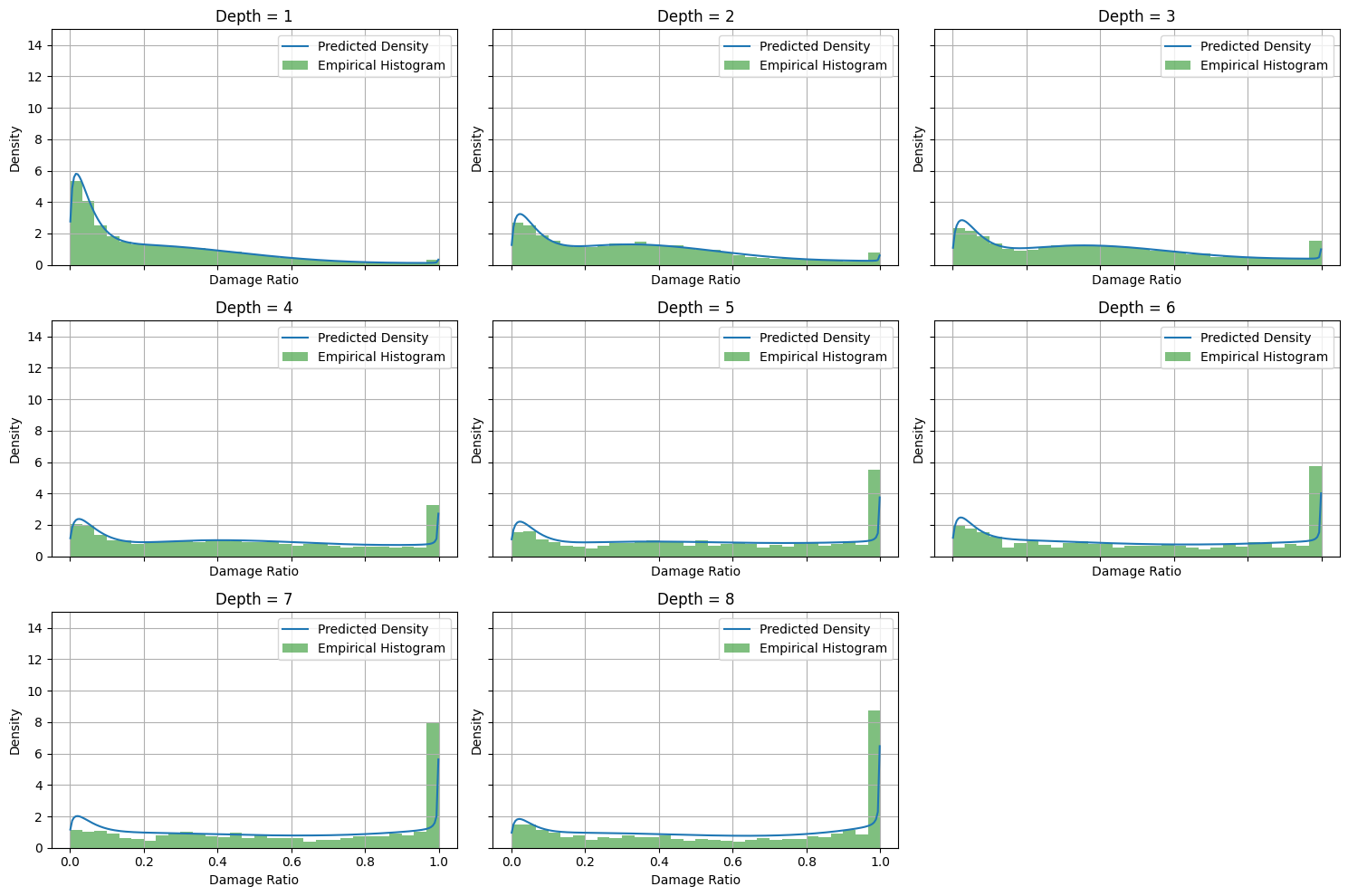}
\end{center}
\caption{Empirical (train \& test) histograms vs.\ predictive densities: \((0,1)\)-inflated Beta mixtures by depth (one–story, non–elevated). Note that at each depth, we compare the empirical histogram with the fitted density conditional on \(Y<1\) to assess how well the model captures the shape of the damage distribution below total loss.}
\end{figure}

\begin{figure}[H]
\begin{center}
    \includegraphics[width=0.45\textwidth]{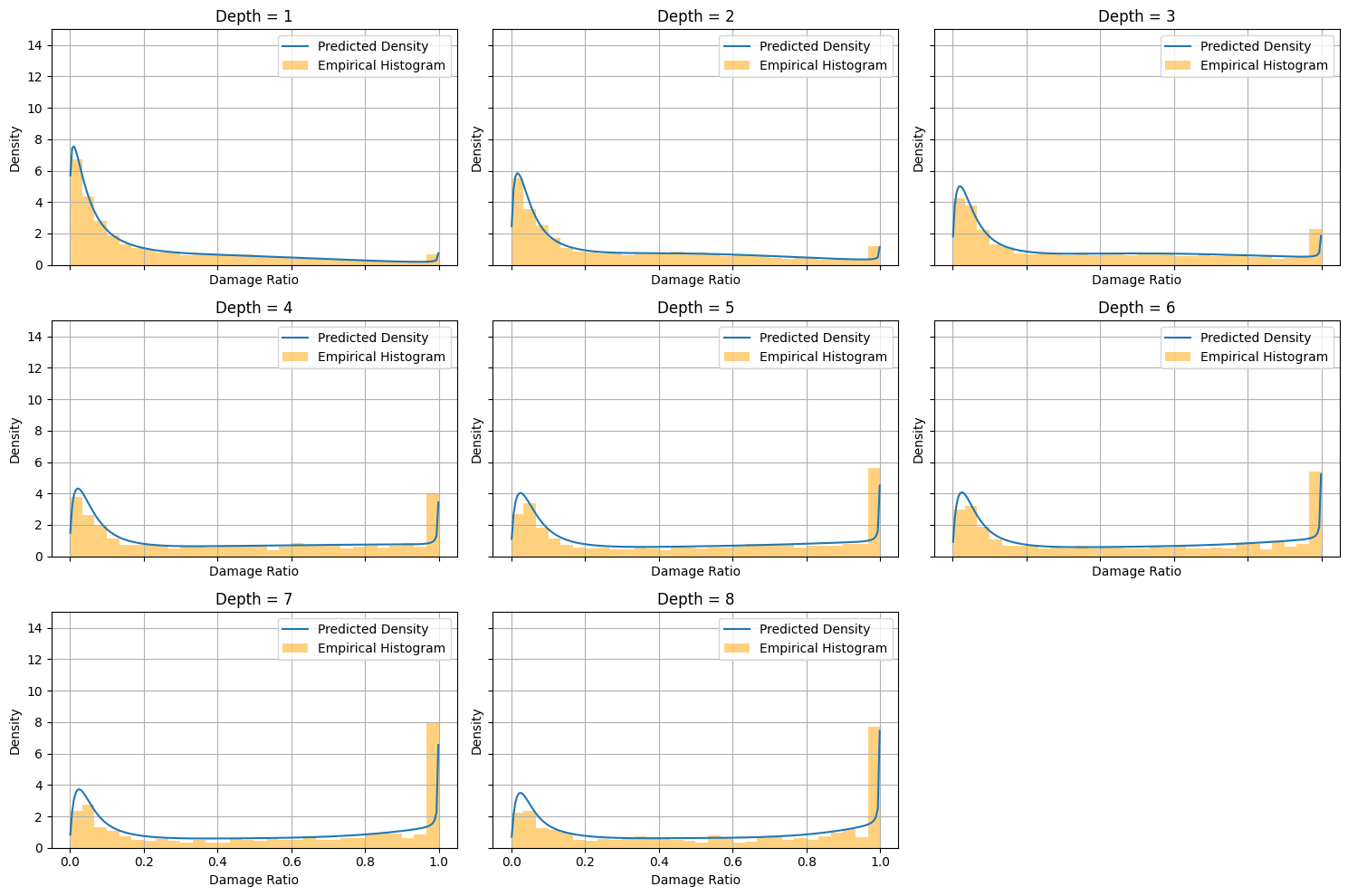}\hspace{0.1mm}
    \includegraphics[width=0.45\textwidth]{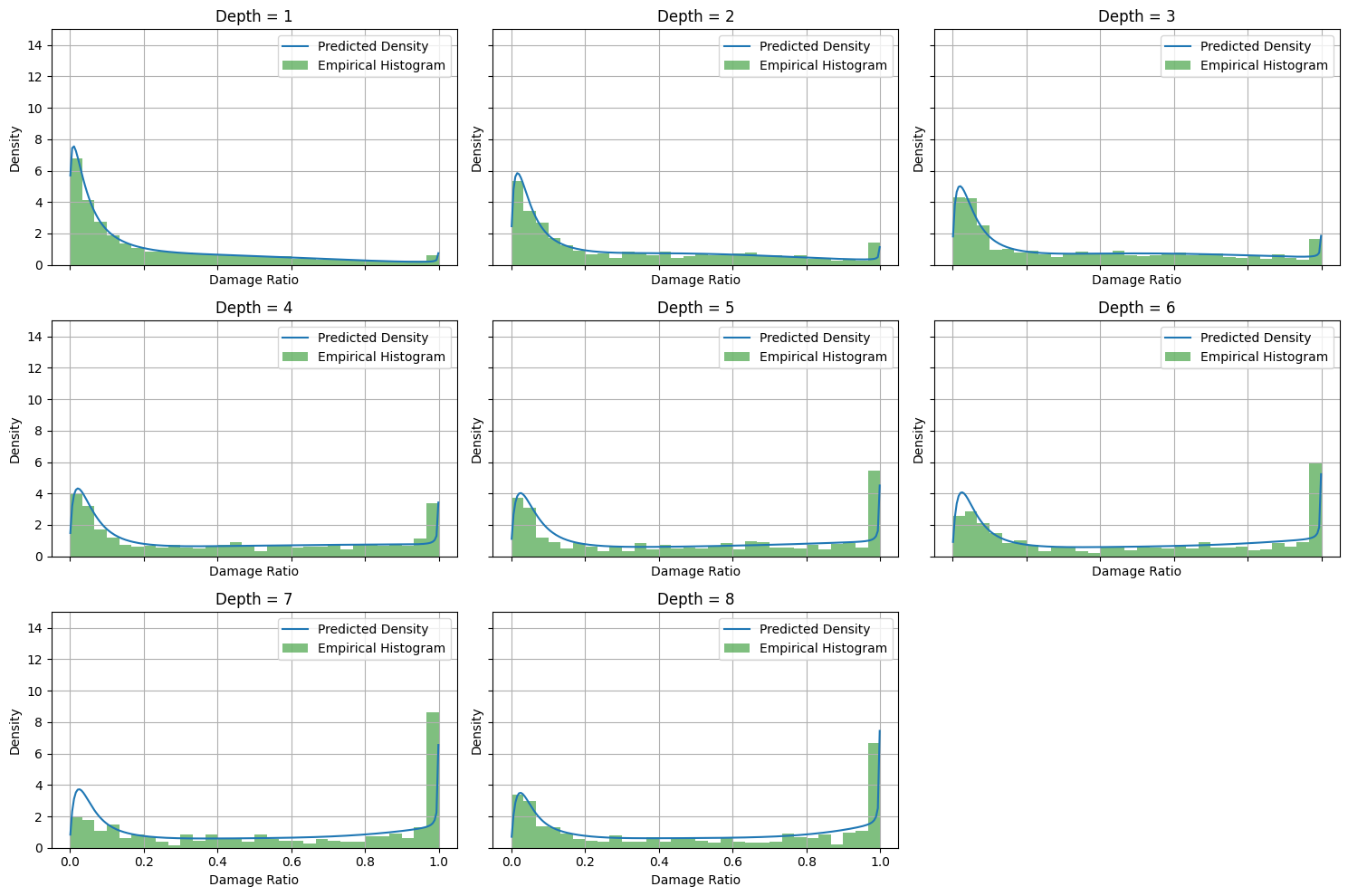}
\end{center}
\caption{Empirical (train \& test) histograms vs.\ predictive densities: \((0,1)\)-inflated Beta mixtures by depth (one–story, elevated).}
\end{figure}

\begin{figure}[H]
\begin{center}
    \includegraphics[width=0.45\textwidth]{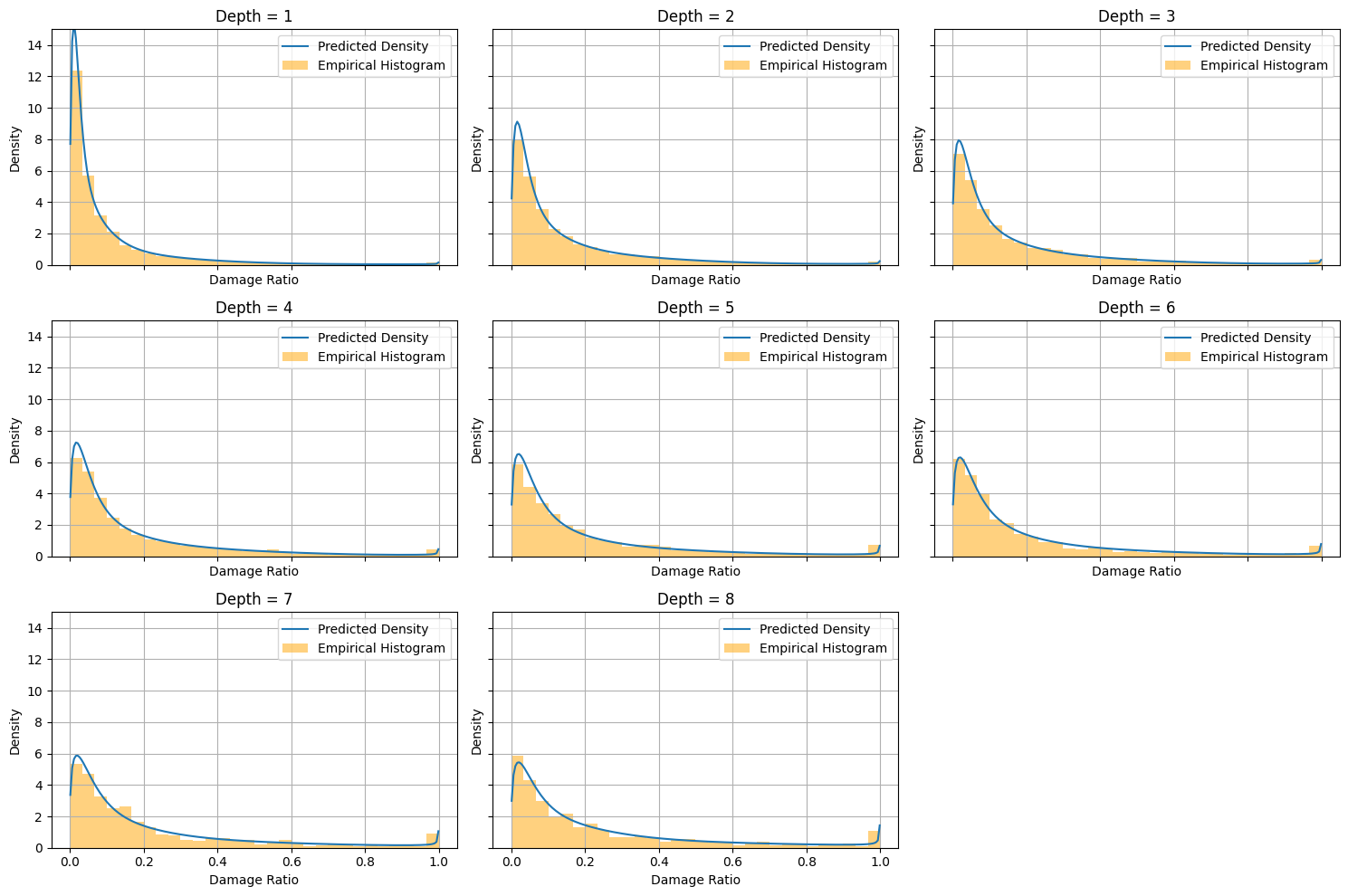}\hspace{0.1mm}
    \includegraphics[width=0.45\textwidth]{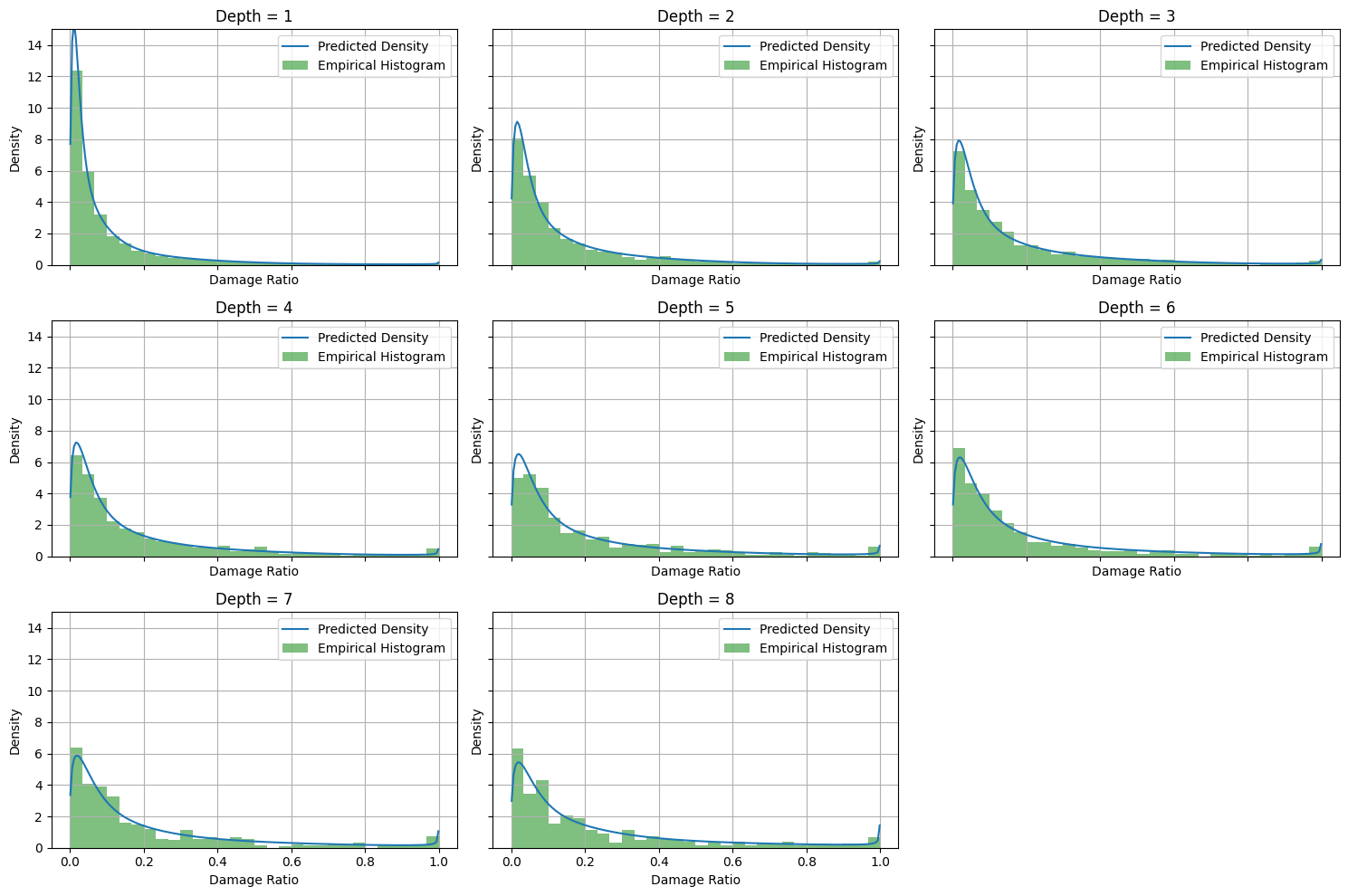}
\end{center}
\caption{Empirical (train \& test) histograms vs.\ predictive densities: \((0,1)\)-inflated Beta mixtures by depth (three–story, non–elevated).}
\end{figure}

\begin{figure}[H]
\begin{center}
    \includegraphics[width=0.45\textwidth]{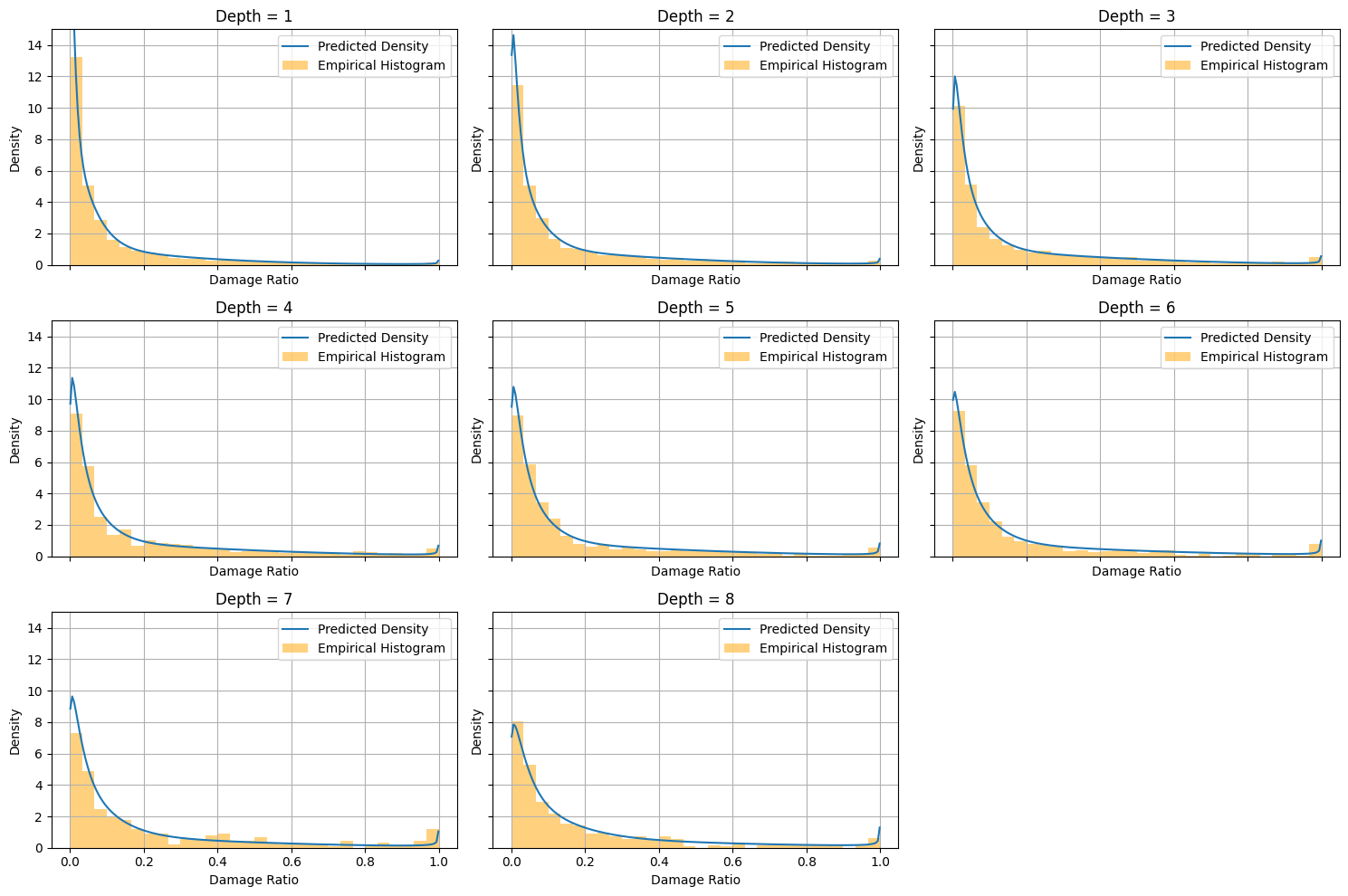}\hspace{0.1mm}
    \includegraphics[width=0.45\textwidth]{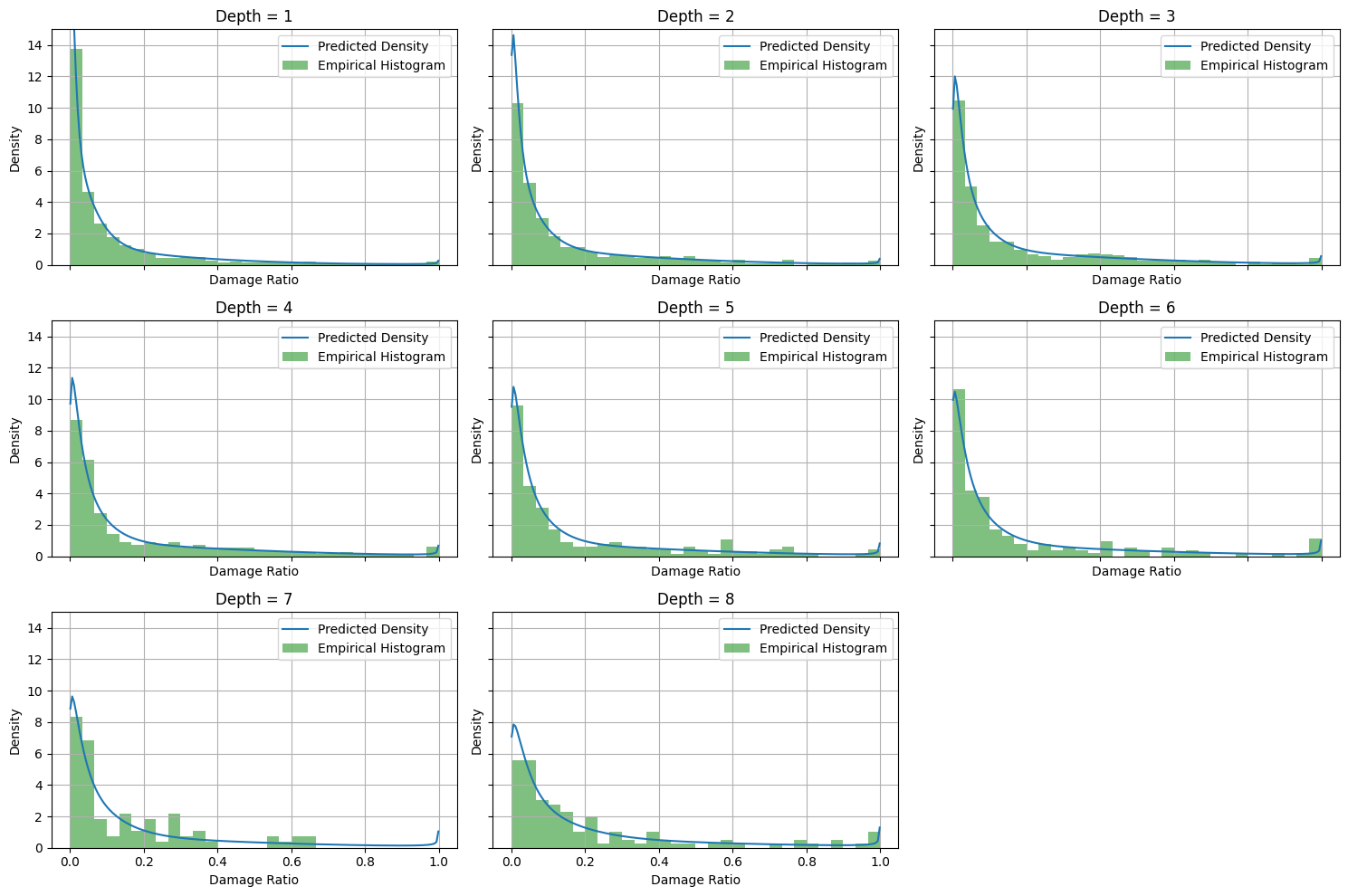}
\end{center}
\caption{Empirical (train \& test) histograms vs.\ predictive densities: \((0,1)\)-inflated Beta mixtures by depth (three–story, elevated).}
\end{figure}

\begin{figure}[H]
\begin{center}
    \includegraphics[width=0.45\textwidth]{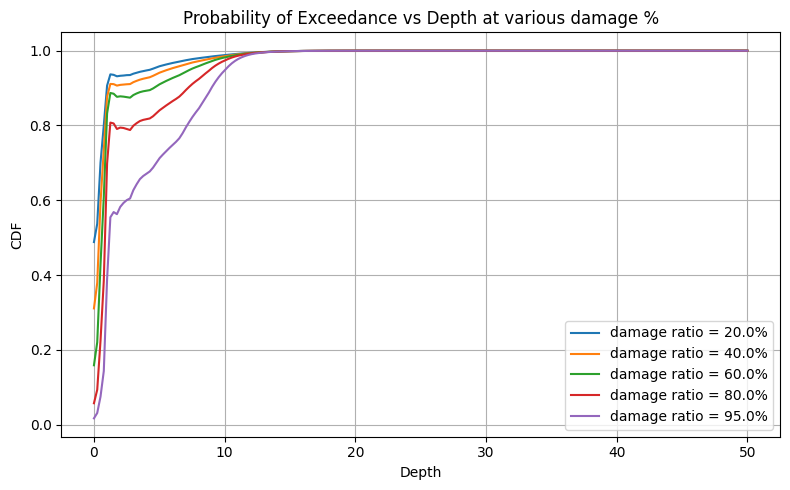}\hspace{0.1mm}
    \includegraphics[width=0.45\textwidth]{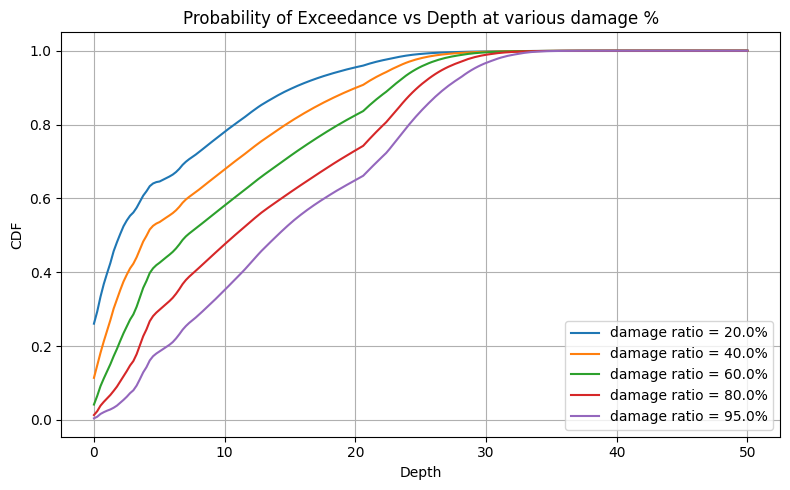}
\end{center}
\caption{Depth–based fragility from the mixture model: 1–story, non–elevated vs.\ elevated.}
\end{figure}

\begin{figure}[H]
\begin{center}
    \includegraphics[width=0.45\textwidth]{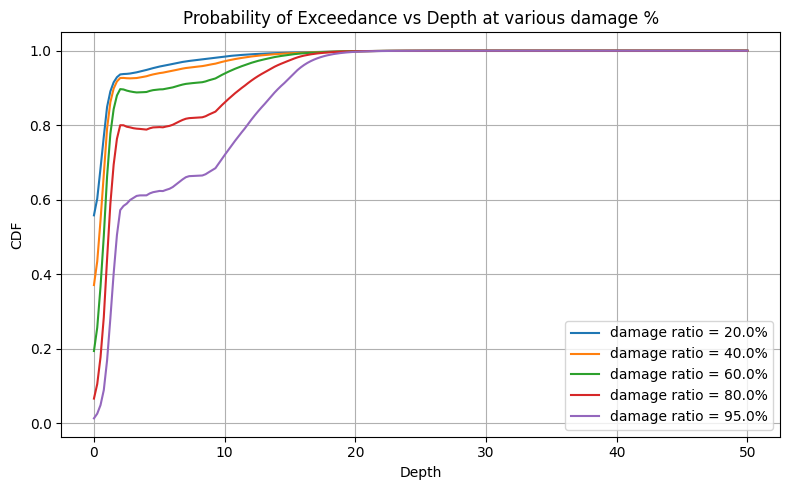}\hspace{0.1mm}
    \includegraphics[width=0.45\textwidth]{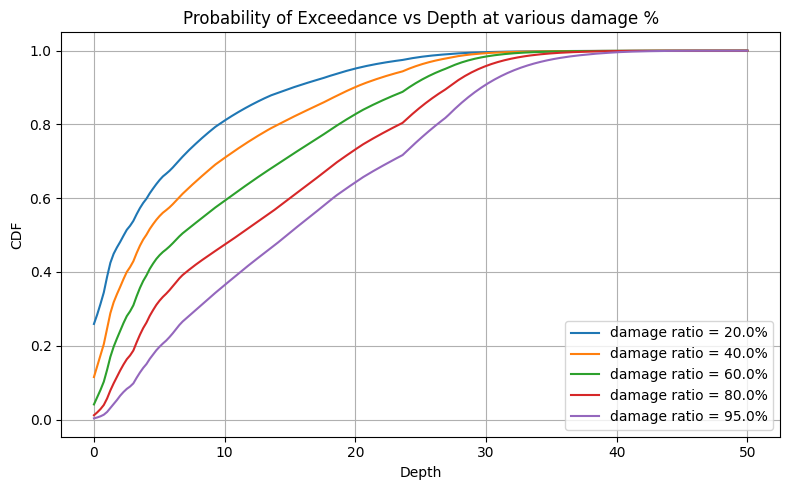}
\end{center}
\caption{Depth–based fragility from the mixture model: 2–story, non–elevated vs.\ elevated.}
\end{figure}

\begin{figure}[H]
\begin{center}
    \includegraphics[width=0.45\textwidth]{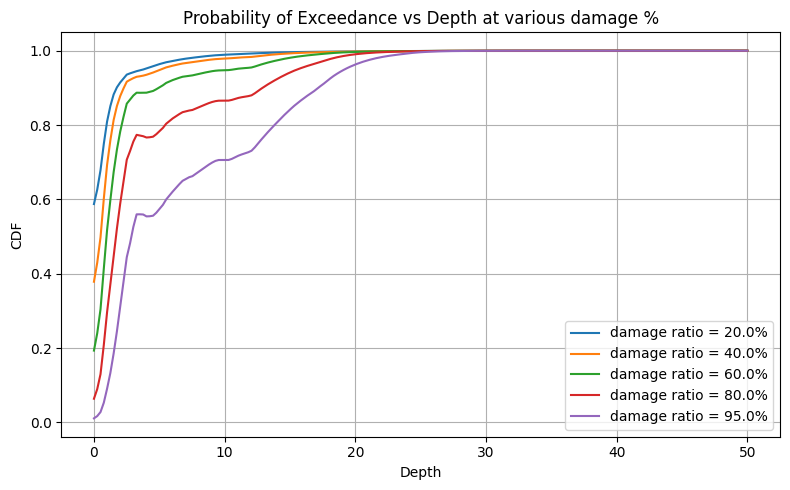}\hspace{0.1mm}
    \includegraphics[width=0.45\textwidth]{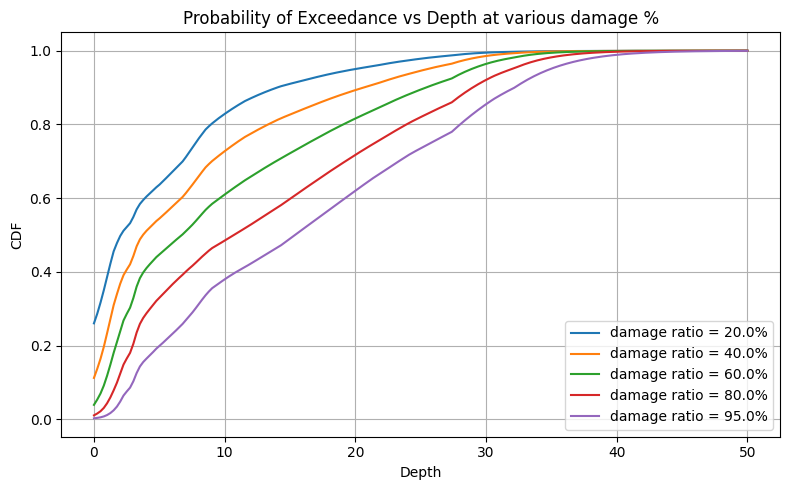}
\end{center}
\caption{Depth–based fragility from the mixture model: 3–story, non–elevated vs.\ elevated.}
\end{figure}

\begin{figure}[H]
    \includegraphics[width=0.48\textwidth]{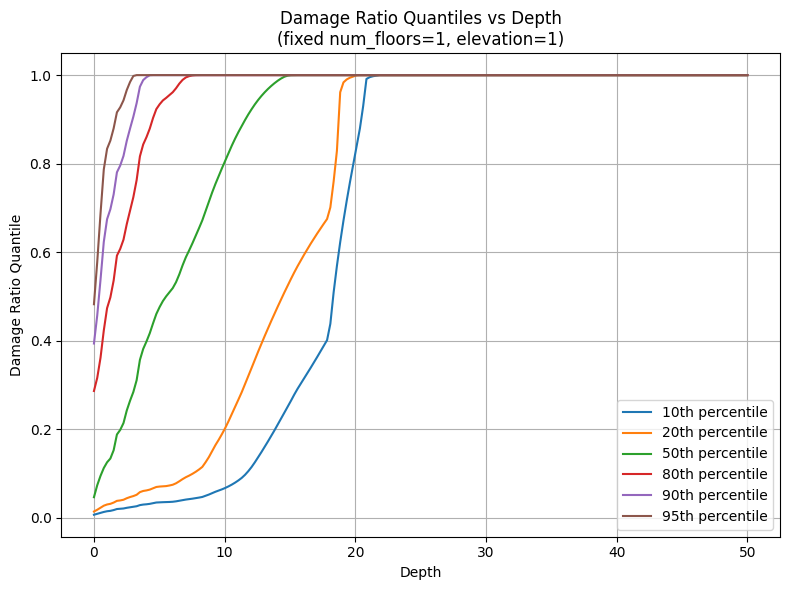}\hspace{0.1mm}
    \includegraphics[width=0.48\textwidth]{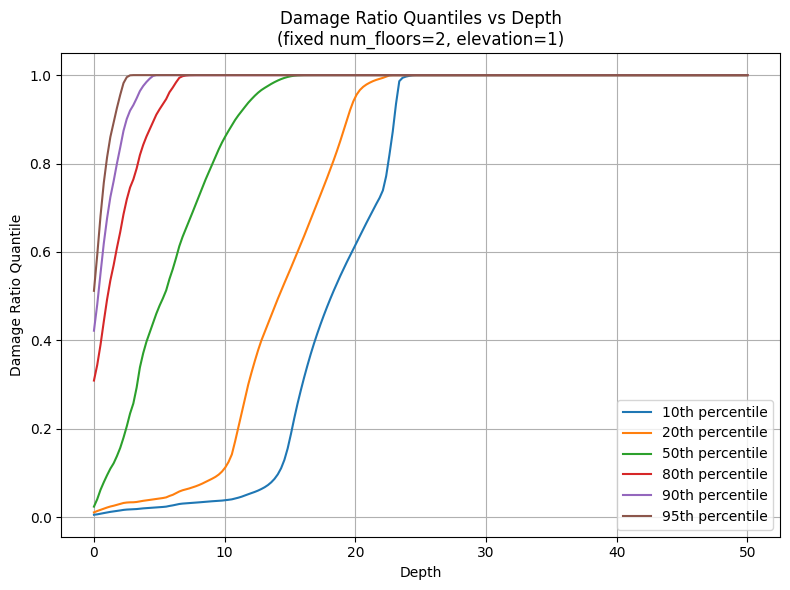}

    \vspace{0.1mm}

    \includegraphics[width=0.48\textwidth]{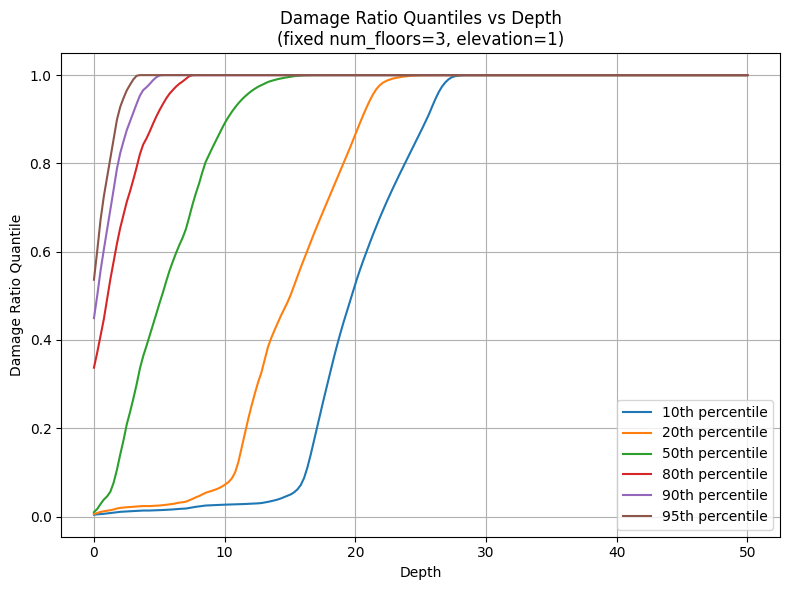}
\caption{Flood damage quantiles vs.\ depth of inundation.}
\end{figure}

\clearpage

\section{Comparison with the traditional fragility benchmark}
\label{app:comparison-florida}

This appendix provides an additional comparison between the traditional fragility-to-vulnerability benchmark and the MDN model for the Florida sample. The main paper reports only the core predictive comparison and a short illustrative discussion. Here we provide the full benchmark setup, additional predictive metrics, and extended representative-profile comparisons.

\subsection{Traditional benchmark used in the comparison}

The traditional benchmark is based on the class-specific fragility calibration described in Appendix~\ref{app:fragility-distribution}. Claims are grouped into six broad building classes defined by
\[
\text{stories} \in \{1,2,\geq3\},
\qquad
\text{elevation status} \in \{\text{non-elevated},\text{elevated}\}.
\]
For each building class and damage-ratio threshold \(\delta\), the fitted fragility curve provides
\[
\mathrm{Frag}_{\delta}(x)
=
\mathbb{P}(Y \geq \delta \mid x).
\]
The fitted curves are then converted into approximate vulnerability curves using the discretised conditional damage distribution described in Appendix~\ref{app:fragility-distribution}. These curves provide the traditional benchmark for both threshold exceedance probabilities and conditional mean damage.

\begin{figure}[H]
\centering
\includegraphics[width=0.48\textwidth]{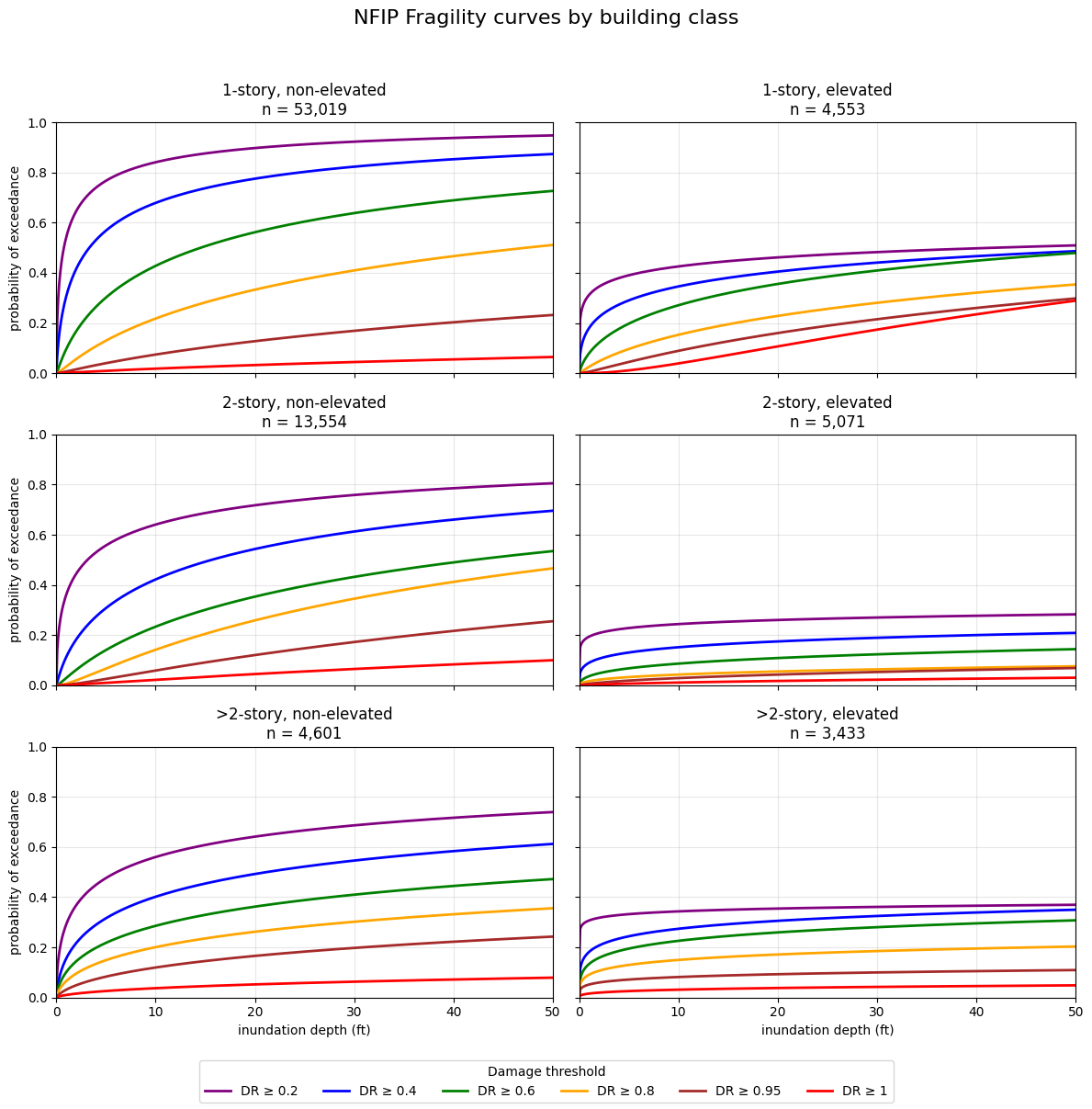}\hspace{0.01\textwidth}
\includegraphics[width=0.48\textwidth]{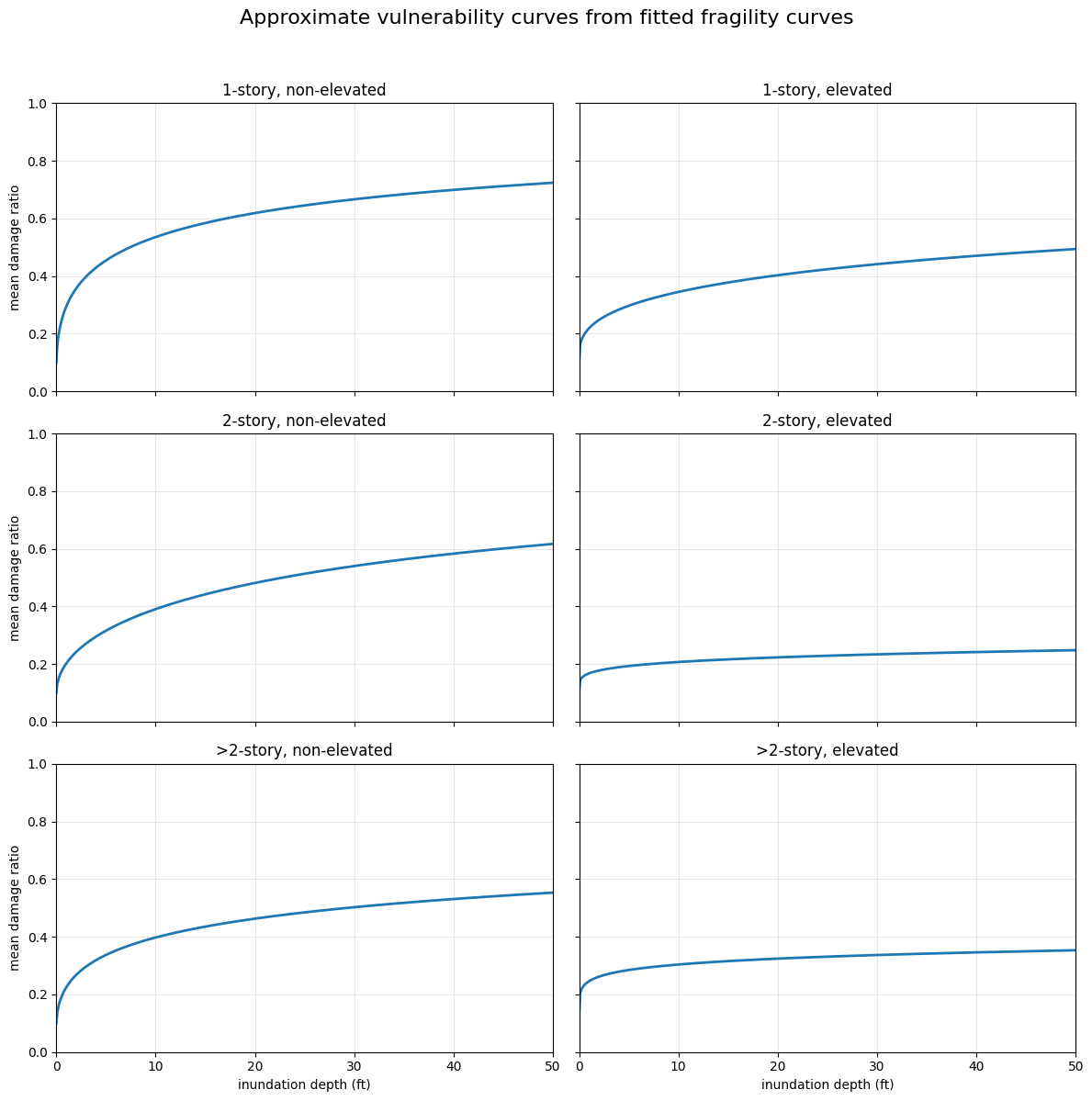}
\caption{Traditional fragility and derived vulnerability curves fitted on the Florida NFIP sample (depths outside the fitted range are extrapolations).}
\label{fig:florida-traditional-curves}
\end{figure}

\subsection{Models compared}

We compare three approaches:
\[
\begin{array}{lll}
\textbf{Method} & \textbf{Inputs used} & \textbf{Output type} \\
\hline
\text{Traditional fragility/vulnerability}
& \text{depth, elevation, number of floors}
& \text{fragility/vulnerability curves} \\[2mm]
\text{Non-spatial MDN}
& \text{depth, elevation, number of floors, age}
& \text{full mixture distribution} \\[2mm]
\text{Spatial MDN}
& \text{full feature set, flood zone, location}
& \text{full mixture distribution}
\end{array}
\]

The spatial MDN uses the richer NFIP feature set, including depth, elevation, number of floors, post-FIRM indicator, age, construction era, flood zone, and coordinates. The non-spatial MDN uses the reduced benchmark feature set consisting of water depth, elevation indicator, number of floors, and building age.

\subsection{Observation-level comparison}

For the train, validation, and test sets, we compare predicted mean damage ratios using observation-level error metrics. The main metrics are mean absolute error and root mean squared error:
\begin{equation}
\mathrm{MAE}
=
\frac{1}{n}
\sum_{j=1}^{n}
\left|
y_j - \widehat{y}_j
\right|,
\label{eq:app-mae}
\end{equation}
and
\begin{equation}
\mathrm{RMSE}
=
\sqrt{
\frac{1}{n}
\sum_{j=1}^{n}
\left(
y_j - \widehat{y}_j
\right)^2
}.
\label{eq:app-rmse}
\end{equation}

Here, \(y_j\) is the observed damage ratio and \(\widehat{y}_j\) is the predicted conditional mean. For the traditional method, \(\widehat{y}_j\) is obtained from the fragility-derived vulnerability curve. For the MDN models, \(\widehat{y}_j\) is the conditional mean of the fitted predictive mixture.

\begin{table}[H]
\centering
\caption{Observation-level mean damage prediction accuracy.}
\label{tab:mae-rmse-comparison}
\begin{adjustbox}{max width=\textwidth}
\begin{tabular}{llrrr}
\toprule
Split & Model & $n$ & MAE & RMSE \\
\midrule
Train & Traditional fragility-to-vulnerability & 84,231 & 0.203 & 0.245 \\
Train & Non-spatial MDN & 84,231 & 0.172 & 0.220 \\
Train & Spatial MDN & 84,231 & \textbf{0.158} & \textbf{0.208} \\
\midrule
Validation & Traditional fragility-to-vulnerability & 28,078 & 0.202 & 0.242 \\
Validation & Non-spatial MDN & 28,078 & 0.171 & 0.218 \\
Validation & Spatial MDN & 28,078 & \textbf{0.158} & \textbf{0.206} \\
\midrule
Test & Traditional fragility-to-vulnerability & 28,078 & 0.202 & 0.245 \\
Test & Non-spatial MDN & 28,078 & 0.173 & 0.221 \\
Test & Spatial MDN & 28,078 & \textbf{0.160} & \textbf{0.210} \\
\bottomrule
\end{tabular}
\end{adjustbox}
\end{table}

The mixture-based models improve both MAE and RMSE across all data splits, with the spatial MDN providing the strongest observation-level accuracy.

\subsection{Fragility probability comparison}

In addition to mean damage prediction, we compare exceedance probability predictions for selected damage thresholds. For a threshold \(\delta\), each method predicts
\begin{equation}
\widehat{p}_{j,\delta}
=
\mathbb{P}(Y_j \geq \delta \mid \text{profile}_j).
\label{eq:app-exceedance-prediction}
\end{equation}

Given binary realisation \(z_{j,\delta}=\mathbb{I}\{Y_j \geq \delta\}\), the Brier score is
\begin{equation}
\mathrm{Brier}(\delta)
=
\frac{1}{n}
\sum_{j=1}^{n}
\left(
\widehat{p}_{j,\delta} - z_{j,\delta}
\right)^2,
\label{eq:app-brier}
\end{equation}
and binary log-loss is
\begin{equation}
\mathrm{LogLoss}(\delta)
=
-\frac{1}{n}
\sum_{j=1}^{n}
\left[
z_{j,\delta}\log(\widehat{p}_{j,\delta})
+
(1-z_{j,\delta})\log(1-\widehat{p}_{j,\delta})
\right].
\label{eq:app-logloss}
\end{equation}

These metrics are computed for thresholds such as \(\delta=0.5\) and \(\delta=0.9\), corresponding to moderate-to-severe and near-total damage exceedance probabilities.

\begin{table}[H]
\centering
\caption{Fragility probability scoring averaged over selected damage thresholds.}
\label{tab:fragility-score-comparison}
\begin{adjustbox}{max width=\textwidth}
\begin{tabular}{llrr}
\toprule
Split & Model & Mean Brier & Mean Log-loss \\
\midrule
Train & Traditional fragility & 0.118 & 0.368 \\
Train & Non-spatial MDN & 0.104 & 0.330 \\
Train & Spatial MDN & \textbf{0.096} & \textbf{0.307} \\
\midrule
Validation & Traditional fragility & 0.117 & 0.366 \\
Validation & Non-spatial MDN & 0.103 & 0.329 \\
Validation & Spatial MDN & \textbf{0.096} & \textbf{0.307} \\
\midrule
Test & Traditional fragility & 0.119 & 0.371 \\
Test & Non-spatial MDN & 0.105 & 0.333 \\
Test & Spatial MDN & \textbf{0.097} & \textbf{0.312} \\
\bottomrule
\end{tabular}
\end{adjustbox}
\end{table}

The spatial MDN also provides the strongest fragility probability predictions under both scoring rules.

\subsection{Representative-profile comparisons}

The representative-profile tables are intended primarily as illustrations of heterogeneity that cannot be captured by a single class-based traditional vulnerability curve. They compare predicted mean damage ratios and exceedance probabilities across selected profiles under the traditional benchmark, the non-spatial MDN, and the spatial MDN.

\subsubsection{Comparison quantities}

For representative profiles, we report predicted mean damage ratios and predicted exceedance probabilities at thresholds \(\delta=0.5\) and \(\delta=0.9\). For the mean, the raw difference is
\begin{equation}
\Delta_{\mathrm{mean}}
=
\mathbb{E}_{\mathrm{MDN}}[Y \mid \text{profile}]
-
\mathbb{E}_{\mathrm{Trad}}[Y \mid \text{profile}].
\label{eq:app-delta-mean}
\end{equation}
For exceedance probabilities, we report the probability-point difference
\begin{equation}
\Delta_{p,\delta}
=
\mathbb{P}_{\mathrm{MDN}}(Y \geq \delta \mid \text{profile})
-
\mathbb{P}_{\mathrm{Trad}}(Y \geq \delta \mid \text{profile}).
\label{eq:app-delta-prob}
\end{equation}
For high-damage comparisons we also report the risk ratio
\begin{equation}
R_{\delta}
=
\frac{
\mathbb{P}_{\mathrm{MDN}}(Y \geq \delta \mid \text{profile})
}{
\mathbb{P}_{\mathrm{Trad}}(Y \geq \delta \mid \text{profile})
}.
\label{eq:app-risk-ratio}
\end{equation}

\subsubsection{Non-spatial representative profiles}

The non-spatial MDN profiles use the same six building classes as the traditional benchmark, but additionally vary building age. Thus, the traditional method remains fixed for a given depth and class, while the non-spatial MDN allows within-class variation.

\begin{table}[H]
\centering
\caption{Representative non-spatial profiles for one-story non-elevated buildings (depths outside the fitted range are extrapolations).}
\label{tab:nonspatial-profile-example}
\begin{adjustbox}{max width=\textwidth}
\begin{tabular}{rlrrrrrrrrr}
\toprule
Depth & Age group
& Trad. mean & MDN mean & \(\Delta\) mean
& Trad. \(\mathbb{P}(Y\geq0.5)\) & MDN \(\mathbb{P}(Y\geq0.5)\) & \(\Delta P_{0.5}\)
& Trad. \(\mathbb{P}(Y\geq0.9)\) & MDN \(\mathbb{P}(Y\geq0.9)\) & \(R_{0.9}\) \\
\midrule
2  & Newer & 0.357 & 0.256 & -0.101 & 0.291 & 0.142 & -0.149 & 0.029 & 0.016 & \textbf{0.55} \\
2  & Older & 0.357 & 0.477 & \textbf{0.120} & 0.291 & 0.473 & \textbf{0.182} & 0.029 & 0.028 & 0.97 \\
8  & Newer & 0.509 & 0.296 & -0.213 & 0.515 & 0.224 & -0.291 & 0.103 & 0.069 & 0.67 \\
8  & Older & 0.509 & 0.530 & 0.021 & 0.515 & 0.542 & 0.027 & 0.103 & 0.144 & 1.40 \\
10 & Newer & 0.535 & 0.309 & \textbf{-0.226} & 0.553 & 0.237 & \textbf{-0.316} & 0.122 & 0.082 & 0.67 \\
10 & Older & 0.535 & 0.546 & 0.011 & 0.553 & 0.561 & 0.007 & 0.122 & 0.176 & \textbf{1.44} \\
\bottomrule
\end{tabular}
\end{adjustbox}
\end{table}

\subsubsection{Spatial representative profiles}

The spatial MDN profiles further introduce location, flood zone, and pre-/post-FIRM status. In the current comparison, age is fixed at 30, the residential indicator is fixed at one, and construction era is fixed at 2005--2013. The examples below compare Miami and Jacksonville profiles under different spatial and construction-standard contexts.

\begin{table}[H]
\centering
\caption{Miami and Jacksonville representative profiles: spatial MDN differences relative to the traditional benchmark (depths outside the fitted range are extrapolations).}
\label{tab:spatial-city-profile-comparison}
\begin{adjustbox}{max width=\textwidth}
\begin{tabular}{llllrlrrrr}
\toprule
City & Zone & FIRM & Stories & Elev. & Age & Depth
& \(\Delta\) mean & \(\Delta P_{0.5}\) & \(R_{0.9}\) \\
\midrule
\multicolumn{10}{l}{\textit{Miami examples}} \\
\midrule
Miami & A & Pre-FIRM  & 2      & No  & 30 & 1  & 0.003 & 0.026 & 1.32 \\
Miami & A & Post-FIRM & 2      & No  & 30 & 1  & -0.003 & 0.016 & 1.14 \\
Miami & V & Pre-FIRM  & 2      & No  & 30 & 1  & -0.074 & -0.028 & 1.12 \\
Miami & V & Post-FIRM & 2      & No  & 30 & 1  & -0.048 & -0.012 & 1.09 \\
Miami & A & Pre-FIRM  & 1      & Yes & 30 & 2  & -0.019 & -0.003 & 0.39 \\
Miami & A & Pre-FIRM  & 2      & Yes & 30 & 8  & 0.030 & 0.047 & 0.77 \\
Miami & A & Post-FIRM & \(\geq3\) & Yes & 30 & 4  & -0.229 & -0.199 & \textbf{0.04} \\
Miami & V & Pre-FIRM  & 1      & No  & 30 & 8  & \textbf{-0.295} & \textbf{-0.371} & 0.20 \\
\midrule
\multicolumn{10}{l}{\textit{Jacksonville examples}} \\
\midrule
Jacksonville & A & Pre-FIRM  & 2 & Yes & 30 & 1  & 0.077 & \textbf{0.088} & 2.20 \\
Jacksonville & A & Pre-FIRM  & 2 & Yes & 30 & 2  & 0.069 & 0.078 & 1.66 \\
Jacksonville & A & Pre-FIRM  & 2 & Yes & 30 & 8  & 0.066 & 0.069 & 1.97 \\
Jacksonville & A & Pre-FIRM  & 2 & Yes & 30 & 10 & \textbf{0.078} & 0.082 & \textbf{2.40} \\
Jacksonville & A & Post-FIRM & 1 & No  & 30 & 2  & 0.038 & 0.044 & 0.48 \\
Jacksonville & A & Post-FIRM & 1 & No  & 30 & 8  & -0.181 & -0.283 & 0.49 \\
Jacksonville & V & Pre-FIRM  & 1 & No  & 30 & 8  & -0.232 & -0.321 & 0.68 \\
Jacksonville & V & Pre-FIRM  & 1 & No  & 30 & 10 & -0.244 & -0.344 & 0.75 \\
\bottomrule
\end{tabular}
\end{adjustbox}
\end{table}

\subsection{Summary of comparative findings}

The comparison suggests several broad findings. First, the spatial MDN should not be interpreted as simply shifting the traditional fragility curves upward or downward. Rather, it reallocates risk across individual profiles once additional structural and spatial covariates are introduced. Second, the traditional benchmark remains useful as an interpretable class-level reference, but it is too coarse to capture within-class variation associated with age, location, flood zone, and post-FIRM status. Third, the spatial MDN improves both observation-level mean prediction and threshold exceedance probability prediction, while also allowing profile-specific comparisons that cannot be obtained from the conventional grouped-class framework alone.

Overall, the traditional fragility/vulnerability benchmark remains a useful reference point, but it is limited by its grouped-class structure and fixed parametric curve shape. The non-spatial and spatial MDN models preserve comparability with these traditional summaries while providing a richer and more flexible representation of property-level flood vulnerability.

\clearpage

\section{Results on non-residential structure data}
\label{app:nonres}

In the main paper we focus on residential structures. As an additional robustness check, we extend the workflow by stratifying the NFIP claims using the \texttt{occupancyType} field and re-running the models on a \emph{non-residential} subset. We (i) filter records to non-residential occupancy codes (as defined by NFIP occupancy descriptions), (ii) retain the same core hazard/building fields used in the residential analysis (depth, elevation indicator, age, number of floors, zone category, coordinates, and construction-era variables including pre-/post-FIRM indicator), and (iii) train the same spatial MDN architecture on the resulting non-residential sample. By doing so, we further investigate whether the spatial distributional framework generalises beyond residential building classes.

Relative to residential results in the main paper, the non-residential fragility surfaces exhibit distinct patterns across depth, age, and construction era, indicating that occupancy-driven heterogeneity matters for distributional vulnerability modelling. The main observations are:
\begin{itemize}
    \item \textbf{Non-residential fragility shapes differ from residential ones across thresholds.}
    Even after conditioning on depth and structural attributes, the exceedance surfaces show different curvature, suggesting that a single residential-calibrated vulnerability profile does not transfer directly to non-residential buildings or structures.
    \item \textbf{Time of construction relative to building-code and flood-policy changes, together with post-FIRM status, remains informative.}
    Differences between pre- and post-FIRM surfaces are visible in the two chosen cities and are most pronounced at higher thresholds (e.g., \(\delta=0.90\)), implying the effects are the strongest in the tail of damage distribution.
    \item \textbf{Modelling with the full specification improves distributional forecasts.}
    Adding the full set of features (building attributes, spatial/zone features, and construction-era variables) improves both tail accuracy (e.g., 90th-quantile loss) and overall distribution quality (CRPS) relative to a baseline spatial specification.
\end{itemize}

\begin{figure}[H]
\centering
\includegraphics[width=0.9\textwidth]{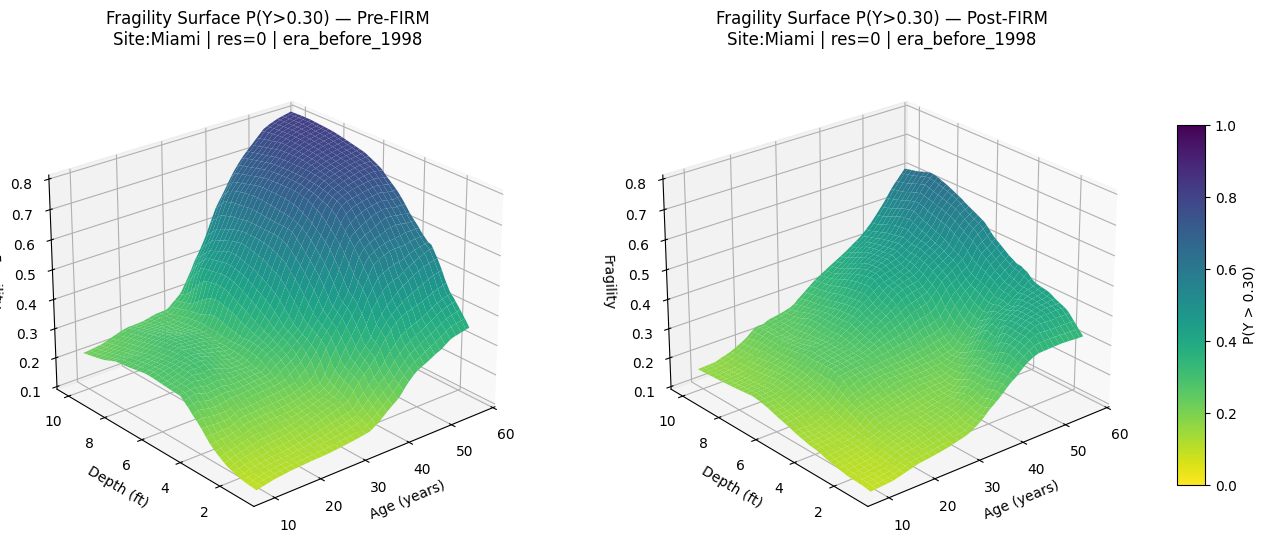}\vspace{0.5mm}
\includegraphics[width=0.9\textwidth]{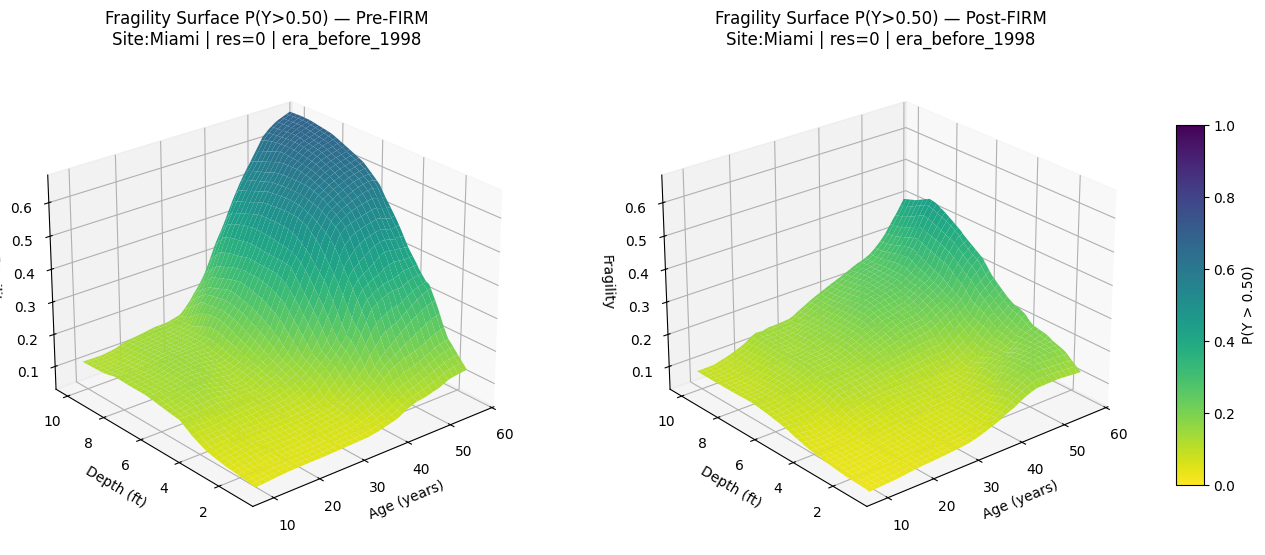}\vspace{0.5mm}
\includegraphics[width=0.9\textwidth]{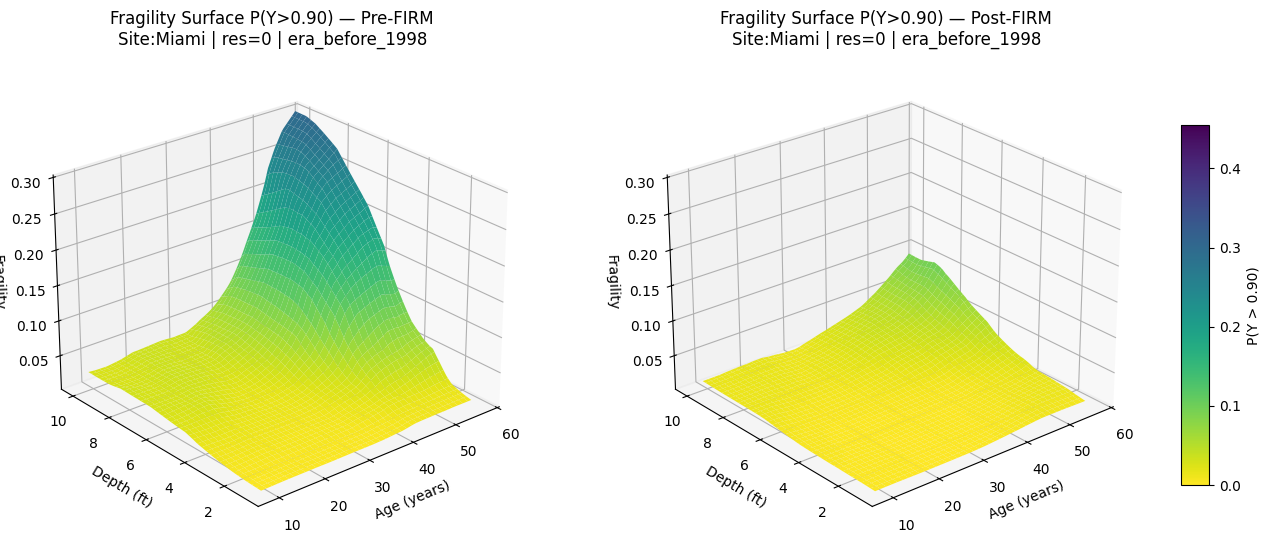}
\caption{Pre-/post-FIRM depth-age fragility for non-residential structure built before 1998, Miami (coastal zone V); thresholds: $0.30$, $0.50$, $0.90$.}
\label{fig:nonres-miami-pre1998}
\end{figure}

\begin{figure}[H]
\centering
\includegraphics[width=0.9\textwidth]{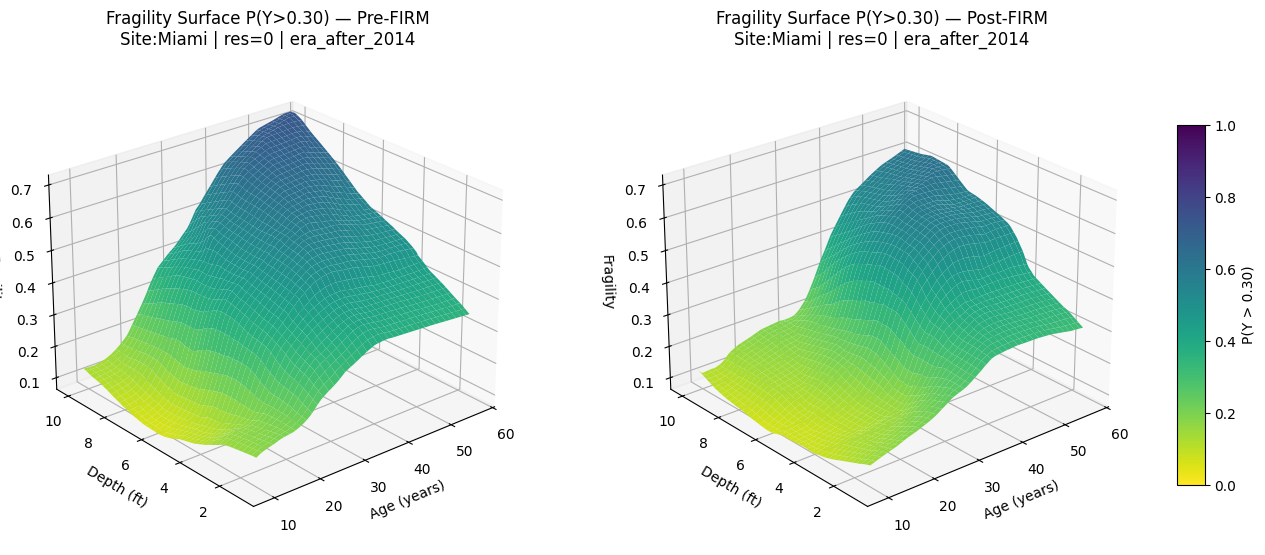}\vspace{0.5mm}
\includegraphics[width=0.9\textwidth]{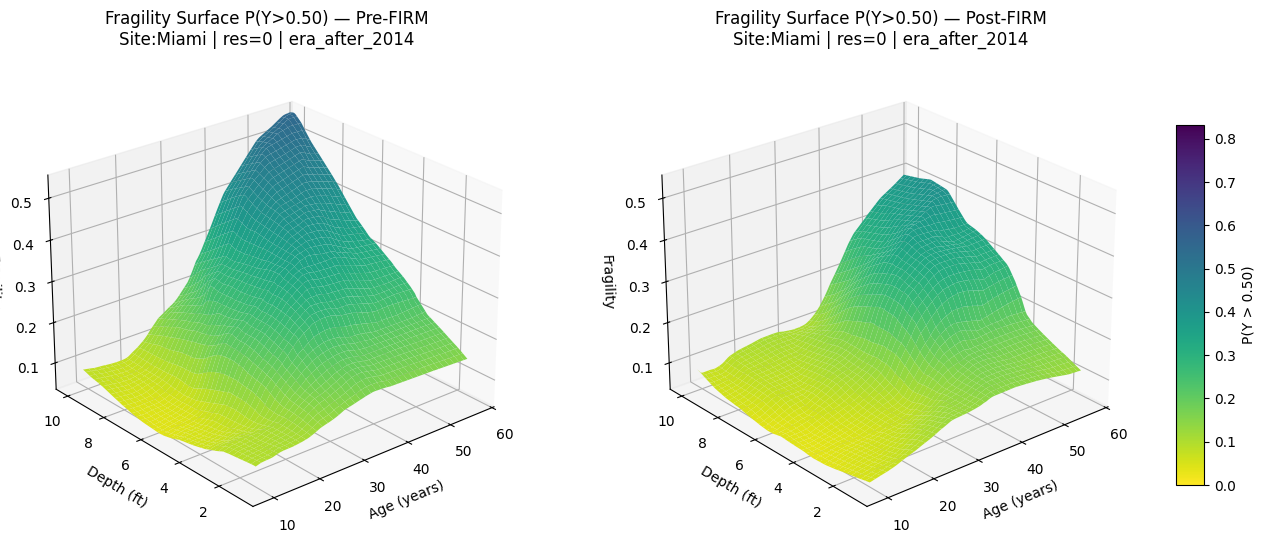}\vspace{0.5mm}
\includegraphics[width=0.9\textwidth]{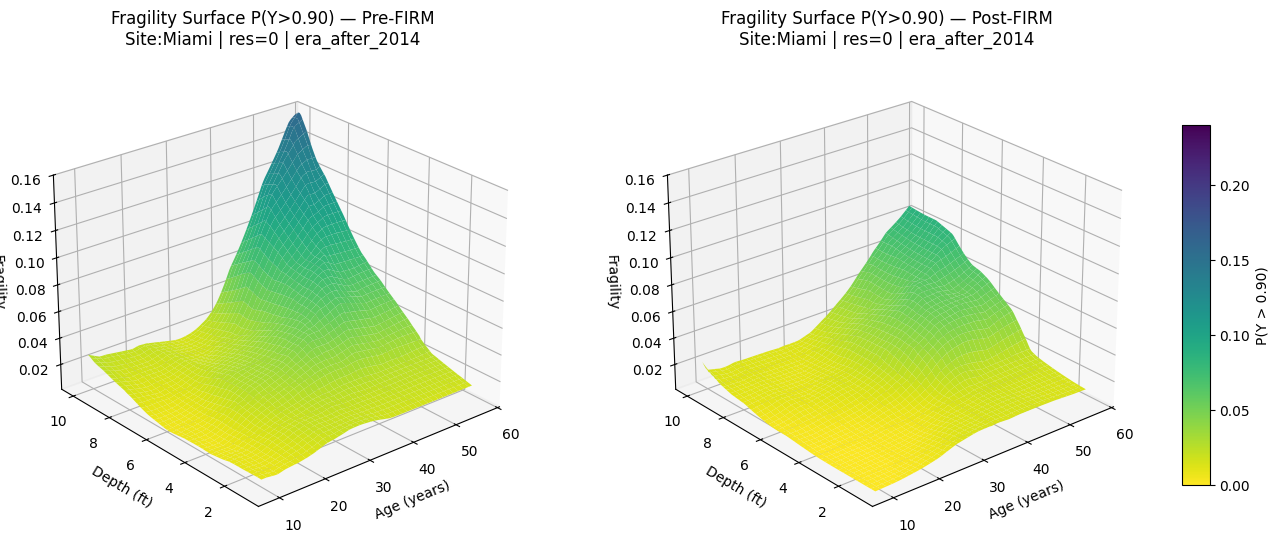}
\caption{Pre-/post-FIRM depth-age fragility for non-residential structure built from 2014 onward, Miami (coastal zone V); thresholds: $0.30$, $0.50$, $0.90$.}
\label{fig:nonres-miami-after2014}
\end{figure}

\begin{figure}[H]
\centering
\includegraphics[width=0.9\textwidth]{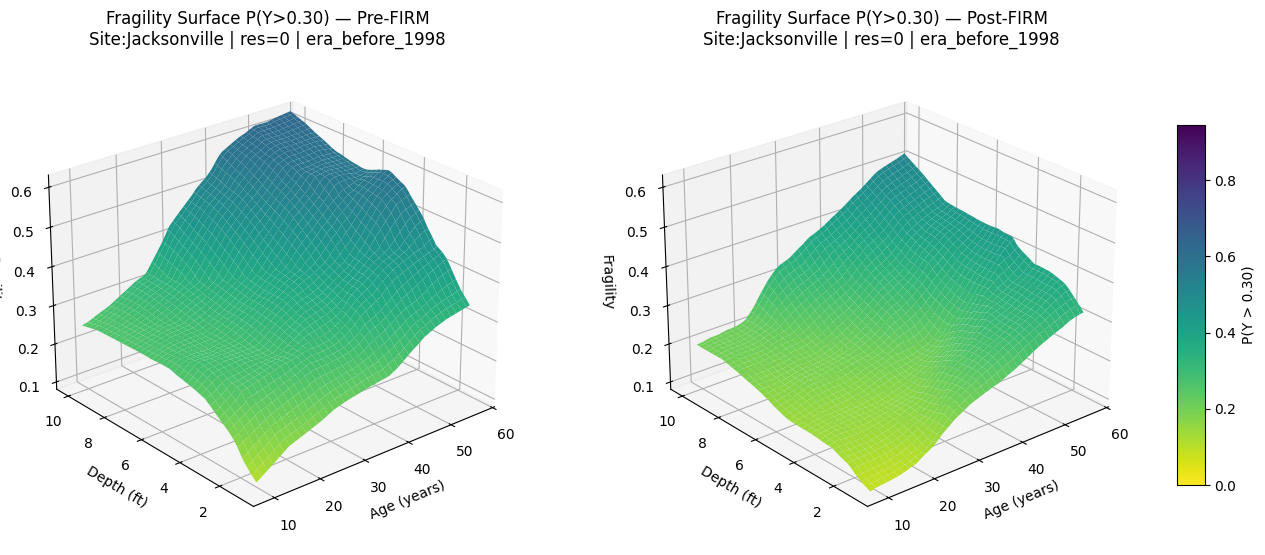}\vspace{0.5mm}
\includegraphics[width=0.9\textwidth]{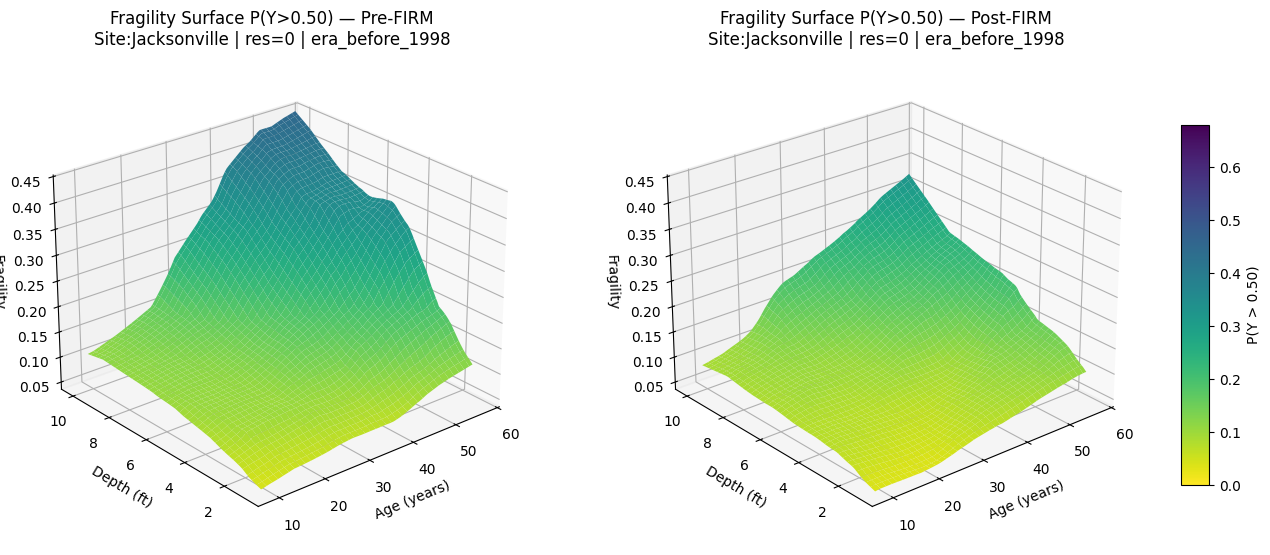}\vspace{0.5mm}
\includegraphics[width=0.9\textwidth]{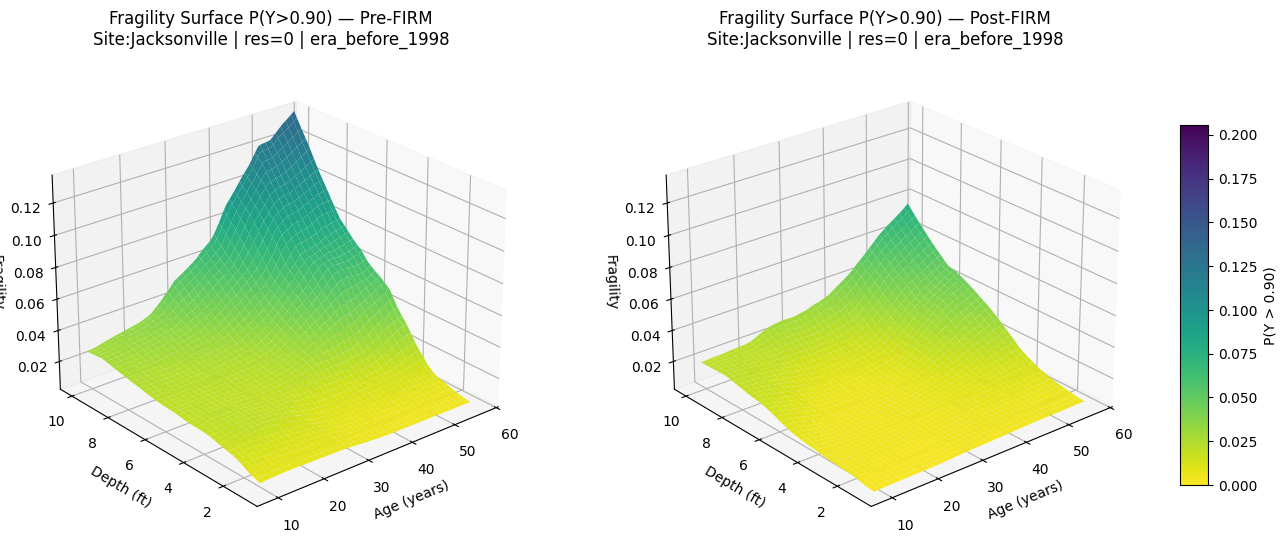}
\caption{Pre-/post-FIRM depth-age fragility for non-residential structure built before 1998, Jacksonville (zone A); thresholds: $0.30$, $0.50$, $0.90$.}
\label{fig:nonres-jax-pre1998}
\end{figure}

\begin{figure}[H]
\centering
\includegraphics[width=0.9\textwidth]{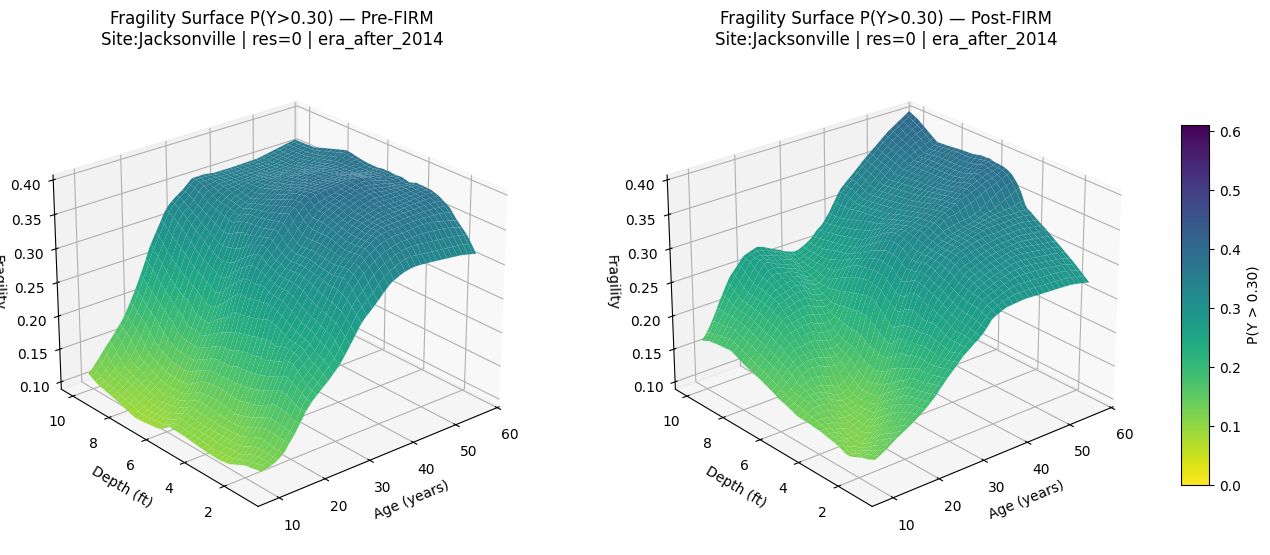}\vspace{0.5mm}
\includegraphics[width=0.9\textwidth]{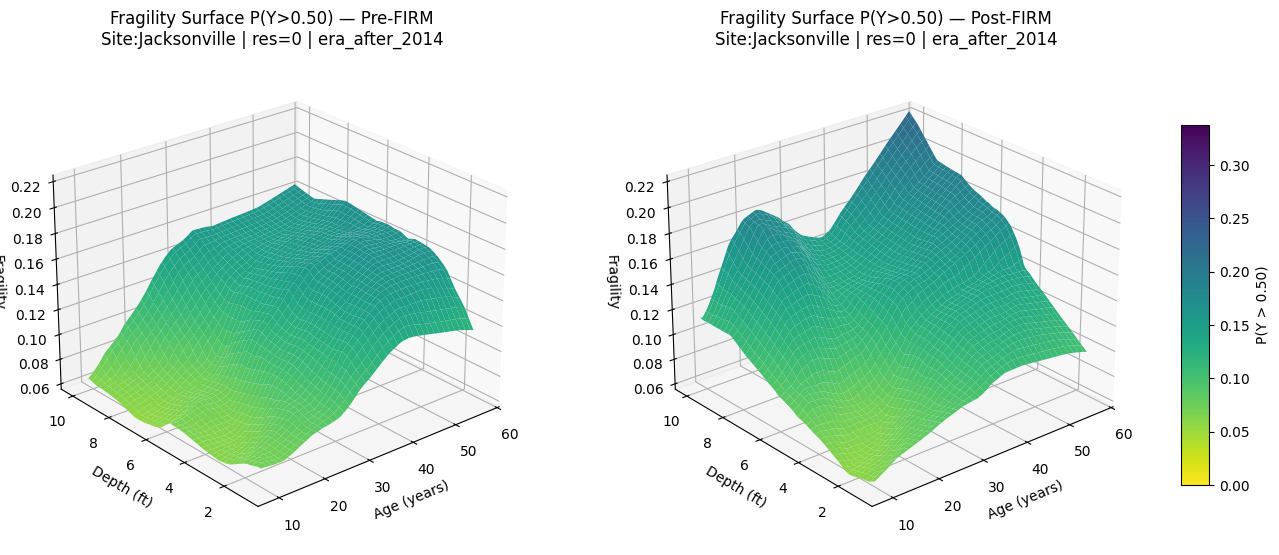}\vspace{0.5mm}
\includegraphics[width=0.9\textwidth]{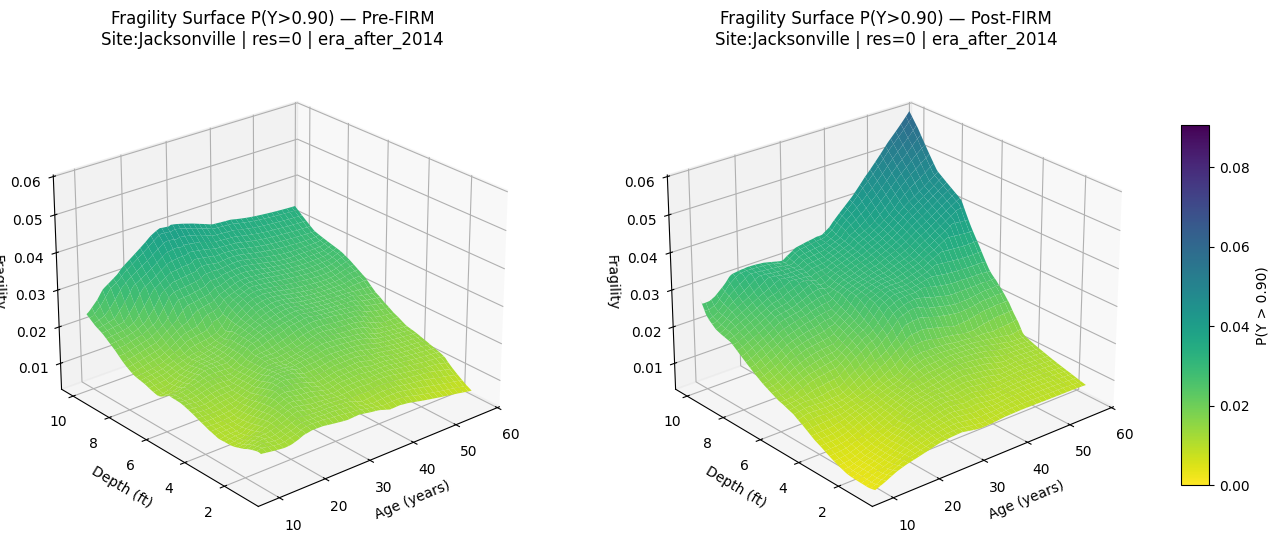}
\caption{Pre-/post-FIRM depth-age fragility for non-residential structure built from 2014 onward, Jacksonville (zone A); thresholds: $0.30$, $0.50$, $0.90$.}
\label{fig:nonres-jax-after2014}
\end{figure}

Figures~\ref{fig:nonres-miami-pre1998}--\ref{fig:nonres-jax-after2014} present four sets of predictive (pre-/post-FIRM depth--age) fragility surfaces for non-residential structures in Miami and Jacksonville at thresholds \(\delta\in\{0.30,0.50,0.90\}\), under two construction-era conditions (built before 1998 vs.\ built from 2014 onward). In all panels, fragility is computed from the fitted spatial MDN as
\begin{equation}
\mathrm{Frag}(d,a;\delta)
=
\mathbb{P}(Y \geq \delta \mid \text{depth}=d,\ \text{age}=a,\ \cdots),
\label{eq:app-nonres-fragility}
\end{equation}
where the remaining covariates are held fixed at the site and scenario labels shown in the figure titles.

Fragility generally increases with depth across all thresholds, and the age dimension introduces visible additional structure. For non-residential buildings built before 1998, pre-FIRM surfaces sit higher than post-FIRM surfaces, with the gap widening at higher thresholds. This suggests that, conditional on depth and site, post-FIRM classification is associated with lower probability of severe damage, particularly in the upper tail (\(\delta=0.90\)). For the recently built structures (built from 2014 onward), overall predicted exceedance probabilities are lower, suggesting lower predicted vulnerability for these profiles in the fitted model.

Across both sites, the contrast between pre- and post-FIRM is most consistent at higher thresholds (notably \(\delta=0.90\)). At lower thresholds (\(\delta=0.30\)), exceedance probabilities are larger and resulting fragility surfaces can be influenced by broader dispersion in moderate losses; at high thresholds, exceedance focuses on severe-loss regions and surfaces appear more stable and discriminative across different construction labels.

\clearpage
\subsection*{Distributional forecast accuracy}

\begin{table}[H]
\centering
\begin{tabular}{lllll}
\hline
\textbf{Model type} & \textbf{\# components} & \textbf{Train} & \textbf{Validation} & \textbf{Test} \\
\hline \hline
Spatial MDN (baseline) & 3 & 0.0444 & 0.0442 & 0.0448 \\
Spatial MDN (baseline) & 2 & 0.0446 & 0.0444 & 0.0449 \\
Spatial MDN (full spec.) & 3 & 0.0408 & 0.0406 & 0.0415 \\
Spatial MDN (full spec.) & 2 & \textbf{0.0402} & \textbf{0.0405} & \textbf{0.0412} \\
\hline
\end{tabular}
\caption{90th-quantile loss $\mathcal{L}_\tau$ at $\tau=0.9$ for benchmark and spatial MDN variants.}
\label{tab:nonres-qloss}
\end{table}

\begin{table}[H]
\centering
\begin{tabular}{lllll}
\hline
\textbf{Model type} & \textbf{\# components} & \textbf{Train} & \textbf{Validation} & \textbf{Test} \\
\hline \hline
Spatial MDN (baseline) & 3 & 0.1216 & 0.1214 & 0.1221 \\
Spatial MDN (baseline) & 2 & 0.1221 & 0.1218 & 0.1227 \\
Spatial MDN (full spec.) & 3 & 0.1091 & 0.1091 & 0.1106 \\
Spatial MDN (full spec.) & 2 & \textbf{0.1083} & \textbf{0.1087} & \textbf{0.1104} \\
\hline
\end{tabular}
\caption{Continuous ranked probability score (CRPS) for benchmark and spatial MDN variants.}
\label{tab:nonres-crps}
\end{table}

Tables~\ref{tab:nonres-qloss}--\ref{tab:nonres-crps} compare baseline spatial MDNs against the full specification (including the full building feature set, spatial coordinates, zone category, and construction-era variables). The full specification improves tail accuracy and distributional calibration.

As in the residential analysis, a parsimonious mixture of Beta kernels performs as well as or better than larger mixtures on validation/test sets, suggesting that the additional covariates (spatial, zone, and construction-era information) provide meaningful explanatory power to damage uncertainty and reduce the need for larger mixtures.

While both residential and non-residential results indicate clear heterogeneity and meaningful gains from the full spatial specification, granularity of sub-typing (e.g., non-residential occupancy sub-classes, finer building categories or building material types) is certainly limited due to data scarcity.

\end{document}